\documentclass[compsoc,conference,a4paper,10pt,times]{IEEEtran}
\usepackage{cite}
\usepackage{graphicx}
\usepackage{amsmath,amssymb,amsfonts}
\usepackage{booktabs,array,multirow}
\usepackage{xurl}
\usepackage[table]{xcolor}
\usepackage{dirtree,rotating}
\usepackage{placeins}
\usepackage[colorlinks=true,urlcolor=black,hypertexnames=false]{hyperref}
\author{\IEEEauthorblockN{Shaikh Akib Shahriyar\IEEEauthorrefmark{1},
    Ben Brown\IEEEauthorrefmark{1}, Armon Barton\IEEEauthorrefmark{2},
    Ning Zhang\IEEEauthorrefmark{3}, Matthew Wright\IEEEauthorrefmark{1}}
  \IEEEauthorblockA{\IEEEauthorrefmark{1}Rochester Institute of Technology\\
    \IEEEauthorrefmark{2}Naval Postgraduate School\\
    \IEEEauthorrefmark{3}Washington University in St. Louis}
  \IEEEauthorblockA{as8751@rit.edu; brown.ben.2019@gmail.com; armon.barton@nps.edu;\\
    zhang.ning@wustl.edu; matthew.wright@rit.edu}}

\definecolor{darkred}{RGB}{153,0,0}
\definecolor{darkorange}{RGB}{204,85,0}
\definecolor{darkgreen}{RGB}{0,102,0}
\definecolor{darkteal}{RGB}{0,102,102}
\definecolor{darkblue}{RGB}{0,51,153}
\definecolor{darkpurple}{RGB}{75,0,130}
\definecolor{lightred}{RGB}{255,245,245}
\definecolor{lightorange}{RGB}{255,235,200}
\definecolor{lightteal}{RGB}{245,255,255}
\definecolor{lightgreen}{RGB}{245,245,245}
\definecolor{lightblue}{RGB}{245,245,255}
\definecolor{lightpurple}{RGB}{245,245,255}

\title{\bfseries SoK: The Practical Robustness Frontier: Cost-Aware Vulnerability Analysis for Deepfake Detectors}
\begin{document}
\maketitle
\begin{abstract}

Deepfake detection is a natural target for adversarial examples: digital data that are meant to fool both humans and detection algorithms alike. Yet adversarial robustness studies for visual face-forgery detection remain fragmented across isolated attacks, detector families, and defenses. In this Systematization of Knowledge (SoK), we evaluate 15 detectors across four families (Naive CNNs, Spatial, Frequency, and Video) and nine representative defenses on FaceForensics++ (FF++) and a modified DF40 benchmark spanning 23 modern face-swapping and face-reenactment pipelines. We introduce the \emph{Practical Robustness Frontier (PRF)}, which tracks Attack Success Rate (ASR) as a function of query budget (zero-query transfer, low-query score-based probing, high-query hard-label estimation, and adaptive white-box attacks) and uses thresholds to quantify when detectors become operationally vulnerable.

Across both datasets, zero-query transfer already threatens closed-API deployments (reaching 90.0\% median ASR within Frequency detectors on modified DF40 and exposing CLIP--Effort backbone leakage). Under low-query attacks, frequency-aware detectors break earliest, while tightly coupled video architectures (I3D, TimeSformer, and TALL) delay black-box convergence by more than 3.6x on FF++ and more than 4.4x on modified DF40 relative to Naive CNNs (remaining right-censored beyond 25,000 queries). Representative defenses provide bounded early-query protection on tightly coupled video models, but none preserves reliable robustness across sustained querying, modified DF40, or adaptive attacks. Future evaluations should therefore report cost-aware attack frontiers under realistic deployment constraints.

\end{abstract}


\section{Introduction}
\label{sec:introduction}

Deepfakes are increasingly used for social engineering, biometric fraud, and non-consensual synthetic media~\cite{ajder2019state,iproov2024faceswap,sas2026fraud}. In response, the security community has developed many deepfake detection methods utilizing diverse spatial, spectral and spatiotemporal information~\cite{wang2025deepfake_detection_reliability_survey, laurier2024cat_mouse_diffusion_detection, chandra2025deepfake}. Despite significant architectural advancements, the evaluation of deepfake detectors remains misaligned with real-world security threats.

Recent benchmarks and Systematization of Knowledge (SoK) efforts~\cite{le2025sok, chandra2025deepfake} have mapped the \emph{generalization gap}, evaluating how detectors degrade on unseen generation tools (e.g., training on FaceSwap videos and testing on diffusion-based fakes).
However, even a detector that generalizes to unseen generators remains vulnerable to adversarial evasion. We focus on visual face-forgery (deepfake) detection across FaceForensics++ (FF++)~\cite{rossler2019faceforensics} and modified DF40~\cite{yan2024df40}. Unlike object or action recognition, a realistic fake face matches a real one in overall shape and motion. Detectors must rely on subtle traces that overlap in magnitude with small perturbations. Many also use specialized forensic cues that create distinct attack surfaces. Hardening models against small perturbations can erase these traces. Robustness findings from general vision tasks therefore do not automatically transfer here.

Prior work has shown that deepfake detectors are vulnerable to adversarial examples~\cite{hussain2021adversarial,laurier2024cat_mouse_diffusion_detection,ShahriyarRobust}. These studies leave open a key question: how much access is required to make evasion practical? A detector that fails under a strong white-box attack, such as AutoAttack~\cite{croce2020reliable} at $\epsilon=8/255$,
and a detector that fails after a few black-box queries present different operational risks~\cite{ilyas2018black,sahu2021lowquery,suya2024pitfalls}. Against deployed detection systems, adversaries will likely face defenses seeking to prevent attackers from using the detector as an oracle to help create videos that bypass it. These may include hiding classifier outputs other than real/fake binary labels, rate limits on using the detector and monitoring of unusual query patterns~\cite{ilyas2018black,andriushchenko2020square}. Even unprotected systems would use rate limits to keep costs constrained or charge users per query.

These constraints make the \emph{accessibility} of a vulnerability central: two detectors may have similar white-box failure rates, yet one may approach that failure ceiling after tens of black-box queries while another may require thousands. Robustness evaluation thus should not only test \emph{whether} a vulnerability exists but also \emph{how much feedback and interaction are required to exploit it}.

Prior adversarial studies in media forensics evaluate isolated combinations of detectors, attacks, and defenses at fixed budgets, obscuring how architectural priors interact with attacker access constraints. To systematize this landscape and bridge static benchmarks with operational security, we introduce the \textbf{Practical Robustness Frontier (PRF)}. Under a specified perturbation bound $\epsilon$ and API feedback model (continuous scores vs.\ hard binary labels), the PRF characterizes how a detector's Attack Success Rate (ASR) and AUC evolve as a function of target queries $Q$, tracing the full cost curve from zero-query offline transfer ($Q=0$) through rate-limited probing ($Q \le 1{,}000$) to high-query boundary estimation ($Q \le 25{,}000$).
We summarize the PRF using three classes of diagnostics:
\begin{enumerate}

    \item \textbf{Zero-Query Transfer:} The ASR achieved by adversarial examples crafted on a surrogate model and evaluated on the target without any target queries. This measures whether closed-API restrictions can be bypassed.

    \item \textbf{Early-Break Thresholds:} The query budgets at which ASR first reaches \textit{Leakage} ($5\%$), \textit{Practical Break} ($20\%$) and \textit{Catastrophic Break} ($50\%$), capturing when evasion becomes measurable, operationally significant, or severe.
    \item \textbf{High-Query Convergence ($Q_{95}$):} The query budget required for a black-box attacker to reach 95\% of the model's white-box failure ceiling, measuring how quickly black-box attacks approach the strongest measured white-box vulnerability.
\end{enumerate}

\textbf{Research Questions (RQs).}
\label{subsec:rqs}
This SoK pivots the scientific focus from the binary question of ``Can this detector be broken?'' to the operational question of ``How efficiently can it be broken and how do defenses change the required query budget?'' We highlight that cost here means the ability to bypass rate-limits and other defenses rather than just effort or time.
We systematically evaluate the practical robustness of deepfake detection guided by three core research questions:

\begin{itemize}
\item \textbf{RQ1:} How do different detector architectures shape adversarial vulnerability across zero-query, low-query and high-query threat models?

\item \textbf{RQ2:} What does a cost-aware evaluation reveal that is hidden by single-point attack success rates?

\item \textbf{RQ3:} How do representative defenses shift the Practical Robustness Frontier under query-bounded attacks?
\end{itemize}

\textbf{Contributions.}
\label{subsec:contributions}
To address these questions, we make the following contributions:

\begin{enumerate}
\item \textbf{Three-axis systematization.} Across FF++ and modified DF40, we organize 15 detectors in four families (Naive Convolutional Neural Network [CNN], Spatial, Frequency, and Video), including state-of-the-art (SOTA) Effort~\cite{yan2025effort}, TSN~\cite{shen2026tsn}, and TALL~\cite{xu2023tall}, across four attacker access tiers and nine defenses spanning adversarial training, boundary shaping, and purification.

\item \textbf{Practical Robustness Frontier (PRF).} We propose a cost-aware evaluation framework mapping ASR and ROC-AUC against query budget $Q$ via zero-query transfer, discrete early-break thresholds, and high-query convergence ($Q_{95}$) relative to a matched empirical white-box reference.

\item \textbf{Architecture-level vulnerability findings.} Across both corpora, zero-query transfer threatens closed APIs (including within-Frequency transfer and CLIP--Effort leakage), spectral priors accelerate low-query evasion even in TSN, and tight temporal coupling (I3D, TimeSformer, TALL) delays convergence far better than frame models or loosely coupled video adapters (XCLIP).

\item \textbf{Operational defense limits.} Defenses provide bounded early-query protection on tightly coupled video backbones (e.g., TALL--AFSL stays below Practical Break through $1{,}500$ queries on FF++), yet most frame-level pairings and all modified-DF40 pairs drop below random-guessing AUC within $1{,}500$--$5{,}000$ queries, sustained querying ($25{,}000$ queries) breaks all families, and adaptive attacks degrade every defense further.
\end{enumerate}

\section{Background and Related Work}
\label{sec:background}
\subsection{Deepfake Generation and Artifacts}
\label{subsec:forgery_generation}
Deepfake generation methods differ in the artifacts they tend to leave and these artifacts have shaped the design of forensic detectors~\cite{verdoliva2020media,tolosana2020deepfakes}. Early autoencoders such as DeepFaceLab~\cite{perov2020deepfacelab} often require alignment, warping, blending and post-processing steps that can introduce spatial boundary artifacts and temporal flicker~\cite{li2020face}. GAN-based synthesis improved photorealism, but common generator and upsampling architectures have been shown to leave spectral fingerprints and frequency-domain irregularities~\cite{karras2019stylegan,frank2020leveraging,durall2020watch}. Diffusion and latent-diffusion models avoid some GAN-specific upsampling artifacts, but may introduce other detectable traces, including reconstruction-error cues exploited by DIRE~\cite{rombach2022high,wang2023dire}. More broadly, synthetic media may exhibit geometric, semantic, or temporal inconsistencies when the generation pipeline does not explicitly enforce those constraints~\cite{pei2026deepfake,nirkin2022face,gu2021spatiotemporal}. To capture this breadth beyond classical four-method benchmarks, the DF40 dataset~\cite{yan2024df40} aggregates 40 modern synthesis techniques spanning face-swapping, face-reenactment, entire-face synthesis, and face editing. These shifting artifacts motivate our analysis of how detector inductive biases affect adversarial robustness across attacks and generator eras.

\subsection{Deepfake Detection}
\label{subsec:detection_paradigms}

Deepfake detectors differ in the forensic evidence they are designed, or trained, to exploit. Some detectors learn frame-level RGB cues from manipulated images~\cite{rossler2019faceforensics,tan2019efficientnet}, while others encode stronger priors about spatial artifacts such as blending, warping, or texture inconsistencies~\cite{li2018exposing_fwa}, or about spectral traces left by synthesis pipelines~\cite{qian2020thinking,luo2021generalizing}. Recent state-of-the-art detectors further incorporate orthogonal Singular Value Decomposition (SVD) over vision foundation models (Effort~\cite{yan2025effort}), multi-branch frequency representations (TSN~\cite{shen2026tsn}), and thumbnail-layout spatiotemporal transformers (TALL~\cite{xu2023tall}) to improve cross-generator generalization. Prior work has shown that detectors can achieve strong in-distribution accuracy while relying on non-causal shortcuts tied to generator, compression, identity, or acquisition artifacts, limiting cross-dataset generalization~\cite{tariq2021one,xu2024analyzing}.

For adversarial robustness, these forensic cues matter because they also shape the attacker's optimization problem. Explicit priors can improve detection when the expected artifact is present, but they can also create predictable attack surfaces when the attack basis aligns with the detector's cue space. Conversely, detectors that aggregate evidence across time may impose additional constraints on adversarial perturbations by requiring a sequence-level decision to be fooled. Section~\ref{subsec:taxonomy} formalizes this intuition into the detector taxonomy used throughout our PRF evaluation.

\subsection{Adversarial Attacks on Vision Models}
\label{subsec:adversarial_attacks}
Adversarial examples are inputs modified by a small perturbation $\delta$, often constrained by $\|\delta\|_p \le \epsilon$, to change a model's prediction while preserving perceptual similarity~\cite{szegedy2013intriguing,goodfellow2014explaining,madry2018towards}. Attacks are commonly distinguished by the adversary's access to the target model. In white-box attacks, the adversary has access to model parameters and gradients, enabling direct gradient-based optimization~\cite{madry2018towards,carlini2017towards}. In black-box attacks, the adversary relies on queries, which may return confidence scores, logits, or only hard labels~\cite{ilyas2018black,guo2019simple,chen2020hopskipjump}. Transfer attacks are an even lower-interaction case, where adversarial examples are crafted on a surrogate model and evaluated on the target without target queries~\cite{papernot2017practical,liu2016delving,tramer2018ensemble}.

\subsection{Adversarial Defenses}
\label{subsec:adversarial_defenses}

Adversarial defenses aim to harden the classifier, reshape the decision space, or transform inputs before classification. Adversarial training hardens the classifier by training on adversarially perturbed examples, but often introduces a trade-off between clean and robust performance~\cite{madry2018towards,tsipras2018robustness}. Other defenses modify the decision geometry by adding auxiliary regions or labels that make boundary crossing more difficult~\cite{barton2025padnet,levi2024splitting}, while purification defenses preprocess inputs to remove adversarial perturbations before classification~\cite{Samangouei2018DefenseGANPC,song2018pixeldefend,nie2022Diffpure,shahriyar2025ivory}.

These approaches raise different evaluation challenges. Training-based defenses should be assessed not only by aggregate robust accuracy, but also by false accepts, clean utility and query-bounded robustness. Transformation-based and stochastic defenses require adaptive evaluation, since apparent robustness can result from gradient obfuscation rather than genuine resistance~\cite{athalye2018obfuscated,carlini2019evaluating,tramer2020adaptive}. Section~\ref{sec:defense_analysis} evaluates representative defenses from each family under the PRF framework.

\subsection{Related SoK and Survey Works}
\label{subsec:related_work}

Prior surveys and benchmarks have made substantial progress in organizing the deepfake detection literature, but their primary focus has been generalization rather than adversarial robustness. Foundational surveys catalog manipulation techniques, datasets and forensic countermeasures~\cite{tolosana2020deepfakes,mirsky2021creation,juefei2022countering}. More recent benchmarking efforts evaluate detector performance across datasets, manipulation methods and deployment-relevant base-rate assumptions~\cite{le2025sok,layton2024sok}. These works are complementary to ours: they clarify how detectors behave under distribution shift and realistic prevalence, but they do not address adversarial evasion.

A smaller body of work directly studies adversarial attacks on deepfake detectors, including white-box, black-box and transfer attacks~\cite{gandhi2020adversarial,hussain2021adversarial,vo2022adversarial}. These studies establish that 
detectors are vulnerable, adversarial examples can transfer across detectors, and black-box attacks can reduce detector performance. However, they generally report attack success under a fixed setting, rather than measuring how success changes with attacker access and query budget. As a result, they do not show how quickly different detector families fail, how much querying is needed to approach worst-case failure, or whether defenses remain effective against adaptive attacks.

Our SoK addresses this gap through a unified taxonomy and cost-aware synthesis across three coupled pillars (contrasted with prior work in Table~\ref{tab:sok_comparison}): (1) \emph{forensic cue extraction} across 15 architectures in four detector families over both FF++ and modified DF40, (2) \emph{attacker interaction and feedback constraints} spanning zero-query, low-query score-based, high-query hard-label, and white-box regimes, and (3) \emph{defensive interventions} across adversarial training, boundary shaping, and purification under adaptive stress tests. Rather than benchmarking models at a single operating point, this systematization characterizes how detector families differ in query efficiency and where defenses that hold under static evaluation fall short under realistic query budgets.

\begin{table}[t]
\centering
\scriptsize
\setlength{\tabcolsep}{2.4pt}
\caption{\textbf{Positioning of Our SoK Against Prior Deepfake Surveys, Benchmarks, and Adversarial Studies.} Symbols denote full coverage ($\checkmark$), partial/single-setting coverage ($\circ$), and not covered (--).} \label{tab:sok_comparison}
\resizebox{\columnwidth}{!}{\begin{tabular}{@{}llcccccc@{}}
\toprule
\textbf{Work} &
\textbf{Scope (Families)} &
\textbf{\begin{tabular}[c]{@{}c@{}}SOTA\\Det.\end{tabular}} &
\textbf{\begin{tabular}[c]{@{}c@{}}FF++ \&\\DF40\end{tabular}} &
\textbf{\begin{tabular}[c]{@{}c@{}}Zero-\\Query\end{tabular}} &
\textbf{\begin{tabular}[c]{@{}c@{}}Query\\PRF\end{tabular}} &
\textbf{Def.} &
\textbf{\begin{tabular}[c]{@{}c@{}}Adapt.\\Eval.\end{tabular}} \\
\midrule
Tolosana et al.~\cite{tolosana2020deepfakes} ('20) & Survey (Spat./Temp.) & -- & -- & -- & -- & -- & -- \\
Verdoliva~\cite{verdoliva2020media} ('20) & Survey (Forensic cues) & -- & -- & -- & -- & -- & -- \\
Gandhi \& Jain~\cite{gandhi2020adversarial} ('20) & Adv.\ Study (Naive CNNs) & -- & -- & $\circ$ & -- & $\circ$ & -- \\
Hussain et al.~\cite{hussain2021adversarial} ('21) & Adv.\ Study (Naive CNNs) & -- & -- & $\circ$ & -- & -- & -- \\
Vo et al.~\cite{vo2022adversarial} ('22) & Adv.\ Study (CNN/Spat.) & -- & -- & $\circ$ & -- & -- & -- \\
Layton et al.~\cite{layton2024sok} ('24) & SoK: Data (Dataset audit) & -- & -- & -- & -- & -- & -- \\
Le et al.~\cite{le2025sok} ('25) & SoK: Gen.\ (4 families) & $\circ$ & -- & -- & -- & -- & -- \\
\midrule
\textbf{This SoK} & \textbf{SoK: Adv.\ (4 fam., 15)} & $\checkmark$ & $\checkmark$ & $\checkmark$ & $\checkmark$ & $\checkmark$ & $\checkmark$ \\
\bottomrule
\end{tabular}}
\end{table}

\section{Systematization of Deepfake Detectors}
\label{sec:systematization}
To evaluate adversarial robustness across detector designs, we first define a controlled suite of target models.
We aim to select models that represent distinct forensic assumptions while remaining reproducible under a common training and evaluation pipeline.

Our scope is visual face-forgery detection rather than synthetic-media detection in full generality. We use this setting because it offers established datasets, reproducible detector implementations and a diverse set of architectural families that can be evaluated under a common adversarial protocol. This scope is also important in practice: face-swap and face-forgery attacks are prominent in remote identity verification and online abuse, including biometric fraud and non-consensual synthetic media~\cite{iproov2024faceswap,ajder2019state}. Accordingly, when extending beyond FaceForensics++ to DF40~\cite{yan2024df40}, we evaluate a \emph{modified DF40} benchmark that retains all 10 Face-Swapping (FS) and 13 Face-Reenactment (FR) forgery techniques while excluding the Entire Face Synthesis (EFS) and Face Editing (FE) categories as well as DF40's open-set evaluation protocol.

\subsection{A Bias-Diverse Detector Suite}
\label{subsec:taxonomy}

Frameworks like DeepfakeBench~\cite{yan2023deepfakebench} standardize evaluation, yet testing many similar models obscures how architecture shapes vulnerability. We therefore prioritize \emph{bias diversity} across four families: \textbf{Naive CNNs}, \textbf{Spatial}, \textbf{Frequency}, and \textbf{Video} detectors. These groups are not strictly disjoint, but they organize how forensic priors affect transfer, query cost, and the PRF.

Table~\ref{tab:detector_taxonomy} lists our 15 selected models chosen for bias diversity, pipeline reproducibility, and meaningful clean performance on FF++~\cite{rossler2019faceforensics} and modified DF40~\cite{yan2024df40} (retaining distinctive lower-AUC baselines like Meso4Inception and FWA to separate capacity from raw accuracy). Pairing classic baselines with recent foundation, spectral, and video models (\textbf{Effort}, \textbf{TSN}, and \textbf{TALL} alongside CLIP, TimeSformer, and XCLIP) tests whether resilience stems from pretraining scale or tight spatiotemporal coupling. Full architecture details appear in Appendix~\ref{app:detection_architectures}.

\begin{table*}[t]
\centering
\caption{\textbf{Taxonomy of Target Detection Architectures.} We group 15 detectors into four bias-diverse families spanning classic CNN/forensic baselines and recent foundation, spectral, and video architectures. Ref.\ Venue and Year denote the cited detector or backbone paper.}\label{tab:detector_taxonomy}
\resizebox{\textwidth}{!}{
\begin{tabular}{@{}llcclccc@{}}
\toprule
\textbf{\begin{tabular}[c]{@{}l@{}}Focus of\\ Methodology\end{tabular}} &
\textbf{Detector Name} &
\textbf{Ref.\ Venue} &
\textbf{Year} &
\textbf{Key Techniques} &
\textbf{\begin{tabular}[c]{@{}c@{}}Input /\\ Coupling\end{tabular}} &
\textbf{\begin{tabular}[c]{@{}c@{}}FF++ \\ Clean AUC\end{tabular}} &
\textbf{\begin{tabular}[c]{@{}c@{}}Mod.\ DF40\\ Clean AUC\end{tabular}} \\ \midrule

\multirow{3}{*}{\textbf{\begin{tabular}[c]{@{}l@{}}Naive\\ CNNs\end{tabular}}}
& Xception~\cite{rossler2019faceforensics} & ICCV & 2019 & Depthwise separable CNN without explicit forensic preprocessing & Frame 2D & 0.976 & 0.796 \\
& EfficientNet-B4~\cite{tan2019efficientnet} & ICML & 2019 & Compound-scaled CNN for efficient frame-level classification & Frame 2D & 0.970 & 0.876 \\
& Meso4Inception~\cite{afchar2018mesonet} & WIFS & 2018 & Compact shallow CNN with multi-scale Inception modules & Frame 2D & 0.786 & 0.800 \\ \midrule

\multirow{4}{*}{\textbf{\begin{tabular}[c]{@{}l@{}}Spatial\\ Detectors\end{tabular}}}
& FWA~\cite{li2018exposing_fwa} & CVPRW & 2019 & Detection of affine face warping and blending artifacts & Frame 2D & 0.939 & 0.580 \\
& IID~\cite{liang2022exploring} & ECCV & 2022 & Disentanglement of identity-related features and manipulation cues & Frame 2D & 0.916 & 0.814 \\
& CLIP~\cite{radford2021learning} & ICML & 2021 & Vision-language pretrained representation learning & Frame ViT & 0.839 & 0.850 \\
& Effort~\cite{yan2025effort} & ICML & 2025 & SVD orthogonal subspace decomposition on CLIP ViT-L/14 & Frame ViT & 0.983 & 0.908 \\ \midrule

\multirow{4}{*}{\textbf{\begin{tabular}[c]{@{}l@{}}Frequency\\ Detectors\end{tabular}}}
& F3Net~\cite{qian2020thinking} & ECCV & 2020 & Learnable frequency decomposition and local frequency statistics & Frame Spec. & 0.978 & 0.809 \\
& SPSL~\cite{liu2021spatial} & CVPR & 2021 & Spatial-phase analysis of generative upsampling artifacts & Frame Phase & 0.929 & 0.852 \\
& SRM~\cite{luo2021generalizing} & CVPR & 2021 & High-frequency residual filters inspired by steganalysis & Frame Resid. & 0.965 & 0.846 \\
& TSN~\cite{shen2026tsn} & TDSC & 2026 & Frequency-aware triple-branch spectral representation network & Frame Spec. & 0.973 & 0.750 \\ \midrule

\multirow{4}{*}{\textbf{\begin{tabular}[c]{@{}l@{}}Video\\ Detectors\end{tabular}}}
& I3D~\cite{carreira2017quo} & CVPR & 2017 & 3D convolutional aggregation over temporal volumes & Clip 3D-CNN & 0.968 & 0.927 \\
& TimeSformer~\cite{bertasius2021is} & ICML & 2021 & Divided space-time attention over video clips & Clip ST-Attn & 0.969 & 0.954 \\
& XCLIP~\cite{ni2022expanding} & ECCV & 2022 & Video-language model with cross-frame communication & Clip 2D+Msg & 0.959 & 0.951 \\
& TALL~\cite{xu2023tall} & ICCV & 2023 & Thumbnail layout ($2\times 2$ frame grid) with Swin attention & Clip Thumb. & 0.981 & 0.974 \\ \bottomrule
\end{tabular}
}
\end{table*}

\subsection{The Cost-Constrained Threat Model}
\label{subsec:threat_model}

White-box attacks are useful for estimating a strong empirical vulnerability reference, but they are insufficient for characterizing deployed deepfake detection systems. In operational settings, detectors may be exposed through APIs that impose monetary costs, rate limits,
hard-label outputs, or query monitoring~\cite{ilyas2018black,chen2020stateful}. We therefore organize the adversarial landscape by the attacker's query budget and access to feedback.

\subsubsection{Zero-Query (Gray-Box) Transferability}
\label{subsubsec:zero_query}
In the zero-query setting, the adversary has no interaction with the target detector during attack construction. Instead, the adversary crafts perturbations offline against a surrogate model and submits the resulting examples to the target once. This setting captures transfer-based evasion, where adversarial examples generated for one model can remain effective against another~\cite{liu2016delving}. In our SoK, zero-query transfer is diagnostic: successful transfer suggests that the surrogate and target rely on overlapping non-robust features or related inductive biases~\cite{ilyas2019adversarial}, while weaker transfer suggests less alignment between the surrogate attack and the target decision rule. We instantiate this tier using strong white-box attacks on the surrogate, AutoAttack~\cite{croce2020reliable} and Carlini--Wagner (C\&W)~\cite{carlini2017towards}, and evaluate the transferred examples on the target.

\subsubsection{Low-Query Black-Box (1--1,000 Queries)}
\label{subsubsec:low_query}
This tier models an interactive attacker capped at $1{,}000$ queries per input under rate limits, query fees, or stateful monitoring~\cite{ilyas2018black,chen2020stateful}, paired with two feedback models:
\begin{itemize}
    \item \textbf{Score-Based (SimBA-DCT):} When an API exposes confidence scores, every query guides search. We use SimBA~\cite{guo2019simple} in the low-frequency Discrete Cosine Transform (DCT) basis (\texttt{freq\_dim}~$=16$, sampling $768$ spectral coordinates per frame; Appendix~\ref{app:attack_hyperparameter}) to test whether spectral directions enable rapid evasion under rate limits.
    \item \textbf{Decision-Based (HSJ):} When a hardened API returns only binary real/fake labels, the attacker locates the boundary by binary search and estimates its normal through Monte Carlo sampling. We instantiate this with HopSkipJump (HSJ)~\cite{chen2020hopskipjump} in $\ell_2$ and $\ell_\infty$ variants (overlapping SimBA-DCT vs.\ HSJ sweeps in Appendix~\ref{app:attack_hyperparameter}).
\end{itemize}

\subsubsection{High-Query Convergence (1k--25k Queries)}
\label{subsubsec:high_query}
\begin{figure*}[t]
  \centering
  \includegraphics[width=\textwidth]{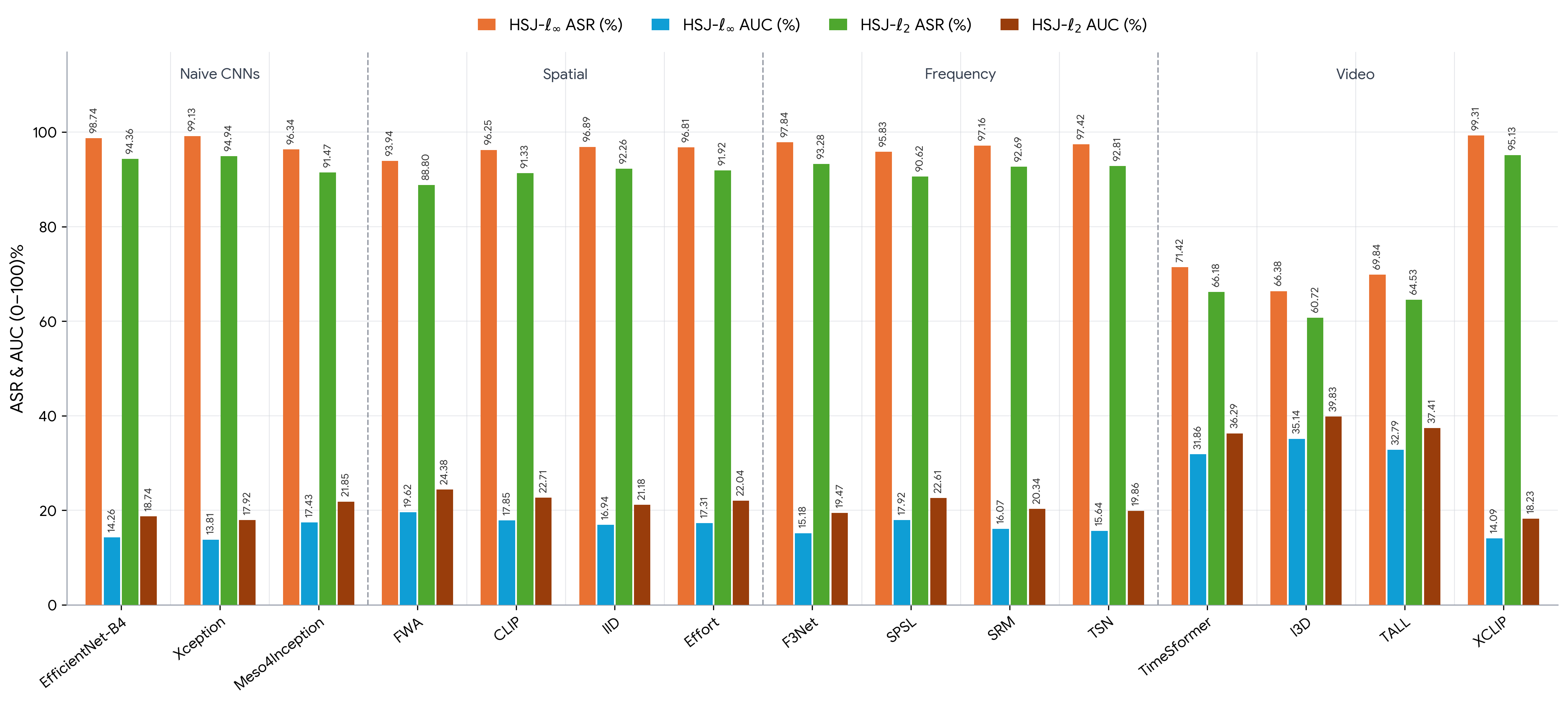}
  \caption{\textbf{HSJ-$\ell_\infty$ vs.\ HSJ-$\ell_2$ at 25,000 queries.}
  HSJ-$\ell_\infty$ yields higher ASR than HSJ-$\ell_2$ across all evaluated models, showing that norm choice materially affects high-query PRF estimates (15-model family means in Table~\ref{tab:mode-sensitivity}).}
  \label{fig:hsj_linf_vs_l2}
\end{figure*}

Even behind hard labels, a patient attacker can issue thousands of queries against weakly monitored endpoints, Sybil accounts, or local binaries. We stress-test this $1{,}000$--$25{,}000$ query regime with HSJ-$\ell_\infty$, which preserves hard-label feedback, matches our $\ell_\infty$ white-box geometry, and outperforms HSJ-$\ell_2$ (Appendix~Fig.~\ref{fig:hsj_linf_vs_l2}), enabling direct $Q_{95}$ measurement.

\subsubsection{White-Box and Adaptive Threat Models}
\label{subsubsec:white_box}
Finally, we evaluate a white-box adversary with access to the detector's parameters and gradients. This tier provides an empirical reference ceiling, denoted $ASR_{\mathrm{WB}}$, against which black-box convergence can be compared. For undefended detectors, we use a binary-compatible AutoAttack-based ensemble comprising APGD-CE and Square Attack~\cite{croce2020reliable} (settings in Appendix~\ref{app:attack_hyperparameter}), reducing dependence on manual hyperparameter tuning. For defenses that introduce stochasticity, input transformations, or non-differentiable components, standard gradients may yield misleading robustness estimates. We therefore use Expectation over Transformation (EOT)~\cite{athalye2018synthesizing} and Backward Pass Differentiable Approximation (BPDA)~\cite{athalye2018obfuscated}, following established guidance on adaptive defense evaluation~\cite{tramer2020adaptive}.

\subsection{Evaluation Metrics}

\label{subsec:evaluation_metrics}

Static metrics such as clean AUC or white-box ASR capture only one operating point. We therefore introduce the \textbf{Practical Robustness Frontier (PRF)}, which maps attack success against query budget $Q$. For detector $f_\theta$ and attack $A(x_i,f_\theta,Q)$ limited to at most $Q$ target queries, black-box ASR is
\begin{equation}
ASR_{\mathrm{BB}}(Q) =
\frac{1}{N}\sum_{i=1}^{N}
\mathbb{I}\left[f_\theta(A(x_i,f_\theta,Q)) \neq y_i\right].\nonumber
\end{equation}
For $Q>0$, the PRF plots untargeted $ASR_{\mathrm{BB}}(Q)$ and attacked-set ROC-AUC against $\log_{10}(Q)$; zero-query transfer is reported separately.

\textbf{Cohorts and denominators:} FF++ tests use the full 700-video split (140 real, 560 fake), and modified DF40 tests use per-method cohorts across all 23 FS/FR pipelines (Appendix~\ref{app:dataset_infrastructure}). Untargeted ART attacks run over the full test split for attacked-set ROC-AUC (so initially misclassified clips can flip back toward their true class). In contrast, untargeted ASR (including zero-query transfer) is computed strictly over the target's clean-correct videos ($N_{\mathrm{cc}}$) at its validation-calibrated threshold, averaged over three random seeds (with $Q_\tau$ and $Q_{95}$ read from the seed-averaged curve). Attacked ROC-AUC below $0.5$ reflects inverted score ranking rather than a false-accept rate. For adaptive defense stress tests (Appendices~\ref{app:purification_boundary_permodel}--\ref{app:adaptive-boundary-defenses}), we additionally report \emph{fake-to-real semantic ASR} ($\mathrm{ASR}_{\mathrm{F2R}}$) on clean-correct fakes.

We summarize the PRF with three diagnostics. First, \textit{zero-query transfer} measures offline surrogate-to-target ASR and AUC drop with zero target queries. Second, \textit{early-break thresholds} record when evasion becomes measurable, operational, or severe:
\begin{equation}
Q_{\tau} = \min \left\{ Q \in \mathbb{N} \mid ASR_{\mathrm{BB}}(Q) \ge \tau \right\},\nonumber
\end{equation}
for $\tau \in \{0.05,0.20,0.50\}$, termed \textit{Leakage} ($5\%$), \textit{Practical Break} ($20\%$), and \textit{Catastrophic Break} ($50\%$). We evaluate $ASR_{\mathrm{BB}}(Q)$ at eight discrete milestones $Q \in \{10, 25, 50, 100, 250, 500, 750, 1{,}000\}$ and report milestone crossing intervals. Third, \textbf{$Q_{95}$} measures convergence to the matched white-box reference $ASR_{\mathrm{WB}}$:
\begin{equation}
Q_{95} =
\min \left\{ Q \in \mathbb{N} \mid ASR_{\mathrm{BB}}(Q) \ge 0.95 \times ASR_{\mathrm{WB}} \right\},\nonumber
\end{equation}
reported as right-censored ($Q_{95} > Q_{\max}$) if unreached. Under matched models, splits, and $\epsilon$, white-box access provides exact gradients~\cite{athalye2018obfuscated,carlini2019evaluating}, so $ASR_{\mathrm{WB}}$ serves as an \emph{empirical reference ceiling} (not a certified bound) normalizing baseline vulnerability. Family tables report medians with interquartile or min--max spans (per-model tables in Appendices~\ref{app:df40_zero_query}--\ref{app:purification_boundary_permodel}).

\section{Evaluation Protocol}
\label{sec:evaluation_settings}

This section summarizes the training, inference, dataset and attack protocols used to construct the Practical Robustness Frontier (PRF). Our goal is to make the evaluation pipeline reproducible and to reduce confounding from
inconsistent preprocessing, model weights, or attack configurations.
Appendix~\ref{app:ART} details the DeepfakeBench--ART integration and dual-dataset infrastructure, and Appendix~\ref{app:attack_hyperparameter} reports complete attack hyperparameters and overlapping query sweeps.

\subsection{Training}

\label{subsec:model_weights}

We build on \textit{DeepfakeBench}~\cite{yan2023deepfakebench} for standardized preprocessing and detector implementations. Rather than mixing heterogeneous third-party weights, we train or fine-tune all 15 detectors from scratch or architecture-specified ImageNet/video/CLIP pretraining under identical $256\times 256$ face alignment and 32-frame-per-video extraction on two corpora (details in Appendix~\ref{app:dataset_infrastructure}):
\begin{itemize}
    \item \textbf{FaceForensics++ (FF++ c23)~\cite{rossler2019faceforensics}:} Real videos and four manipulations using the official video-disjoint 720/140/140 splits ($3{,}600/700/700$ train/val/test videos; frame counts in Appendix~\ref{app:dataset_infrastructure} and identity-overlap caveats in Section~\ref{subsec:limitations}).
    \item \textbf{Modified DF40~\cite{yan2024df40}:} All 10 Face-Swapping (FS) and 13 Face-Reenactment (FR) pipelines (excluding EFS and FE, which contain DF40's diffusion methods, and open-set splits; full manifest in Table~\ref{tab:df40_manifest}). We enforce source-video-disjoint partitions within modified DF40, pair each method's test fakes with held-out source-domain reals, and macro-average across the 23 methods. Cross-corpus source disjointness from FF++ surrogate training was not established, so FF++$\rightarrow$DF40 results measure cross-corpus surrogate transfer and do not imply generalization to unseen source footage.
\end{itemize}
All attacks run on held-out test splits (clean AUCs in Table~\ref{tab:detector_taxonomy}). Base-detector training follows standardized DeepfakeBench recipes, and all nine defenses use the training schedules and default hyperparameters from their original papers.

\subsection{Inference}
\label{subsec:inference_and_hyperparameters}

We integrate DeepfakeBench with the Adversarial Robustness Toolbox (ART)~\cite{nicolae2018adversarial} through a unified wrapper (Appendix~\ref{app:ART}). All 15 models share one 32-frame clip interface, with videos yielding $<32$ detected crops edge-padded via last-valid-frame repetition:
\begin{itemize}
    \item \textbf{Frame-Level Detectors (11 Models):} Each model scores $(3,256,256)$ crops across $T=32$ frames. Deployed probabilities, ROC-AUC, black-box queries, and final ASR use DeepfakeBench's frame-probability average $\bar{p} = \frac{1}{T}\sum_{t=1}^{T}\sigma(z_t)$. Gradient-based white-box optimization uses the sigmoid of the mean frame logit, $\sigma(\frac{1}{T}\sum_{t=1}^{T} z_t)$, as a smooth differentiable surrogate over the 32-frame tensor under $\|\delta\|_\infty \le \epsilon$. This surrogate achieves near-saturated white-box ASR ($98.0$--$99.8\%$) under the deployed rule on undefended detectors, and we interpret $Q_{95}$ relative to this measured empirical reference.
    \item \textbf{Video Detectors (4 Models):} I3D (3D-CNN), TimeSformer and XCLIP (32-frame patch sequences), and TALL-Swin (8 consecutive $2\times 2$ four-frame thumbnail grids with mean-pooled grid logits) ingest the full $(32,3,256,256)$ tensor and emit one clip logit. Both white-box and black-box attacks optimize directly over this 4D tensor.
\end{itemize}

White-box attacks use $\ell_\infty$ bound $\epsilon=8/255$ unless noted. Low-query attacks are capped at $Q_{\max}=1{,}000$, and high-query HSJ-$\ell_\infty$ extends to $Q_{\max}=25{,}000$. SimBA-DCT uses step $\epsilon_{\mathrm{step}}=0.02$ over the $16\times 16$ low-frequency DCT block (\texttt{freq\_dim}~$=16$) clipped to $\|\delta\|_\infty \le 8/255$. Full hyperparameters, query accounting, and paired mode checks (SimBA-DCT vs.\ Pixel and HSJ-$\ell_\infty$ vs.\ $\ell_2$) appear in Appendix~\ref{app:attack_hyperparameter}.

\section{Vulnerability Analysis}
\label{sec:vulnerability}

\subsection{Zero-Query Transferability}
\label{subsec:zero_query_threat}

In zero-query transfer, the attacker never queries target detector $f_t$ during optimization; instead, perturbations are crafted offline against a local surrogate $f_s$ and submitted once to $f_t$~\cite{papernot2017practical,tramer2018ensemble}. High transferability bypasses rate limits and query monitoring by shifting optimization offline.

We evaluate all $15 \times 15$ source$\rightarrow$target pairs across our model suite on both FaceForensics++ and modified DF40 (210 non-diagonal pairs per within-corpus attack), plus all 225 FF++$\rightarrow$DF40 cross-corpus surrogate transfer pairs. For each surrogate, we craft adversarial examples under identical hyperparameters on both datasets using AutoAttack (APGD-CE + Square, $\ell_\infty, \epsilon=8/255$)~\cite{croce2020reliable} alongside CW-$\ell_\infty$ and CW-$\ell_2$ ($\kappa=0$, 100 iterations, $\mathrm{lr}=0.01$)~\cite{carlini2017towards} (Appendix~\ref{app:attack_hyperparameter}).

Table~\ref{tab:unified-family-transfer}
reports untargeted ASR and attacked-set ROC-AUC after transfer, aggregated across the four detector families for Within-FF++ and cross-corpus surrogate transfer (FF++$\rightarrow$DF40) across all three surrogate attacks (Within-Modified DF40 family medians and full $15\times 15$ pairwise matrices appear in Appendix~\ref{app:df40_zero_query}). This family-level view identifies which architectural paradigms share transferable adversarial features.

\begin{table*}[t]
\centering
\scriptsize
\setlength{\tabcolsep}{4.2pt}
\caption{\textbf{Dual-Corpus Zero-Query Transferability Matrix (Median Untargeted ASR\% / Attacked ROC-AUC).} Non-diagonal surrogate$\rightarrow$target family medians across 15 detectors for Within-FF++ (top; see Fig.~\ref{fig:within-family-transfer-summary}) and cross-corpus FF++$\rightarrow$DF40 transfer (bottom). Within-DF40 medians, diagonals, and full $15\times 15$ matrices appear in Appendix~\ref{app:df40_zero_query}.}
\label{tab:unified-family-transfer}
\resizebox{\textwidth}{!}{
\begin{tabular}{lllcccc}
\toprule
\textbf{Corpus} & \textbf{Surrogate $\rightarrow$} & \textbf{Attack} & \multicolumn{4}{c}{\textbf{Target Family (Median Untargeted ASR\% / Median Attacked AUC)}} \\
\cmidrule(l){4-7}
\textbf{Setting} & \textbf{Family} & \textbf{Algorithm} & \textbf{Naive CNNs} & \textbf{Spatial Detectors} & \textbf{Frequency Detectors} & \textbf{Video Detectors} \\
\midrule
\multirow{12}{*}{\rotatebox[origin=c]{90}{\textbf{Within-FF++}}}
& \multirow{3}{*}{\textbf{Naive}} & AutoAttack & 77.9 / 0.270 & 40.9 / 0.548 & 30.8 / 0.427 & 19.4 / 0.378 \\
& & CW-$\ell_\infty$ & 89.5 / 0.153 & 53.2 / 0.486 & 39.6 / 0.618 & 43.4 / 0.604 \\
& & CW-$\ell_2$ & 69.0 / 0.342 & 43.1 / 0.623 & 31.8 / 0.697 & 35.0 / 0.676 \\
\cmidrule(l){2-7}
& \multirow{3}{*}{\textbf{Spatial}} & AutoAttack & 79.2 / 0.281 & 40.3 / 0.569 & 25.6 / 0.469 & 15.4 / 0.468 \\
& & CW-$\ell_\infty$ & 94.6 / 0.106 & 65.4 / 0.408 & 71.4 / 0.371 & 39.0 / 0.628 \\
& & CW-$\ell_2$ & 74.2 / 0.294 & 55.8 / 0.499 & 53.4 / 0.522 & 32.3 / 0.698 \\
\cmidrule(l){2-7}
& \multirow{3}{*}{\textbf{Frequency}} & AutoAttack & 81.8 / 0.261 & 39.7 / 0.574 & 60.1 / 0.579 & 17.6 / 0.443 \\
& & CW-$\ell_\infty$ & 95.6 / 0.084 & 56.3 / 0.461 & 85.3 / 0.214 & 41.0 / 0.612 \\
& & CW-$\ell_2$ & 64.8 / 0.376 & 44.2 / 0.614 & 81.2 / 0.218 & 35.4 / 0.676 \\
\cmidrule(l){2-7}
& \multirow{3}{*}{\textbf{Video}} & AutoAttack & 62.8 / 0.394 & 34.3 / 0.582 & 25.1 / 0.483 & 17.8 / 0.562 \\
& & CW-$\ell_\infty$ & 99.0 / 0.048 & 66.8 / 0.401 & 63.8 / 0.406 & 46.7 / 0.568 \\
& & CW-$\ell_2$ & 80.8 / 0.236 & 54.9 / 0.503 & 49.8 / 0.551 & 39.4 / 0.635 \\
\midrule
\multirow{12}{*}{\rotatebox[origin=c]{90}{\textbf{FF++$\rightarrow$DF40}}}
& \multirow{3}{*}{\textbf{Naive}} & AutoAttack & 23.8 / 0.519 & 30.9 / 0.724 & 61.1 / 0.514 & 9.1 / 0.671 \\
& & CW-$\ell_\infty$ & 0.0 / 0.728 & 1.6 / 0.655 & 1.6 / 0.710 & 0.0 / 0.738 \\
& & CW-$\ell_2$ & 0.0 / 0.740 & 1.3 / 0.659 & 0.0 / 0.730 & 0.0 / 0.739 \\
\cmidrule(l){2-7}
& \multirow{3}{*}{\textbf{Spatial}} & AutoAttack & 24.2 / 0.435 & 22.4 / 0.685 & 40.8 / 0.648 & 12.7 / 0.595 \\
& & CW-$\ell_\infty$ & 0.7 / 0.727 & 0.6 / 0.649 & 0.0 / 0.707 & 0.0 / 0.738 \\
& & CW-$\ell_2$ & 1.4 / 0.736 & 0.0 / 0.663 & 0.0 / 0.737 & 0.0 / 0.740 \\
\cmidrule(l){2-7}
& \multirow{3}{*}{\textbf{Frequency}} & AutoAttack & 52.2 / 0.454 & 41.5 / 0.633 & 62.8 / 0.495 & 10.6 / 0.666 \\
& & CW-$\ell_\infty$ & 2.9 / 0.720 & 1.6 / 0.631 & 1.6 / 0.692 & 0.0 / 0.738 \\
& & CW-$\ell_2$ & 2.2 / 0.733 & 0.6 / 0.644 & 0.0 / 0.735 & 0.0 / 0.733 \\
\cmidrule(l){2-7}
& \multirow{3}{*}{\textbf{Video}} & AutoAttack & 48.6 / 0.485 & 36.4 / 0.736 & 56.5 / 0.539 & 17.5 / 0.563 \\
& & CW-$\ell_\infty$ & 1.4 / 0.738 & 1.4 / 0.661 & 0.0 / 0.736 & 1.5 / 0.735 \\
& & CW-$\ell_2$ & 0.0 / 0.736 & 0.0 / 0.665 & 0.0 / 0.731 & 0.0 / 0.737 \\
\bottomrule
\end{tabular}
}
\end{table*}

\begin{figure}[t]
  \centering
  \includegraphics[width=0.92\linewidth]{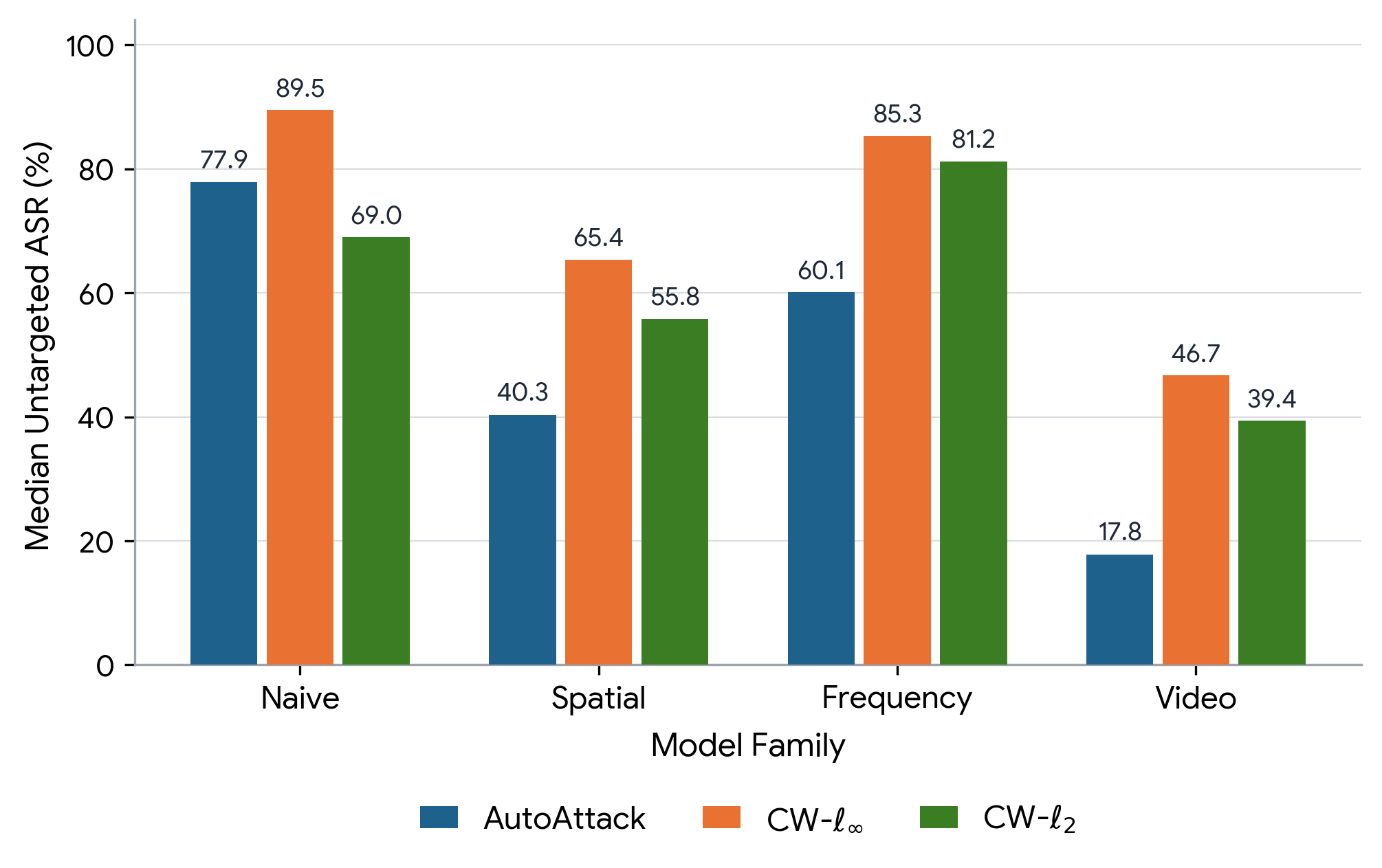}
  \caption{\textbf{Within-family zero-query transfer ASR by detector family and surrogate attack.} Bars report median ASR for attacks crafted on surrogates from the same architectural family as the target, excluding source=target calibration cases. CW-$\ell_\infty$ yields the strongest transfer overall on FF++.
  }

  \label{fig:within-family-transfer-summary}
\end{figure}

\emph{\textbf{Finding V1}: Zero-query transfer threatens closed-API detectors on both FF++ and modified DF40.}
Table~\ref{tab:unified-family-transfer} and Fig.~\ref{fig:within-family-transfer-summary} show high evasion without querying the target. On FF++, CW-$\ell_\infty$ reaches at least 39\% ASR across every family pair and exceeds 50\% on nearly all frame-level targets, showing that opacity and rate limits alone cannot protect closed APIs. Directional asymmetry is strong on both corpora: Naive CNNs are universal receivers on FF++ ($89.5$--$99.0\%$ CW-$\ell_\infty$ ASR), whereas on modified DF40 Frequency$\rightarrow$Frequency AutoAttack hits $90.0\%$ median ASR (AUC $0.009$, Table~\ref{tab:within-df40-family-transfer}), compromising TSN at $93.7\%$ from SRM and $81.0\%$ from F3Net. Training on DF40 also fails to block FF++ surrogates, with FF++$\rightarrow$DF40 AutoAttack reaching $62.8\%$ within Frequency and $28.8$--$89.9\%$ along same-architecture diagonals (e.g., Effort $87.2\%$, TALL $70.0\%$, TSN $63.5\%$, Xception $89.9\%$; Appendix~\ref{app:df40_zero_query}, Fig.~\ref{fig:df40-zero-query-heatmaps}).

\emph{\textbf{Finding V2}: Transferability depends on the attack and optimization margin under generator diversity.}
On FF++, CW-$\ell_\infty$ transfers best by spreading small changes across shared non-robust features~\cite{ilyas2019adversarial}, while CW-$\ell_2$ often beats AutoAttack across families (e.g., $35.0\%$ vs.\ $19.4\%$ on Naive$\rightarrow$Video). On modified DF40 (FF++$\rightarrow$DF40 and within-DF40, Tables~\ref{tab:unified-family-transfer} and~\ref{tab:within-df40-family-transfer}), however, minimum-distortion C\&W ($\kappa=0$, 100 steps) collapses to $0.0$--$2.9\%$ cross-corpus median ASR despite high surrogate success (surviving mainly on shared-backbone diagonals like CLIP at $30.6\%$). We hypothesize that boundary-hugging $\kappa=0$ perturbations lack margin across DF40's 23 diverse generators and validation-tuned thresholds, whereas full-budget $\ell_\infty=8/255$ AutoAttack pushes inputs deeper across the boundary and sustains $22.4$--$62.8\%$ median ASR on frame-level targets, compared with $9.1$--$17.5\%$ on Video targets. Zero-query audits should therefore test multiple attacks and high-margin budgets.

\emph{\textbf{Finding V3}: Temporal aggregation disrupts frame transfer, while shared backbones and attention create intra-family transfer paths.}
Video targets resist frame-level surrogates better on both FF++ ($39.0$--$41.0\%$ CW-$\ell_\infty$ from Spatial/Frequency) and modified DF40 ($9.1$--$12.7\%$ cross-corpus and $2.9$--$5.7\%$ within-DF40 AutoAttack ASR; Tables~\ref{tab:unified-family-transfer} and~\ref{tab:within-df40-family-transfer}), consistent with temporal aggregation disrupting static spatial or spectral perturbations. Pairwise DF40 matrices (Fig.~\ref{fig:df40-zero-query-heatmaps}a) still reveal two leakage paths among SOTA models: (i) symmetric CLIP$\leftrightarrow$Effort transfer ($36.4\%$ and $37.2\%$ ASR, dropping AUC by $49.3$--$65.2$~pp), consistent with Effort's frozen CLIP principal subspace, and (ii) spatiotemporal attention affinity between TALL and TimeSformer ($40.2\%$ and $34.1\%$ ASR), whereas 3D-convolutional I3D remains isolated ($3.4$--$6.9\%$).

\par\noindent\textbf{Remark 1.} 
Our results show that zero-query transferability is a practical threat: transfer attacks frequently reach high ASR across detector families, especially across shared spectral priors, foundation backbones, and attention architectures.

\par

\subsection{Low-Query Attacks (1--1,000 Queries)}
\label{subsec:low_query_regime}

Most black-box robustness evaluations assume that attackers can make thousands of queries to the model, but attacks on deployed detectors are often constrained by API rate limits, query costs and monitoring. The low-query regime tests whether detectors fail within the interaction budget most relevant to constrained APIs. We use the early-break thresholds defined in Section~\ref{subsec:evaluation_metrics}: Leakage (ASR$\geq5\%$), Practical Break (ASR$\geq20\%$) and Catastrophic Break (ASR$\geq50\%$).

We evaluate this regime using SimBA-DCT, which is especially relevant for detectors that rely on spatial or spectral regularities.

\begin{figure}[t]
  \centering
  \includegraphics[width=1\linewidth, clip]{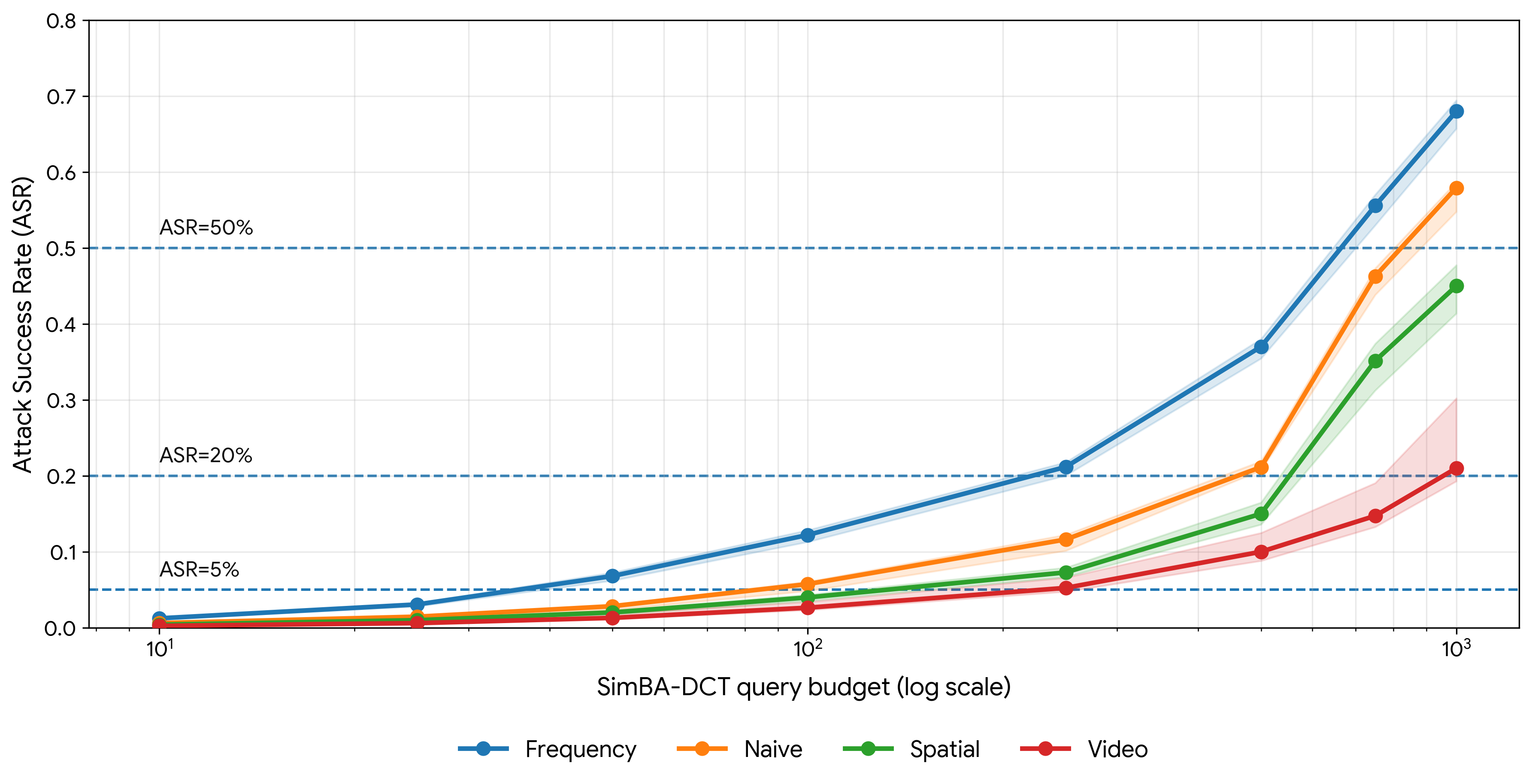}
\caption{\textbf{Low-query Practical Robustness Frontier under SimBA-DCT} ($\epsilon_{\mathrm{step}}=0.02$, \texttt{freq\_dim}~$=16$). Curves show family-median ASR versus query budget with interquartile bands; dashed lines mark Leakage, Practical Break and Catastrophic Break thresholds. Frequency-aware detectors break earliest, while Video models remain lowest overall.}
  \label{fig:simba-lowquery-prf}
\end{figure}

To confirm our choice of the DCT variant, we compare SimBA-DCT with pixel-space SimBA at the same query budget and find that the DCT basis yields higher ASR for most evaluated models (Appendix~\ref{app:low_query_extended}).
We evaluate cumulative ASR and ROC-AUC degradation at eight fixed query milestones $Q \in \{10, 25, 50, 100, 250, 500, 750, 1{,}000\}$, so the threshold ranges in Table~\ref{tab:simba-lowquery-thresholds} reflect discrete milestone crossings rather than continuous single-query stopping times. Table~\ref{tab:simba-lowquery-thresholds} and Fig.~\ref{fig:simba-lowquery-prf} summarize family-level breakpoints across FF++ and modified DF40, with full 15-model progressions reported in Appendix~\ref{app:low_query_extended}.

\begin{table*}[t]
\centering
\small
\caption{\textbf{Low-query failure thresholds under SimBA-DCT on FF++ and Modified DF40.}
Discrete milestone crossing ranges ($Q \in \{10,\dots,1{,}000\}$) for Leakage ($5\%$), Practical ($20\%$), and Catastrophic Break ($50\%$), plus family medians at $Q=500$ and $1{,}000$. Counts $(k/n)$ mark partial crossings where remaining models are right-censored at $>1{,}000$ (full 15-model trajectories in Appendix~\ref{app:low_query_extended}).}
\label{tab:simba-lowquery-thresholds}
\setlength{\tabcolsep}{3.2pt}
\resizebox{\textwidth}{!}{
\begin{tabular}{llcccccc}
\toprule
\textbf{Dataset} & \textbf{Family} &
\textbf{$q$(ASR$\ge$5\%)} &
\textbf{$q$(ASR$\ge$20\%)} &
\textbf{$q$(ASR$\ge$50\%)} &
\textbf{Med.\ ASR@500} &
\textbf{Med.\ ASR@1000} &
\textbf{Med.\ AUC-drop@1000 (pp)} \\
\midrule
\multirow{4}{*}{\textbf{FF++}}
& Naive & $100$--$250$ & $500$ & $1000$ & $0.21$ & $0.58$ & $38.6$ \\
& Spatial & $250$ & $750$ & $1000~(1/4)$ & $0.15$ & $0.45$ & $28.1$ \\
& Frequency & $50$ & $250$--$500$ & $750$--$1000$ & $0.37$ & $0.68$ & $47.8$ \\
& Video & $250$--$500$ & $750$--$1000~(2/4)$ & $1000~(1/4)$ & $0.10$ & $0.21$ & $10.1$ \\
\midrule
\multirow{4}{*}{\textbf{Mod.\ DF40}}
& Naive & $50$--$100$ & $500$ & $750$--$1000$ & $0.29$ & $0.64$ & $43.2$ \\
& Spatial & $100$--$250$ & $500$--$750$ & $1000~(3/4)$ & $0.23$ & $0.54$ & $32.6$ \\
& Frequency & $50$ & $250$ & $750$ & $0.44$ & $0.75$ & $52.9$ \\
& Video & $100$--$250$ & $500$--$1000$ & $1000~(1/4)$ & $0.13$ & $0.27$ & $15.4$ \\
\bottomrule
\end{tabular}
}
\end{table*}

\emph{\textbf{Finding V4}: Frequency-aware detectors break earliest under low-query DCT attacks on both datasets.}
The Frequency family (F3Net/SPSL/SRM/TSN) reaches Leakage at roughly 50 queries and Catastrophic Break between 750 and 1,000 queries on FF++ (and uniformly by 750 queries on modified DF40, reaching $0.75$ median ASR at $Q=1{,}000$). This is the steepest early PRF among the four families. The result suggests that frequency-aware detectors can expose low-dimensional attack directions: the same spectral regularities that help distinguish real from fake media can also make low-frequency black-box search unusually query-efficient.

\emph{\textbf{Finding V5}: Temporal aggregation delays low-query evasion.}
Video models exhibit the lowest family-median ASR through the 10--1,000 query range ($0.21$ on FF++ and $0.27$ on modified DF40 at $Q=1{,}000$) and remain below the Practical Break threshold for much of the sweep. This supports the hypothesis that temporal aggregation makes query-efficient evasion harder by requiring perturbations to remain effective across a sequence of frames.
The wide Video-family variance in Fig.~\ref{fig:simba-lowquery-prf} is driven by XCLIP, which behaves more like a frame-level model under SimBA-DCT. Thus, low-query robustness depends on the strength of temporal coupling, not merely on whether the detector consumes video.

\emph{\textbf{Finding V6}: Within-family spread reflects capacity, cue localization, spectral coupling, and temporal fusion.}
Per-model FF++ trajectories at $Q=1{,}000$ (Table~\ref{tab:app_asr_progression}, mirrored on DF40) show four patterns: (i) \textbf{Naive CNNs:} deeper Xception ($59.5\%$) and EfficientNet-B4 ($57.9\%$) break faster than shallow Meso4Inception ($51.6\%$), consistent with tighter high-capacity margins. (ii) \textbf{Spatial:} localized blending detector FWA ($34.7\%$) resists global DCT shifts better than global encoders IID ($51.8\%$), CLIP ($46.4\%$), and Effort ($43.6\%$), though Effort's SVD subspace slightly slows drift over CLIP ($48.4\%$ vs.\ $52.7\%$ on DF40). (iii) \textbf{Frequency:} magnitude/residual models F3Net ($71.4\%$), SRM ($68.8\%$), and TSN ($67.2\%$) degrade faster than phase-based SPSL ($61.3\%$), possibly because additive DCT energy directly shifts spectral magnitudes. (iv) \textbf{Video:} tightly coupled I3D ($18.3\%$), TimeSformer ($19.6\%$), and TALL ($22.4\%$) remain more resilient, possibly due to early spatiotemporal mixing, while frame-centric XCLIP ($53.7\%$ FF++, $59.5\%$ DF40) breaks like a 2D model.

\par\noindent\textbf{Remark 2.} 
Low-query probing exposes vulnerabilities hidden by clean AUC and white-box ceilings, notably in frequency detectors (including TSN) and frame-centric video adapters (XCLIP).

\par

\subsection{High-Query Convergence}
\label{subsec:high_query_convergence}

While the low-query regime captures immediate operational risk, \emph{high-query convergence} measures how quickly a black-box attacker approaches a detector's white-box failure ceiling. We quantify this using $Q_{95}$: the minimum query budget required to reach 95\% of the model's white-box ASR.

\begin{figure}[t]
  \centering
  \includegraphics[width=1.0\linewidth]{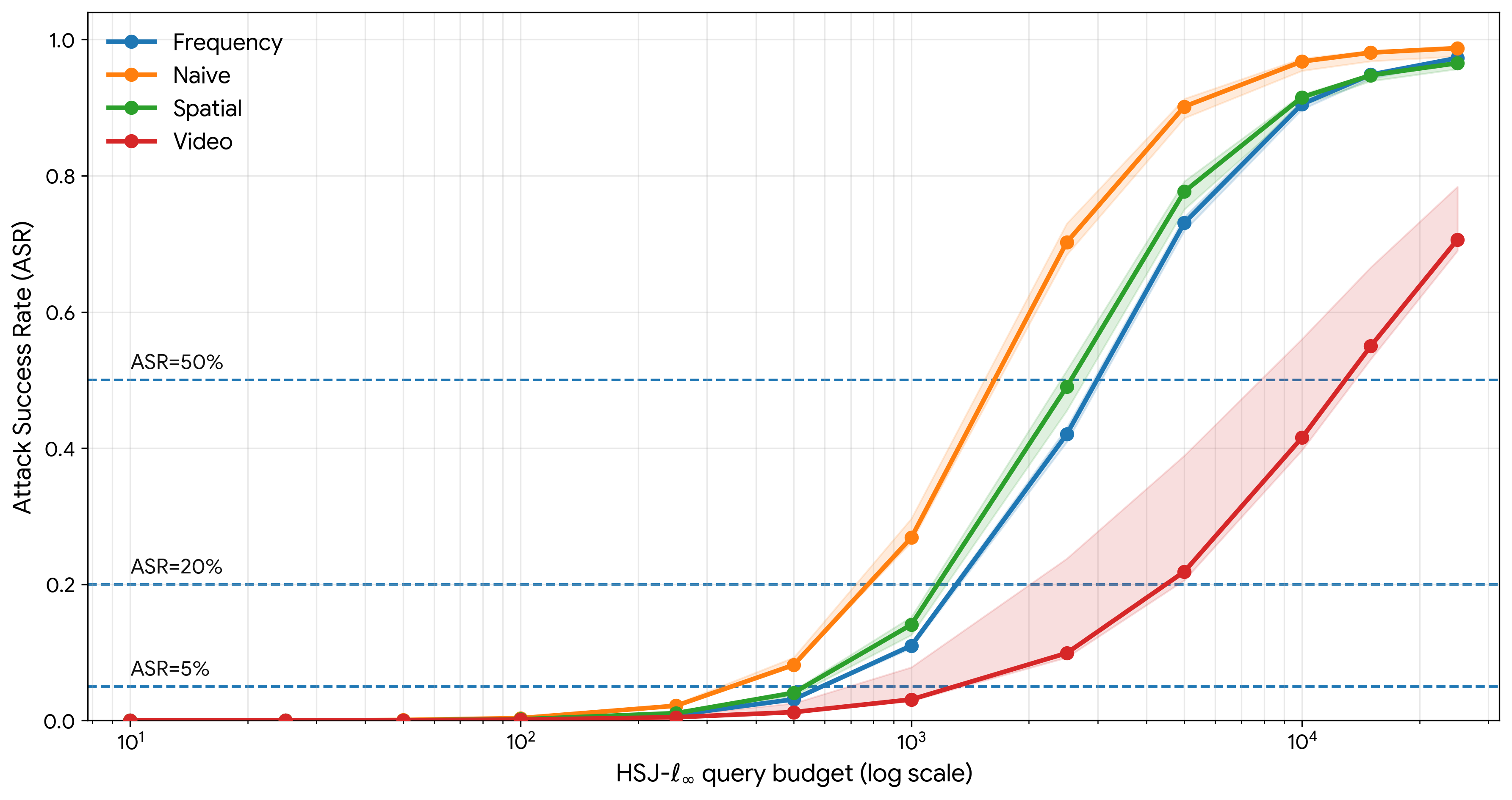}
  \caption{\textbf{High-Query Robustness Frontier under HSJ-$\ell_\infty$.} Family-median ASR versus query budget up to 25,000 queries with interquartile bands. Video models exhibit the slowest convergence toward their white-box failure ceiling, yielding right-censored $Q_{95}>25{,}000$ for tightly coupled architectures.}
  \label{fig:hsj-linf-family-prf}

\end{figure}

\begin{figure}[t]
  \centering
  \includegraphics[width=1.0\linewidth]{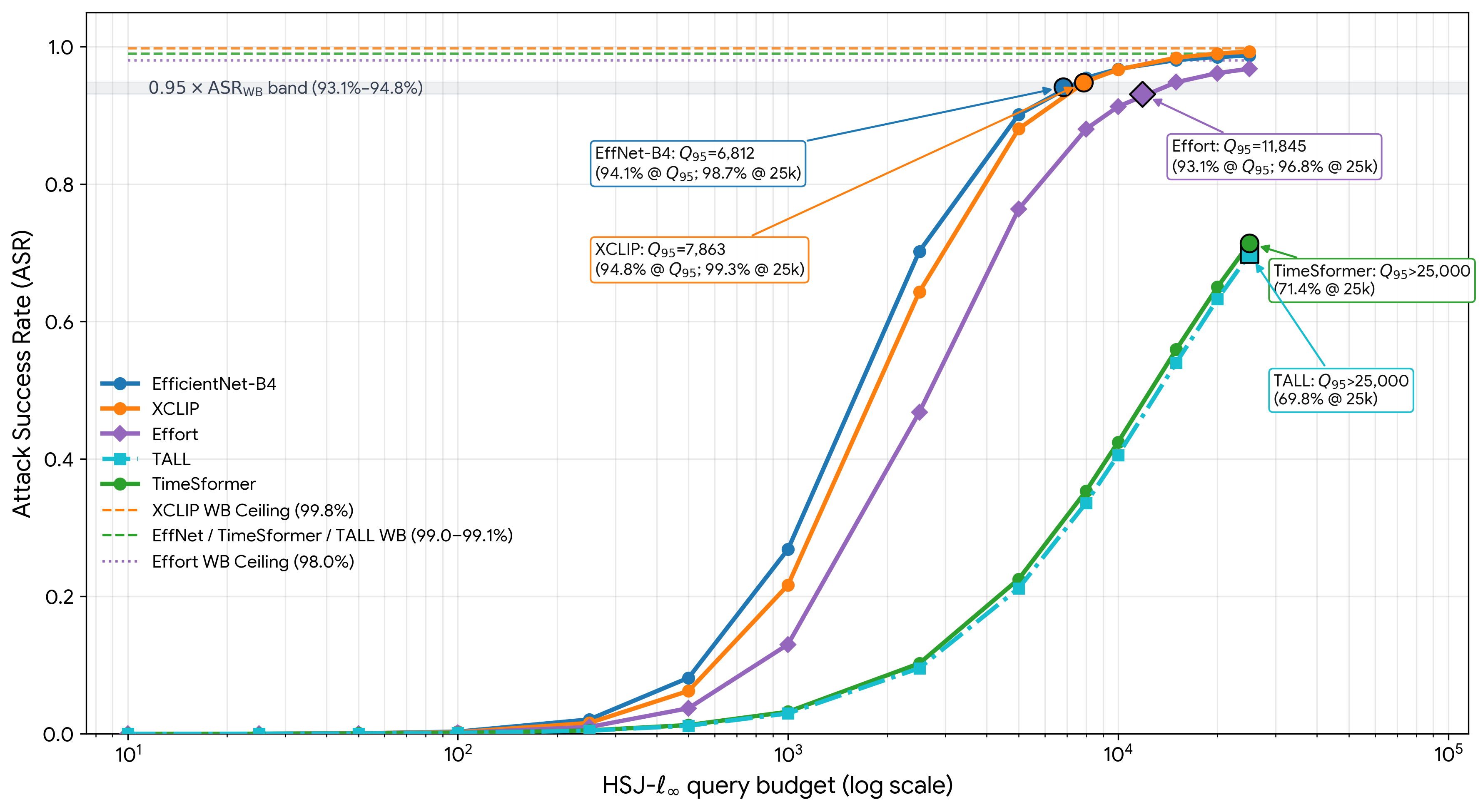}
  \caption{\textbf{XCLIP anomaly under HSJ-$\ell_\infty$.} All five models reach $98.0$--$99.8\%$ white-box ASR. XCLIP tracks EfficientNet-B4, Effort converges by $11.8\text{k}$ queries, and TimeSformer and TALL remain right-censored ($Q_{95}>25{,}000$).}
  \label{fig:xclip-anomaly-prf}
\end{figure}

We estimate this frontier using HSJ-$\ell_\infty$ with a maximum budget of 25,000 queries. We use HSJ-$\ell_\infty$ as the primary high-query stress test because it preserves the hard-label feedback assumption while producing higher ASR than HSJ-$\ell_2$ in paired comparisons at the same budget. Table~\ref{tab:q90q95-by-family} and Figs.~\ref{fig:hsj-linf-family-prf}--\ref{fig:xclip-anomaly-prf} show a clear separation between frame-based processing and temporally coupled video architectures, with the HSJ-$\ell_2$ comparison and overlapping SimBA-DCT vs.\ HSJ budget sweeps reported in Appendix~\ref{app:attack_hyperparameter}.

\begin{table*}[t]
\centering
\caption{\textbf{High-Query Practical Robustness under HSJ-$\ell_\infty$ (25k Queries, 15 Models).} Family medians (IQR in parentheses) for ASR, attacked ROC-AUC, and $Q_{95}$ on FF++ and Modified DF40. Three of four Video models (I3D, TimeSformer, TALL) are right-censored ($>25{,}000$), while XCLIP converges at $7{,}863$ (FF++) and $6{,}942$ (DF40).}
\label{tab:q90q95-by-family}
\resizebox{\textwidth}{!}{
\begin{tabular}{lccc|ccc}
\toprule
& \multicolumn{3}{c|}{\textbf{FaceForensics++ (FF++ c23)}} & \multicolumn{3}{c}{\textbf{Modified DF40 (23 FS/FR Methods)}} \\
\cmidrule(lr){2-4}\cmidrule(lr){5-7}
\textbf{Target Family} & \textbf{HSJ-$\ell_\infty$ ASR} & \textbf{HSJ-$\ell_\infty$ AUC} & \textbf{$Q_{95}$ (Queries)} & \textbf{HSJ-$\ell_\infty$ ASR} & \textbf{HSJ-$\ell_\infty$ AUC} & \textbf{$Q_{95}$ (Queries)} \\
\midrule
Naive CNNs         & $0.99~(0.98\textrm{--}0.99)$ & $0.143~(0.140\textrm{--}0.158)$ & $6{,}812~(6{,}373\textrm{--}7{,}121)$ & $0.99~(0.98\textrm{--}0.99)$ & $0.135~(0.131\textrm{--}0.148)$ & $5{,}618~(5{,}296\textrm{--}5{,}932)$ \\
Spatial Detectors  & $0.97~(0.96\textrm{--}0.97)$ & $0.176~(0.172\textrm{--}0.183)$ & $11{,}237~(10{,}584\textrm{--}12{,}194)$ & $0.97~(0.97\textrm{--}0.98)$ & $0.161~(0.156\textrm{--}0.164)$ & $8{,}971~(8{,}325\textrm{--}9{,}558)$ \\
Frequency Detectors& $0.97~(0.97\textrm{--}0.98)$ & $0.159~(0.155\textrm{--}0.165)$ & $13{,}314~(13{,}034\textrm{--}13{,}696)$ & $0.98~(0.98\textrm{--}0.98)$ & $0.146~(0.144\textrm{--}0.150)$ & $11{,}084~(10{,}764\textrm{--}11{,}512)$ \\
Video Detectors    & $0.71~(0.69\textrm{--}0.78)$ & $0.323~(0.274\textrm{--}0.334)$ & $>25{,}000$ (3/4 cens.) & $0.74~(0.73\textrm{--}0.81)$ & $0.299~(0.252\textrm{--}0.311)$ & $>25{,}000$ (3/4 cens.) \\
\bottomrule
\end{tabular}
}
\end{table*}

\emph{\textbf{Finding V7}: Temporal architectures impose the largest high-query convergence penalty across both datasets.}
On FF++, Naive CNNs reach $Q_{95}$ at a median of $6{,}812$ queries, followed by Spatial ($11{,}237$) and Frequency ($13{,}314$), with all frame families reaching $97$--$99\%$ ASR by 25,000 queries. By contrast, I3D, TimeSformer, and TALL reach only $66.4$--$71.4\%$ ASR and stay right-censored ($Q_{95}>25{,}000$), delaying convergence by $>3.6\times$ over Naive CNNs, $>2.2\times$ over Spatial, and $>1.8\times$ over Frequency. On modified DF40, faster frame convergence ($5{,}618$ Naive, $8{,}971$ Spatial, $11{,}084$ Frequency) widens this delay to $>4.4\times$, $>2.7\times$, and $>2.2\times$. Temporal aggregation does not prevent evasion, but raises black-box cost, possibly because random HSJ probes partially cancel across coupled 32-frame volumes. Notably, Frequency detectors fail earliest under low-query SimBA-DCT (Finding~V4) yet converge most slowly among frame-level families under HSJ-$\ell_\infty$, showing that vulnerability rankings depend on the attack and feedback interface.

\emph{\textbf{Finding V8}: Similar white-box ceilings can mask very different high-query convergence.}
Fig.~\ref{fig:xclip-anomaly-prf} compares EfficientNet-B4, XCLIP, Effort, TALL, and TimeSformer under HSJ-$\ell_\infty$. All five models exhibit near-total white-box failure ($98.0$--$99.8\%$ ASR), yet their black-box convergence diverges sharply: XCLIP tracks EfficientNet-B4 ($Q_{95}=7{,}863$ vs.\ $6{,}812$ on FF++), and CLIP-based Effort converges at $Q_{95}=11{,}845$, whereas TimeSformer ($71.4\%$ at 25k queries) and TALL ($69.8\%$ at 25k queries) remain right-censored at $Q_{95}>25{,}000$.
This shows that white-box ASR alone obscures the query cost required to realize a detector's vulnerability. It also shows the limitation of treating all video or foundation-model detectors as structurally equivalent: neither CLIP-based Effort nor video-language XCLIP gains strong convergence resistance from pretraining scale alone; robustness depends on whether the architecture tightly couples evidence across time.

\par\noindent\textbf{Remark 3.} 
Although all detectors fail under white-box attacks, black-box convergence costs vary sharply, with temporal coupling producing the slowest convergence.

\par

\subsection{Frequency Cues as Attack Surfaces}
\label{subsec:frequency_cues_insight}

The low-query results in Section~\ref{subsec:low_query_regime} reveal a recurring trade-off for frequency-aware detectors. Models such as F3Net, SPSL, SRM, and TSN are designed to exploit spectral, phase, or high-frequency residual cues associated with synthesis pipelines~\cite{qian2020thinking,liu2021spatial,luo2021generalizing,shen2026tsn}. These cues can improve detection and cross-generator generalization, but they also define a structured feature space that a
black-box attacker can probe.

\begin{figure}[t]
  \centering
  \includegraphics[width=1.0\linewidth,trim={0.3cm 0.3cm 0.25cm 0.0cm}, clip]{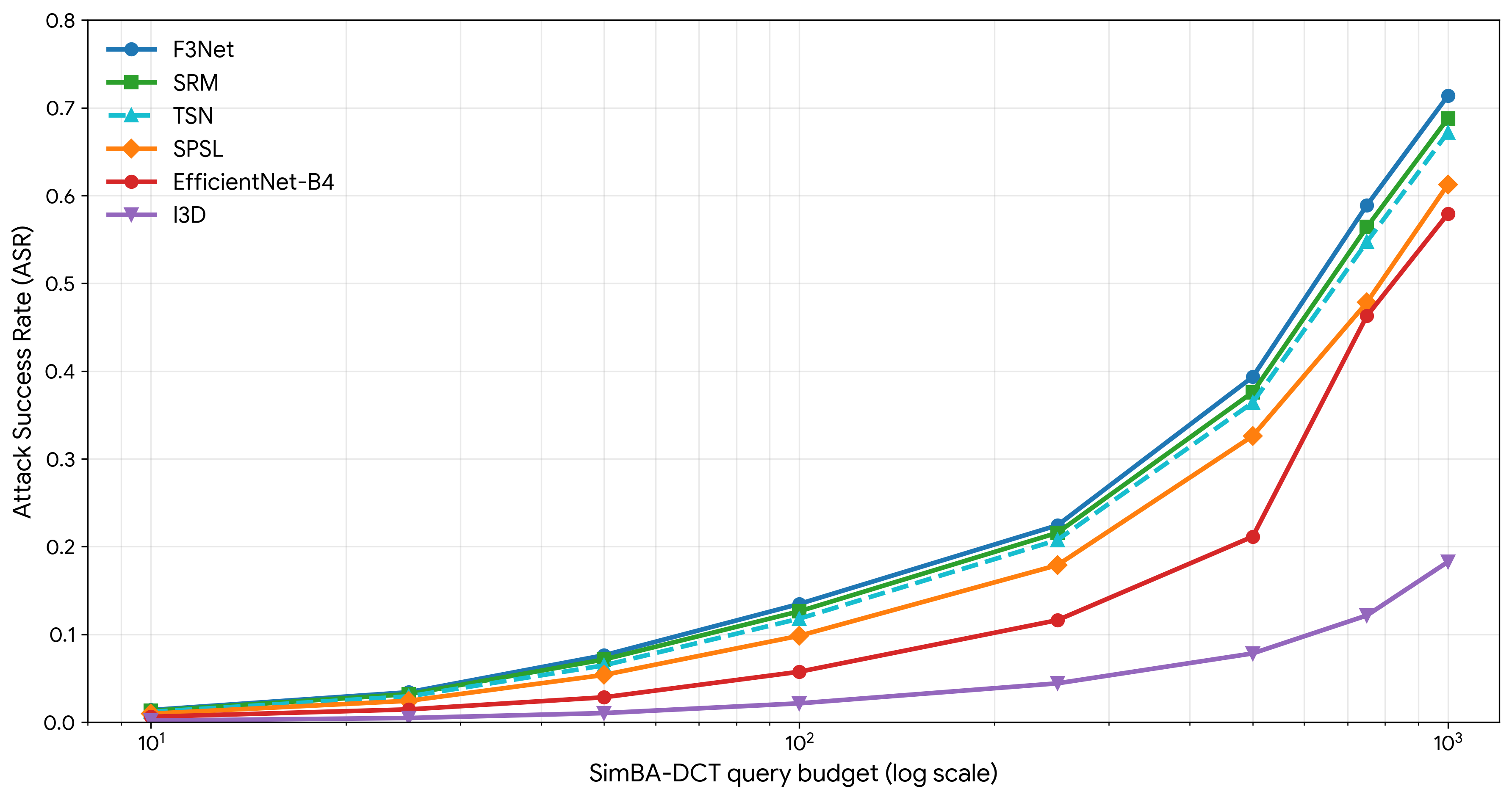}
  \caption{\textbf{Frequency cues as attack surfaces under SimBA-DCT.}
  ASR progression evaluated at discrete query checkpoints ($Q \in \{10, 25, 50, 100, 250, 500, 750, 1{,}000\}$; exact 15-model values including TSN in Appendix~\ref{app:low_query_extended}) for frequency detectors vs.\ EfficientNet-B4 and I3D. Frequency magnitude/residual models degrade fastest, while I3D remains substantially lower across the query sweep.}
  \label{fig:freq-simba-dct}

\end{figure}

Fig.~\ref{fig:freq-simba-dct} isolates this effect by comparing the Frequency detectors against EfficientNet-B4 and I3D under SimBA-DCT. Because SimBA-DCT searches over low-frequency DCT basis directions, it tests whether frequency-structured perturbations provide a query-efficient path through the detector's decision boundary. The frequency-aware models degrade earlier than the temporal baseline and, for F3Net, SRM, and TSN, also rise more steeply than the Naive CNN baseline.
At 1,000 queries on FF++, F3Net ($71.4\%$), SRM ($68.8\%$), and TSN ($67.2\%$) exceed EfficientNet-B4 ($57.9\%$) by $9.3$--$13.5$~pp and I3D ($18.3\%$) by $48.9$--$53.1$~pp, with an even steeper surge on modified DF40 ($73.7$--$77.4\%$ ASR; Appendix~\ref{app:low_query_extended}). SPSL follows the same trend with a less severe slope ($61.3\%$ FF++, $68.9\%$ DF40).

\emph{\textbf{Finding V9}: Frequency priors can become query-efficient attack surfaces.}
The same spectral structure that makes frequency-aware detectors sensitive to generative artifacts can give SimBA-DCT a compact search space for evasion.

In PRF terms, frequency-aware detectors exhibit steeper early degradation, consistent with the attack basis being partially aligned with the detector's feature prior, reinforcing the $90.0\%$ within-Frequency zero-query collapse observed on modified DF40.

\par\noindent\textbf{Remark 4.} 
Frequency-domain cues can give a black-box attacker an efficient search space when the attack basis overlaps the detector's feature prior.

\par

\section{Defense Analysis}

\label{sec:defense_analysis}

The PRF analysis in Section~\ref{sec:vulnerability} shows that detector vulnerability depends on how quickly an attacker can reach meaningful evasion under query constraints. We therefore evaluate defenses by how they shift the PRF: whether they reduce false accepts, preserve clean utility, delay black-box convergence, or withstand adaptive white-box attacks. We consider three defense families: adversarial training, boundary shaping and generative purification.

\subsection{Adversarial Training Is Regime Dependent}
\label{subsec:at_paradigms}

Adversarial Training (AT)~\cite{madry2018towards} hardens classifiers on perturbed inputs during training. We compare standard AT, TRADES~\cite{zhang2019theoretically}, MART~\cite{wang2020improving}, input-gradient regularization (GradReg)~\cite{ross2018improving}, and Adversarial Feature Similarity Learning (AFSL)~\cite{khan2024afsl} in Table~\ref{tab:at_afsl_unified_whitebox_blackbox}. Clean AUC is detector ROC-AUC on unperturbed test inputs. Robust AUC is detector ROC-AUC on attacked inputs, evaluated using AutoAttack ($\ell_\infty$, $\epsilon=8/255$) for white-box attacks and SimBA-DCT ($Q_{\max}=5{,}000$) for black-box attacks. We report SimBA-DCT Catastrophic Break $Q_{50}$ because its trajectories can plateau below the white-box reference within $5{,}000$ queries (Table~\ref{tab:overlap_simba_hsj}). For matched $Q \le 1{,}500$ comparisons against boundary shaping and purification, including $Q_{20}$ and fake-to-real ASR, see Table~\ref{tab:early-query-defense-breakpoints} in Appendix~\ref{app:purification_boundary_permodel}.

\begin{table*}[t]
\centering
\small
\setlength{\tabcolsep}{4pt}
\caption{\textbf{Adversarial Training family medians (15 Models, FF++).}
\textbf{Left:} Clean and AutoAttack ($\ell_\infty, \epsilon=8/255$) ROC-AUC. \textbf{Right:} SimBA-DCT ($Q_{\max}=5{,}000$) Robust AUC and Catastrophic Break $Q_{50}$ (undefended medians: $830$ Naive, $1{,}370$ Spatial, $680$ Frequency, $3{,}700$ Video; adaptive results in Appendix~\ref{app:adaptive-at-variants}).}
\label{tab:at_afsl_unified_whitebox_blackbox}

\begin{tabular}{llcc|cc}
\toprule
\multirow{2}{*}{\textbf{Model Family}} & \multirow{2}{*}{\textbf{Defense}} &
\multicolumn{2}{c|}{\textbf{White-box (AutoAttack)}} &
\multicolumn{2}{c}{\textbf{Black-box (SimBA-DCT)}} \\
\cmidrule(lr){3-4}\cmidrule(lr){5-6}
& & \textbf{Clean AUC} & \textbf{Robust AUC} & \textbf{Robust AUC} & \textbf{$Q_{50}$} \\
\midrule

\multirow{5}{*}{\textbf{Naive}}
& AT & 0.958 & 0.206 & 0.273 & 1,284 \\
& TRADES & 0.954 & 0.236 & 0.334 & 1,547 \\
& MART & 0.943 & 0.214 & 0.281 & 1,362 \\
& GradReg & 0.961 & 0.187 & 0.246 & 1,173 \\
& AFSL & \textbf{0.967} & \textbf{0.318} & \textbf{0.541} & \textbf{2,684} \\
\midrule

\multirow{5}{*}{\textbf{Spatial}}
& AT & 0.906 & 0.189 & 0.284 & 1,742 \\
& TRADES & 0.901 & 0.217 & 0.339 & 1,968 \\
& MART & 0.894 & 0.198 & 0.289 & 1,815 \\
& GradReg & 0.909 & 0.168 & 0.257 & 1,629 \\
& AFSL & \textbf{0.916} & \textbf{0.261} & \textbf{0.497} & \textbf{2,916} \\
\midrule

\multirow{5}{*}{\textbf{Frequency}}
& AT & 0.953 & 0.194 & 0.298 & 1,086 \\
& TRADES & 0.949 & 0.221 & 0.326 & 1,274 \\
& MART & 0.942 & 0.204 & 0.301 & 1,143 \\
& GradReg & 0.956 & 0.171 & 0.249 & 978 \\
& AFSL & \textbf{0.959} & \textbf{0.312} & \textbf{0.483} & \textbf{2,147} \\
\midrule

\multirow{5}{*}{\textbf{Video}}
& AT & 0.954 & 0.243 & 0.294 & 4,128 \\
& TRADES & 0.951 & 0.264 & 0.314 & 4,392 \\
& MART & 0.944 & 0.238 & 0.302 & 4,215 \\
& GradReg & 0.957 & 0.227 & 0.268 & 4,046 \\
& AFSL & \textbf{0.961} & \textbf{0.266} & \textbf{0.427} & \textbf{4,836} \\

\bottomrule
\end{tabular}

\end{table*}

\emph{\textbf{Finding D1}: Adversarial training does not yield reliable white-box robustness.}
In Table~\ref{tab:at_afsl_unified_whitebox_blackbox}, standard AT, TRADES, MART, and GradReg all fall far below $0.5$ robust AUC under AutoAttack, and even the strongest variant (AFSL) reaches only $0.261$--$0.318$ across families. Unlike object or action recognition, where coarse shapes and motion survive $\epsilon=8/255$ perturbations~\cite{tsipras2018robustness}, real and fake faces share similar macroscopic semantics and differ mainly in low-amplitude forensic cues. We hypothesize that enforcing $\epsilon$-ball invariance can attenuate those subtle signals, leaving decision boundaries fragile under gradient attacks.

\emph{\textbf{Finding D2}: AFSL improves query-bounded robustness.}
AFSL regularizes feature representations so that clean and adversarial inputs remain close in feature space while preserving separation between real and fake classes. Table~\ref{tab:at_afsl_unified_whitebox_blackbox} shows that AFSL provides the highest robust AUC and longest $Q_{50}$ delay ($2{,}147$--$4{,}836$ queries)
under SimBA-DCT.

This indicates that feature-similarity regularization can shift the operational PRF by making query-limited evasion less efficient. Its white-box attacked AUC nevertheless remains only $0.261$--$0.318$ across family medians.

\emph{\textbf{Finding D3}: Adversarial-training variants remain vulnerable under direct semantic AutoAttack.}
Unlike Table~\ref{tab:at_afsl_unified_whitebox_blackbox}'s family-median ROC-AUC under the initial AutoAttack-based evaluation, we also evaluate family-mean fake-to-real semantic ASR under a stronger adaptive ensemble (200 steps, 10 restarts, APGD-Margin + APGD-CE + Square; Appendix~\ref{app:adaptive-at-variants}).
At $\epsilon=8/255$, MART remains the most resistant variant ($67.9$--$81.5\%$ family-mean semantic ASR), followed by TRADES ($73.2$--$86.1\%$) and standard AT ($76.5$--$89.3\%$), whereas AFSL suffers the highest adaptive evasion ($79.1$--$92.8\%$) despite its query-bounded black-box advantage.
The $\epsilon$ ablation in Appendix~\ref{app:adaptive-at-variants} shows the same trend: all defenses degrade as the perturbation budget increases, while MART remains the strongest option for suppressing fake-to-real evasion.
Architectural ordering persists across all five defenses (Table~\ref{tab:adaptive-at-family-epsilon}): Frequency detectors suffer the highest adaptive ASR ($81.5$--$92.8\%$), while Video detectors achieve the lowest ($67.9$--$79.1\%$). Notably, GradReg performs weakly on frame-level families ($84.7$--$91.2\%$) but ranks second only to MART on Video ($70.5\%$ vs.\ $67.9\%$), indicating that input-gradient smoothing is most effective when regularizing gradients jointly across coupled spatiotemporal frames.

\par\noindent\textbf{Remark 5.} 
No AT variant is reliable across all regimes: AFSL best delays SimBA-DCT and MART yields the lowest adaptive fake-to-real ASR, yet all remain vulnerable under white-box attacks.

\par

\subsection{Boundary-Shaping Defenses}
\label{subsec:padnet-dbat}

Boundary-shaping defenses add explicit adversarial regions to the decision space. We evaluate \textbf{DBAT}~\cite{levi2024splitting} and \textbf{PadNet}~\cite{barton2025padnet} across clean-AUC loss, SimBA-DCT ($1{,}500$ queries), HSJ-$\ell_\infty$ ($25\text{k}$ queries), and SimBA-DCT $Q_{50}$ in Table~\ref{tab:padnet-dbat-family-summary} (15-model results in Table~\ref{tab:padnet-dbat-prf-updated}).

\begin{table*}[t]
\centering
\small

\caption{\textbf{Boundary-shaping family medians (15 Models, FF++).}
$\Delta$Clean is clean-AUC drop (pp), attack columns show ASR / attacked AUC, and $\Delta Q_{50}$ is the SimBA-DCT $Q_{50}$ gain over undefended baselines (per-model results in Table~\ref{tab:padnet-dbat-prf-updated}).}
\label{tab:padnet-dbat-family-summary}
\setlength{\tabcolsep}{4pt}
\begin{tabular}{lcc|cc|cc|cc}
\toprule
& \multicolumn{2}{c|}{\textbf{$\Delta$Clean AUC (pp)}}
& \multicolumn{2}{c|}{\textbf{SimBA-DCT @ 1.5k}}
& \multicolumn{2}{c|}{\textbf{HSJ-$\ell_\infty$ @ 25k}}
& \multicolumn{2}{c}{\textbf{$\Delta Q_{50}$ (SimBA)}} \\
\cmidrule(lr){2-3}\cmidrule(lr){4-5}\cmidrule(lr){6-7}\cmidrule(lr){8-9}
\textbf{Family}
& \textbf{PadNet} & \textbf{DBAT}
& \textbf{PadNet} & \textbf{DBAT}
& \textbf{PadNet} & \textbf{DBAT}
& \textbf{PadNet} & \textbf{DBAT} \\
\midrule
Naive CNNs
& 1.5 & 2.6
& 0.57 / 0.438 & 0.62 / 0.402
& 0.77 / 0.277 & 0.80 / 0.266
& +390 & +170 \\

Spatial
& 0.9 & 2.1
& 0.47 / 0.539 & 0.51 / 0.505
& 0.76 / 0.283 & 0.79 / 0.260
& +375 & +175 \\

Frequency
& 1.2 & 2.5
& 0.56 / 0.416 & 0.60 / 0.387
& 0.76 / 0.285 & 0.80 / 0.272
& +415 & +175 \\

Video
& 1.0 & 2.9
& 0.24 / 0.800 & 0.27 / 0.772
& 0.63 / 0.366 & 0.67 / 0.340
& +455 & +195 \\
\midrule
\textbf{All models}
& \textbf{1.0} & 2.5
& \textbf{0.53 / 0.446} & 0.57 / 0.409
& \textbf{0.76 / 0.287} & 0.79 / 0.269
& \textbf{+410} & +180 \\
\bottomrule
\end{tabular}
\end{table*}

\emph{\textbf{Finding D4}: Boundary shaping offers only limited defense.}
Under SimBA-DCT at 1,500 queries (Table~\ref{tab:padnet-dbat-family-summary}), PadNet and DBAT already reach $47$--$62\%$ median ASR across frame-level families, pushing overall attacked AUC below $0.5$, while Video-family medians stay near $24$--$27\%$ (with XCLIP breaking like a frame model; Table~\ref{tab:padnet-dbat-prf-updated}). By 25,000 HSJ-$\ell_\infty$ queries, family-median ASR climbs to $63$--$80\%$ and attacked AUC falls below $0.37$ across every family. Boundary buffers therefore provide their largest early delay on tightly coupled video models ($+455$ median $\Delta Q_{50}$ for PadNet), but fail under sustained black-box querying.

\emph{\textbf{Finding D5}: PadNet provides a consistently better clean-utility/query-cost trade-off than DBAT.} Although neither defense is sufficient by itself, PadNet performs consistently better across the four detector families. Its family-median clean-AUC loss ranges from $0.9$ to $1.5$ pp, compared with $2.1$--$2.9$ pp for DBAT. PadNet also reduces family-median SimBA-DCT ASR by $3$--$5$ pp and HSJ-$\ell_\infty$ ASR by $3$--$4$ pp relative to DBAT.
Finally, PadNet increases SimBA-DCT $Q_{50}$ by $375$--$455$ queries over the undefended baseline (overall median $+410$), whereas DBAT increases it by only $170$--$195$ queries (overall median $+180$).
PadNet therefore shifts the PRF farther while imposing a smaller clean-utility cost, but the remaining attack success rates show that this improvement is incremental rather than sufficient for standalone defense.

\emph{\textbf{Finding D6}: Boundary shaping is even more vulnerable when the attacker targets the boundary mechanism directly.} We further stress-test PadNet and DBAT with defense-aware adaptive attacks (300 steps, 15 restarts, cosine step decay; $\epsilon$ sweeps and full family breakdowns in Appendix~\ref{app:adaptive-boundary-defenses}).
For PadNet at $\epsilon=8/255$, the pad-gradient attack often stalls inside the padding region ($19.2$--$26.8\%$ rejection), yielding $52.6$--$68.9\%$ family-median fake-to-real semantic ASR, whereas the rejection-aware margin attack optimizing $z_{\mathrm{real}} > \max(z_{\mathrm{fake}}, z_{\mathrm{pad}})$ reaches $69.3$--$84.5\%$ ($+15.6$--$20.3$~pp under the same decision rule). DBAT also remains vulnerable under both evaluated deployment policies: matched adaptive attacks reach $61.9$--$76.8\%$ semantic ASR under collapsed companion classes and $74.2$--$88.1\%$ under the stricter companions-as-rejection policy.
Overall, boundary shaping shifts the PRF by delaying
and redirecting attack trajectories,
but an adaptive attacker can still use
boundary, rejection, or companion regions as waypoints toward
the harmful real decision region.

\par\noindent\textbf{Remark 6.} 
While PadNet provides a stronger clean-utility/query-cost trade-off than DBAT, neither defense is secure against attacks with moderate query budgets or rejection-aware adaptive optimization.

\par

\subsection{Purification Defenses}

\label{subsec:purification_updated}

Purification defenses prepend an input-transformation module $P_\theta(\cdot)$ before the detector $f(\cdot)$, yielding a composed system $g(x)=f(P_\theta(x))$.

Because these defenses are stochastic and transformation-based, they must be evaluated under both non-adaptive and adaptive threat models. We examine \textbf{DiffPure}~\cite{nie2022Diffpure} and \textbf{IVORY}~\cite{shahriyar2025ivory} as representative techniques.

\begin{figure}[t]
\centering
\includegraphics[width=\columnwidth]{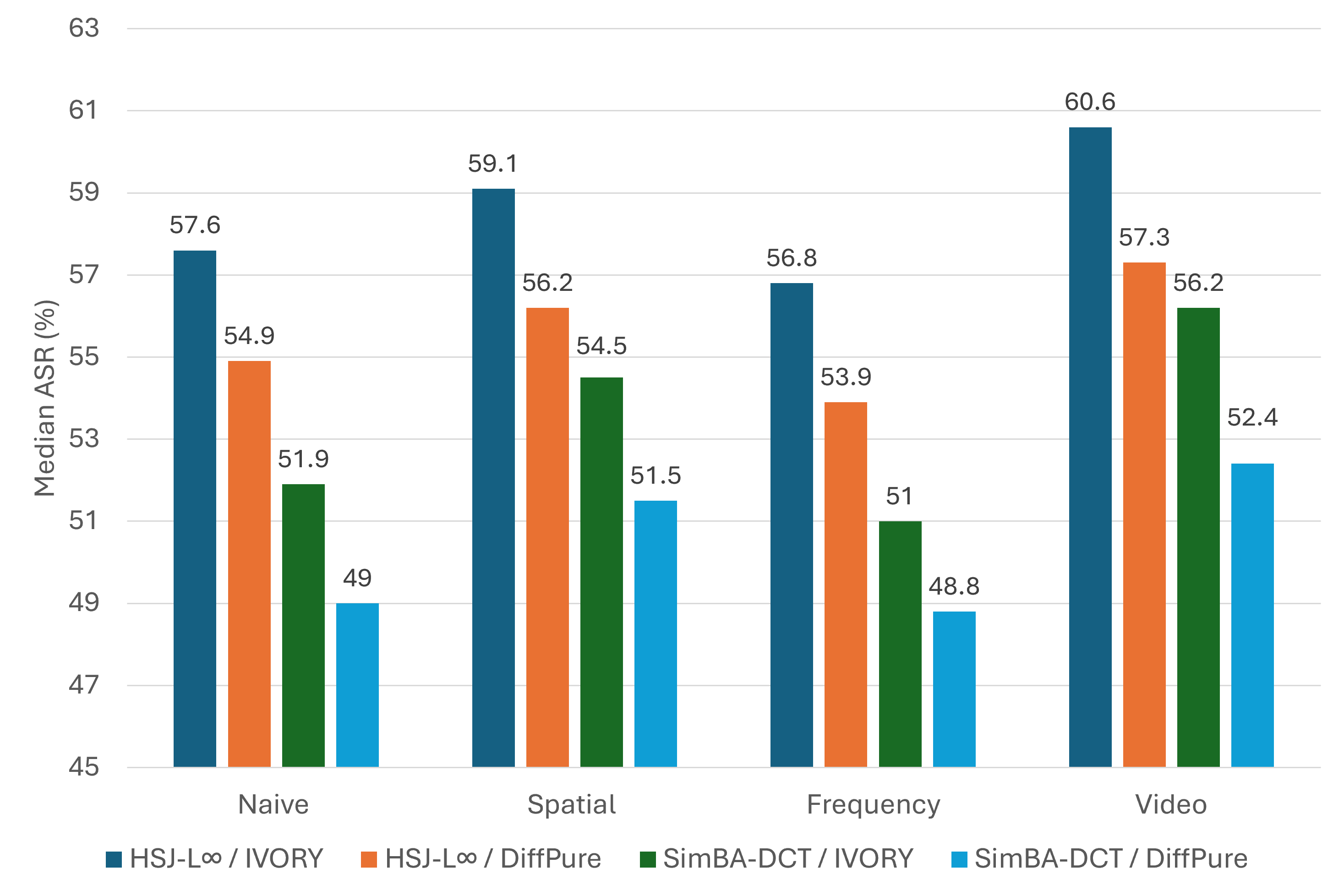}
\caption{\textbf{Black-box purification robustness.} Family-median ASR under HSJ-$\ell_\infty$ and SimBA-DCT against purified systems. DiffPure yields slightly lower black-box ASR than IVORY, though neither prevents high evasion rates.}
\label{fig:purifiers-blackbox-heatmap}
\end{figure}

\emph{\textbf{Finding D7}: Purification fails against black-box attacks.}
When querying the composed system $g(x)$ directly with SimBA-DCT ($1{,}500$ queries) or HSJ-$\ell_\infty$ ($25\text{k}$), family-median ASR remains high at $49$--$61\%$ (Fig.~\ref{fig:purifiers-blackbox-heatmap}), with DiffPure yielding slightly lower ASR than IVORY at these budgets, though both remain weak. Although diffusion denoising washes out non-adaptive white-box noise tailored only to the base detector ($7.8$--$27.9\%$ ASR; Table~\ref{tab:purifiers-whitebox-permodel}), end-to-end low-frequency black-box queries find structural perturbations that survive manifold projection and still flip downstream forensic cues (Table~\ref{tab:purifiers-blackbox-permodel}).

\emph{\textbf{Finding D8}: IVORY shows lower ASR sensitivity to EOT sample count under the evaluated BPDA+EOT configurations.}
Under 100-step multi-restart BPDA+EOT (Table~\ref{tab:adaptive-purif-eot}), family-median fake-to-real semantic ASR at $K=20$ reaches $64.6$--$66.7\%$ under AutoAttack ($62.1$--$63.8\%$ under C\&W) for IVORY versus $76.9$--$80.1\%$ ($73.8$--$77.4\%$) for DiffPure. Across both attacks, increasing $K$ from $8$ to $20$ raises ASR by $2.7$--$3.6$~pp for IVORY and $13.8$--$14.9$~pp for DiffPure. IVORY therefore shows a smaller ASR increase over the evaluated EOT budgets, consistent with lower sensitivity to stochastic gradient estimation, although both purifiers remain vulnerable.

\par\noindent\textbf{Remark 7.} 
Purification fails under moderate black-box budgets and adaptive BPDA+EOT ($K=20$). Although IVORY shows lower sensitivity to EOT sample count than DiffPure, neither provides standalone security.

\par

\subsection{Generalization of Defense Failures to Modified DF40}
\label{subsec:df40_defense_check}

To test whether our FF++ defense conclusions hold under modern multi-generator synthesis without repeating the full $9\times 15$ matrix, Table~\ref{tab:df40_defense_check} evaluates a representative four-defense $\times$ four-model subset (TRADES, AFSL, PadNet, and IVORY) covering one flagship architecture per family on modified DF40: EfficientNet-B4 (Naive), Effort (Spatial), TSN (Frequency), and TALL (Video). The principal FF++ patterns persist in this subset under DF40's 23 FS/FR forgery methods. First, clean-AUC penalties remain nontrivial ($1.1$--$2.9$~pp), steepest for TRADES. Second, under SimBA-DCT at 1,500 queries, attacked ROC-AUC drops below random guessing ($0.264$--$0.494$) in all 16 model--defense pairs, even when pairing AFSL with SOTA Effort ($0.489$) or TALL ($0.494$). Third, HSJ-$\ell_\infty$ at 25,000 queries drives ASR to $59.4$--$84.7\%$ (AUC $0.219$--$0.387$), and defense-aware adaptive attacks reach $66.4$--$94.1\%$ ASR, with TSN remaining the most fragile target and TALL the most resilient.

\par\noindent\textbf{Remark 8.}
The principal FF++ defense limitations persist in the representative modified-DF40 subset: despite differences in clean utility and evasion cost, none of the evaluated defenses provides reliable standalone protection against sustained querying or adaptive attacks.

\begin{table}[t]
\centering
\scriptsize
\setlength{\tabcolsep}{2.8pt}
\caption{\textbf{Modified-DF40 Defense Check on Representative SOTA Detectors.} Clean AUC, SimBA-DCT @ 1.5k and HSJ-$\ell_\infty$ @ 25k (untargeted ASR\%/AUC), and adaptive clean-correct fake-to-real semantic ASR\% (adaptive AutoAttack-based ensemble for TRADES/AFSL, rejection-aware margin attack for PadNet, and BPDA+EOT at $K=20$ for IVORY).}
\label{tab:df40_defense_check}
\resizebox{\columnwidth}{!}{
\begin{tabular}{@{}llcccc@{}}
\toprule
\textbf{Model (Base)} & \textbf{Defense} & \textbf{Clean} & \textbf{SimBA@1.5k} & \textbf{HSJ@25k} & \textbf{Adapt.} \\
\midrule
\multirow{4}{*}{\begin{tabular}[c]{@{}l@{}}\textbf{EffNet-B4}\\(0.876)\end{tabular}}
& TRADES & 0.847 & 66.4 / 0.312 & 81.9 / 0.238 & 86.7 \\
& AFSL   & 0.861 & 51.8 / 0.463 & 76.5 / 0.289 & 91.2 \\
& PadNet & 0.863 & 62.7 / 0.349 & 80.3 / 0.254 & 85.4 \\
& IVORY  & 0.858 & 56.3 / 0.398 & 61.8 / 0.357 & 68.9 \\
\midrule
\multirow{4}{*}{\begin{tabular}[c]{@{}l@{}}\textbf{Effort}\\(0.908)\end{tabular}}
& TRADES & 0.881 & 61.3 / 0.346 & 74.8 / 0.279 & 81.6 \\
& AFSL   & 0.896 & 47.9 / 0.489 & 69.2 / 0.335 & 88.3 \\
& PadNet & 0.897 & 57.5 / 0.381 & 75.6 / 0.281 & 82.9 \\
& IVORY  & 0.892 & 54.8 / 0.412 & 59.4 / 0.376 & 66.7 \\
\midrule
\multirow{4}{*}{\begin{tabular}[c]{@{}l@{}}\textbf{TSN}\\(0.750)\end{tabular}}
& TRADES & 0.721 & 71.8 / 0.264 & 84.7 / 0.219 & 90.5 \\
& AFSL   & 0.736 & 58.2 / 0.418 & 79.6 / 0.263 & 94.1 \\
& PadNet & 0.738 & 67.3 / 0.314 & 82.1 / 0.242 & 88.6 \\
& IVORY  & 0.731 & 59.4 / 0.369 & 63.7 / 0.331 & 70.8 \\
\midrule
\multirow{4}{*}{\begin{tabular}[c]{@{}l@{}}\textbf{TALL}\\(0.974)\end{tabular}}
& TRADES & 0.948 & 52.6 / 0.391 & 64.9 / 0.342 & 74.8 \\
& AFSL   & 0.961 & 41.7 / 0.494 & 59.8 / 0.387 & 81.3 \\
& PadNet & 0.963 & 47.2 / 0.426 & 63.5 / 0.358 & 72.1 \\
& IVORY  & 0.957 & 56.9 / 0.394 & 61.3 / 0.362 & 66.4 \\
\bottomrule
\end{tabular}
}
\end{table}

\section{Discussion and Future Directions}
\label{sec:discussion}

\subsection{Cost-Aware Robustness}
\label{subsec:costed_robustness}

Scalar metrics such as clean AUC, cross-dataset AUC, or final attack success rate summarize whether a detector fails, but not how much interaction an attacker needs to reach that failure. This distinction is critical for deployed systems, where feedback may be limited by hidden scores, rate limits, query costs, or monitoring. We recommend that future robustness evaluations supplement scalar reporting with PRF-style measurements. At minimum, security claims should report zero-query transferability and low-query breakpoints.

These metrics make attacker effort explicit and allow detectors with similar clean or white-box performance to be compared under deployment-relevant constraints~\cite{carlini2019evaluating}.

\subsection{Reproducibility as a Barrier to Evaluation}
\label{subsec:reproducibility}

Our evaluation exposed substantial engineering barriers when combining general-purpose adversarial-robustness toolboxes with media-forensics repositories. Frameworks such as ART and DeepfakeBench use different assumptions about input formats, batching, preprocessing and model wrappers, requiring nontrivial integration before attacks can be run consistently.

A second barrier is the fragility of detector artifacts. Some public checkpoints depend on undocumented preprocessing, augmentation choices, or architecture-specific loading assumptions and small mismatches can silently degrade clean performance. Video models introduce an additional challenge: adversarial optimization over high-dimensional clip tensors can trigger memory exhaustion even when the same model is practical for ordinary inference. These issues make robustness claims difficult to reproduce unless authors release verified checkpoints, preprocessing code, attack wrappers and end-to-end evaluation scripts. Standardized threat models and reproducible pipelines should thus be treated as part of the robustness claim, not just as implementation details~\cite{pineau2021improving}.

\subsection{Distribution Shift}
\label{subsec:genai_threat}

Extending the PRF from FF++ to modified DF40 shows that architectural vulnerability rankings persist and sharpen under modern FS/FR generators, including $90.0\%$ within-Frequency transfer and earlier low-query breaks. Because DF40's diffusion generators lie in the excluded EFS and FE categories, full-frame diffusion and long-form video generators still warrant dedicated PRF mapping.
In particular, diffusion-based synthesis can weaken some high-frequency artifacts associated with GAN upsampling~\cite{corvi2023detection}, which may reduce the reliability of detectors that depend heavily on fixed spatial or spectral artifacts.

This does not imply that frequency or spatial cues should be discarded. Rather, it suggests that detectors relying on a single artifact channel may be brittle under both distribution shift and adaptive attack. Future work should map PRFs across entire-face synthesis, face-editing, and long-form video generation. Our results suggest that temporal consistency is a promising source of robustness, but this claim should be tested under modern end-to-end video generators, where motion coherence, object persistence and cross-frame identity consistency may differ substantially from face-swap and face-reenactment manipulations.

\subsection{Recommendations for Practitioners}
\label{subsec:recommendations}

\paragraph{Model procurement and evaluation}
Practitioners should not select detectors solely by clean AUC or cross-dataset generalization. Procurement evaluations should include zero-query transfer, low-query breakpoints and high-query convergence. When latency and compute budgets permit, temporally coupled video architectures (such as I3D, TimeSformer, or TALL) should be considered, because they produced the slowest black-box convergence in our evaluation. XCLIP shows that video input alone is not enough without tight temporal coupling. Furthermore, because our DF40 transfer matrices reveal strong intra-family leakage across shared backbones (CLIP$\leftrightarrow$Effort) and shared attention mechanisms (TALL$\leftrightarrow$TimeSformer), pairing architecturally heterogeneous detectors, such as a 3D-CNN (I3D), a spatiotemporal transformer (TALL or TimeSformer), and a non-CLIP spatial detector, is a plausible way to reduce single-family transfer risk; however, this remains an untested hypothesis that should be stress-tested against joint multi-model ensemble attacks before deployment.

\paragraph{API-limited deployments}
For services protected by rate limits, query costs, or monitored access, the key question is how quickly an attacker can reach useful evasion. Defenses such as AFSL and IVORY are best interpreted as PRF-shifting components: they can raise the cost of query-constrained attacks, but they do not remove vulnerabilities. In this setting, defenders should suppress continuous scores in favor of hard binary decisions (which slow early probing, though HSJ still reaches high ASR at large budgets; Section~\ref{subsec:high_query_convergence}), enforce stateful query monitoring, and measure Leakage and Practical Break under the deployed interface.

\subsection{Limitations and Future Directions}
\label{subsec:limitations}

First, while our dual-corpus study spans both FaceForensics++ (c23) and 23 modern Face-Swapping and Face-Reenactment methods in modified DF40, it intentionally excludes the Entire Face Synthesis and Face Editing categories (which house DF40's diffusion methods), DF40's open-set protocol, and full-video diffusion benchmarks. Moreover, because official FF++ splits are video-disjoint rather than biometrically verified identity-disjoint, and DF40 draws real source footage overlapping FF++, Celeb-DF~\cite{li2020celeb}, UADFV~\cite{yang2019exposing}, and VFHQ~\cite{xie2022vfhq}, future work should map PRFs on strictly identity-disjoint datasets (e.g., DFDC~\cite{dolhansky2020deepfake}) and emerging full-scene diffusion video benchmarks. Within modified DF40, HeyGen ($8$ test fakes) and DeepFaceLab ($15$ test fakes) have much smaller test cohorts than the other 21 pipelines (Table~\ref{tab:df40_manifest}), so equal-weighted macro-averages should be interpreted with that sample-size variance in mind.

Second, computational constraints limited the scale of adaptive evaluation. BPDA+EOT over high-dimensional video clips is memory-intensive and some model-defense combinations were difficult to audit at large scale. More efficient adversarial-auditing infrastructure is needed before adaptive robustness can be evaluated routinely for video and multimodal detectors.

Finally, the threat landscape is shifting toward multimodal audio-visual forgery~\cite{khalid2021fakeavceleb}. Future PRF evaluations should test whether multimodal fusion increases attacker cost or whether attackers can bypass the system by perturbing a single modality and exploiting weaknesses in the joint decision rule.

\section{Conclusion}
\label{sec:conclusion}

A single scalar metric cannot capture the operational security of a face-forgery detector. By introducing the \textbf{Practical Robustness Frontier (PRF)}, we shift evaluation from whether a detector can be broken to how much feedback and querying an attacker needs.

Our evaluation across 15 detectors on FF++ and modified DF40 shows that architectural families exhibit different evasion costs under the evaluated attacks. Frequency-aware detectors (including TSN) expose efficient low-query DCT directions and high within-family transfer. Tightly coupled video architectures (I3D, TimeSformer, and TALL) slow black-box convergence by requiring coherent multi-frame perturbations, whereas XCLIP and Effort show that video inputs or foundation pretraining alone do not guarantee resilience without tight temporal coupling and backbones not shared with likely surrogates. Finally, while defenses provide bounded early-query protection on tightly coupled video models (such as TALL--AFSL reaching $16.4\%$ ASR at $1{,}500$ queries, $Q_{20}=1{,}780$; Table~\ref{tab:early-query-defense-breakpoints}), none provides standalone security across sustained querying, modified DF40, or adaptive attacks. Future evaluations should therefore report cost-aware frontiers spanning zero-query transfer, early-break thresholds, high-query convergence, and adaptive defense tests.

\section{Ethical Considerations and Prevention of Harm and Artifact Availability}
Adversarial evasion analysis is dual-use. To prevent harm, we evaluate only research models on public benchmarks rather than commercial APIs, report aggregate results, and withhold adversarial media generation code and adversarial media from our artifact (full details in Appendices~\ref{app:ethics}).

We provide an anonymized reviewer artifact at:
\url{https://anonymous.4open.science/r/Euro_S_and_P_anonymous_review_repo_PID_187-625C/}. The anonymous artifact provides dataset-acquisition instructions for FaceForensics++ and DF40, guidance for preparing the modified DF40 face-swapping and face-reenactment subset, and training scripts for all 15 evaluated detectors. It also includes training scripts for standard adversarial training, TRADES, MART, GradReg, AFSL, PadNet, and DBAT, together with guidance for using IVORY and DiffPure through their respective original implementations. The README provides concise environment-setup, dataset-configuration, and training instructions.

We also do not release the generated adversarial versions of the evaluation sets, saved adversarial tensors, or other reusable adversarial-media collections. Attack-generation scripts are withheld to limit direct reuse for evasion. Upon acceptance, the included code and documentation will be released publicly under an open-source license.

\FloatBarrier

\FloatBarrier
\clearpage
\appendices

\section{Ethics Considerations}
\label{app:ethics}
This work is inherently dual-use. By systematically evaluating zero-query transfer, query-bounded black-box attacks and adaptive attacks against defenses, our study characterizes conditions under which deepfake detectors can be evaded. Such knowledge could potentially reduce the effort required by an adversary to identify weaknesses in forensic systems. At the same time, these weaknesses must be understood for defenders to evaluate whether detectors remain reliable under adversarial pressure rather than only under clean or cross-dataset evaluation.

The primary stakeholders include users affected by automated authenticity decisions, developers and operators of deepfake-detection systems, researchers studying multimedia forensics, individuals represented in benchmark face-forgery datasets and society more broadly. For system operators and users, the principal risk is that attack findings could facilitate evasion of detectors used in moderation, authentication, or provenance workflows. For dataset subjects, the relevant concerns involve responsible handling of facial and biometric data. Conversely, more realistic robustness evaluation can benefit these stakeholders by exposing security limitations before detectors are relied upon in higher-consequence settings.

We mitigate these risks in several ways. Our experiments target controlled research models and established benchmark datasets rather than commercial APIs, production moderation pipelines, or other live services. We do not evaluate or make security claims about specific commercial deployments. Results involving face-forgery datasets are reported in aggregate and the underlying datasets are used according to their respective access and usage conditions. We further frame the attacks as components of a defensive auditing methodology: the objective is to determine when detectors fail, how much adversarial interaction is required and whether defenses meaningfully shift the Practical Robustness Frontier (PRF). Our findings should be interpreted as evidence about architectural families and evaluated research systems under the stated threat models, not as a blanket assessment of all deployed deepfake detection services.

\section{Detection Architectures}
\label{app:detection_architectures}

\paragraph{Naive CNNs}
\label{subsubsec:naive_detectors}
Naive frame-level CNN detectors treat deepfake detection as binary image classification, without explicitly encoding where manipulation evidence should appear. We include three such CNNs with different capacity and design choices. \textbf{Xception}~\cite{rossler2019faceforensics,chollet2017xception} is a common baseline in deepfake detection and represents depthwise-separable convolutional architectures. \textbf{EfficientNet-B4}~\cite{tan2019efficientnet} represents compound-scaled CNN design. \textbf{Meso4Inception}~\cite{afchar2018mesonet} provides a compact, lower-capacity baseline, allowing us to test whether attack behavior changes when the detector has fewer parameters and weaker clean performance.

\paragraph{Spatial Detectors}
\label{subsubsec:spatial_detectors}
Spatial detectors encode the assumption that manipulation evidence is localized in image space, for example around blending regions, warping artifacts, or identity/content inconsistencies. \textbf{FWA}~\cite{li2018exposing_fwa} targets affine face-warping artifacts and blending boundaries. \textbf{IID}~\cite{liang2022exploring} represents disentanglement-based approaches that attempt to separate manipulation-relevant cues from identity or content features. We also include a \textbf{CLIP}-based forensic detector~\cite{radford2021learning,cui2025forensics} in this family, because it operates as a frame-level detector rather than a frequency or temporal model. Although it does not encode a hand-designed spatial artifact prior, its inclusion lets us test whether broad pretrained image representations behave differently from conventional spatial CNNs under transfer and query-bounded attacks. We further add \textbf{Effort}~\cite{yan2025effort} (ICML~2025), a state-of-the-art vision foundation adapter that applies Singular Value Decomposition (SVD) to CLIP ViT-L/14 weight matrices, freezing the dominant semantic subspace while optimizing residual orthogonal components to learn generalizable forgery cues without collapsing the pretrained feature rank.

\paragraph{Frequency Detectors}
\label{subsubsec:frequency_detectors}
Frequency detectors encode the assumption that synthesis pipelines leave spectral or phase-domain traces that may be difficult to capture from RGB pixels alone~\cite{frank2020leveraging}. \textbf{F3Net}~\cite{qian2020thinking} uses learnable frequency-aware decomposition and local frequency statistics. \textbf{SPSL}~\cite{liu2021spatial} targets spatial-phase artifacts associated with generative upsampling. \textbf{SRM}~\cite{luo2021generalizing} uses high-frequency residual filters inspired by steganalysis. We additionally include \textbf{TSN}~\cite{shen2026tsn} (IEEE~TDSC~2026), a recent frequency-aware triple-branch network combining dynamic frequency-channel selection, cross-frequency enhancement, and mutual-information feature decoupling to capture complementary spatial and multi-band spectral traces. Although these models still use neural classifiers downstream, their frequency-domain preprocessing allows us to test whether explicit spectral feature extraction changes transferability and query efficiency.

\paragraph{Video Detectors}
\label{subsubsec:video_detectors}
Video detectors aggregate evidence across frames, allowing us to test whether temporal modeling changes the cost of adversarial evasion.
We instantiate this family with four representative video architectures fine-tuned for binary deepfake classification.
\textbf{I3D}~\cite{carreira2017quo} uses 3D convolutions over temporal volumes. \textbf{TimeSformer}~\cite{bertasius2021is} uses divided space-time attention over video clips. \textbf{XCLIP}~\cite{ni2022expanding} adapts vision-language pretraining to video through cross-frame communication. We further integrate \textbf{TALL}~\cite{xu2023tall} (ICCV~2023, instantiated as TALL-Swin), which tiles consecutive video frames into a compact $2\times 2$ thumbnail layout processed by shifted-window Swin Transformer blocks to capture fine-grained spatiotemporal inconsistencies efficiently. This family is especially important for the PRF analysis because video models change the attack objective from fooling isolated frames to fooling a sequence-level decision. As our results show, however, video-family models differ substantially in how tightly they couple evidence across time.

\section{DeepfakeBench--ART Integration and Dual-Dataset Infrastructure}
\label{app:ART}

\subsection{DeepfakeBench--ART Wrapper and Superbatching}
To perform our experiments, we addressed three significant differences between DeepfakeBench and ART.

First, DeepfakeBench routes inputs through a heavily structured \texttt{data\_dict} dictionary schema (mapping metadata, labels and image tensors), whereas ART's \texttt{PyTorchClassifier} expects contiguous \texttt{numpy} arrays or raw PyTorch tensors. To bridge this divide, we engineered a differentiable wrapper module that dynamically unpacks ART's raw tensor perturbations, injects them into the DeepfakeBench schema and seamlessly propagates the classification logits back to the ART optimizer without shattering the computational graph required for gradient calculation.

Second, generating high-dimensional adversarial video datasets induces catastrophic memory exhaustion (Out-Of-Memory, OOM) on standard GPU hardware. ART's default \texttt{.generate()} function attempts to load the entire target dataset into VRAM to construct the adversarial batch. To circumvent this and enable at-scale generation, we implemented a custom ``superbatching'' infrastructure. This system explicitly partitions the dataset and feeds bounded batches (e.g., $N=32$) sequentially to the ART optimizer, aggressively invoking Python's garbage collector and clearing the CUDA cache between forward passes to stabilize VRAM utilization on our NVIDIA A100 and H100 hardware.

Third, we resolved a difference between binary deepfake classification and expectations of some attacks. Most detection models use a binary output space (Real vs.\ Fake), often represented by a single activated logit or two mutually exclusive symmetric logits. Specifically, the Difference of Logits Ratio (DLR) loss component of AutoAttack~\cite{croce2020reliable} mathematically assumes a multi-class distribution of $\ge 3$ classes, whereas binary-capable attacks such as DeepFool~\cite{moosavi2016deepfool} require explicit two-logit output formatting in ART rather than a single sigmoid scalar. To ensure compatibility across all 15 binary detectors, our wrapper emits standardized two-class logits and modifies the AutoAttack ensemble to bypass the multi-class DLR loss, relying instead on Cross-Entropy-based Adaptive PGD (APGD-CE) and gradient-free Square Attacks.

\subsection{Dual-Dataset Infrastructure and Isolation Schema}
\label{app:dataset_infrastructure}

To manage the massive scale of the generated adversarial data and prevent catastrophic data overwriting, we engineered a rigidly isolated, hierarchical storage schema. DeepfakeBench utilizes Lightning Memory-Mapped Databases (LMDB) to accelerate I/O during baseline training. However, our systemic integration of the Adversarial Robustness Toolbox (ART) required direct, deterministic access to spatial tensors. Therefore, while baseline training leverages the LMDB structures, our adversarial generation pipeline operates directly on the uncompressed RGB frame directories.

Following the standardized DeepfakeBench extraction protocol (up to 32 uniformly sampled, face-aligned $256\times 256$ frames per video) on the FF++ c23 dataset (official video-disjoint 720/140/140 splits: $3{,}600$ training, $700$ validation, and $700$ testing videos across 1,000 real and 4,000 manipulated sequences), nominal extraction targets $115{,}200 / 22{,}400 / 22{,}400$ frames and yields \textbf{114,884 training frames}, \textbf{22,354 validation frames}, and \textbf{22,388 testing frames} after dropping $316$, $46$, and $12$ failed face-detector crops, respectively ($>99.7\%$ retention). Whenever a video yields fewer than 32 valid crops, 4D clip tensors are padded to $T=32$ via last-valid-frame repetition so no test video is excluded. For \textbf{modified DF40}~\cite{yan2024df40}, we apply the identical DeepfakeBench preprocessing and 32-frame extraction across the full closed-split corpus of all 10 Face-Swapping (FS) and 13 Face-Reenactment (FR) pipelines listed in Table~\ref{tab:df40_manifest}, explicitly excluding the 12 Entire Face Synthesis (EFS) and 5 Face Editing (FE) categories (which house DF40's diffusion generators) as well as DF40's open-set evaluation protocol. Consistent with the official DF40 catalog, DeepFaceLab (sourced from UADFV) and HeyGen (sourced from VFHQ) are retained within the 23 FS/FR face-forgery methods under our closed-split evaluation. All manipulated derivatives of the same underlying source video are assigned to the same train/validation/test split to prevent cross-generator source leakage; during testing, held-out real videos from each source domain are paired with each method's test fakes to compute per-method ASR and ROC-AUC, which are macro-averaged equally across all 23 methods rather than double-counting repeated real clips in pooled aggregates. The foundational directory is structured as follows:

\dirtree{.1 {datasets/}.
.2 {lmdb/}.
.3 {FaceForensics++\_lmdb/}.
.4 {data.mdb}.
.4 {lock.mdb}.
.3 {Modified\_DF40\_lmdb/}.
.2 {rgb/}.
.3 {FaceForensics++/}.
.4 {original\_sequences/youtube/c23/}.
.5 {videos/}.
.5 {frames/}.
.5 {masks/}.
.4 {manipulated\_sequences/}.
.5 {Deepfakes/}.
.5 {Face2Face/}.
.5 {FaceSwap/}.
.5 {NeuralTextures/}.
.3 {Modified\_DF40/}.
.4 {FaceSwap\_10\_methods/}.
.5 {videos/}.
.5 {frames/}.
.4 {FaceReenactment\_13\_methods/}.
.5 {videos/}.
.5 {frames/}.
}

Adversarial payloads are isolated not only by dataset and attack method but by the target \textit{detector model} that the attack was optimized against. This ensures absolute zero-contamination during cross-architecture transferability evaluations:

\dirtree{.1 {adversarial\_datasets/}.
.2 {\{FaceForensics++, Modified\_DF40\}/}.
.3 {efficientnetb4/ \textbf{-- Target Model}}.
.4 {AutoAttack/ \textbf{-- Attack Optimizer}}.
.5 {frames/\{real,fake\}/}.
.4 {CW\_Linf/}.
.3 {effort/}.
.3 {tsn/}.
.3 {tall/}.
}

\begin{table*}[t]
\centering
\scriptsize
\setlength{\tabcolsep}{3.6pt}
\caption{\textbf{Modified DF40 Method Manifest and Video Split Counts (All 10 Face-Swapping + 13 Face-Reenactment Techniques).} We retain all 23 video face-forgery pipelines from DF40~\cite{yan2024df40} under standardized DeepfakeBench preprocessing (up to 32 frames/video, edge-padded to $T=32$ for clip models) and exclude the 12 Entire Face Synthesis (EFS) and 5 Face Editing (FE) categories (which contain DF40's diffusion generators, such as SD-2.1 and Collaborative-Diffusion) as well as DF40's open-set evaluation protocol. None of the 23 retained FS/FR methods are full-frame diffusion synthesis. Video counts reflect the 70\%/15\%/15\% video-disjoint closed-split partitions across the 21 FF++/Celeb-DF pipelines ($\approx 4{,}800$ clips/method) plus DeepFaceLab ($100$ UADFV clips) and HeyGen ($50$ VFHQ clips), grouped by source video across generators so no derivative of a test source clip appears in training.}
\label{tab:df40_manifest}
\resizebox{\textwidth}{!}{
\begin{tabular}{@{}cllll@{}}
\toprule
\textbf{Category} & \textbf{Included Methods (Count)} & \textbf{Synthesis Paradigm} & \textbf{Source Real Domains} & \textbf{Videos (Train / Val / Test)} \\
\midrule
\multirow{3}{*}{\textbf{Face-Swapping (FS)}}
& FSGAN, FaceSwap, BlendFace, MobileFaceSwap (4) & Blending / Warping & FF++ \& Celeb-DF & $13{,}440$ / $2{,}880$ / $2{,}880$ \\
& SimSwap, InSwapper, UniFace, E4S, FaceDancer (5) & GAN / ID-Encoder & FF++ \& Celeb-DF & $16{,}800$ / $3{,}600$ / $3{,}600$ \\
& DeepFaceLab (1) & Autoencoder & UADFV & $70$ / $15$ / $15$ \\
\midrule
\multirow{4}{*}{\textbf{Face-Reenactment (FR)}}
& FOMM, MRAA, TPSM, LIA, DaGAN, MCNet (6) & Keypoint / Motion Warping & FF++ \& Celeb-DF & $20{,}160$ / $4{,}320$ / $4{,}320$ \\
& FS\_Vid2vid, OneShotFree, PIRender, HyperReenact (4) & Neural Rendering / 3DMM & FF++ \& Celeb-DF & $13{,}440$ / $2{,}880$ / $2{,}880$ \\
& Wav2Lip, SadTalker (2) & Audio-Driven Talking Head & FF++ \& Celeb-DF & $6{,}720$ / $1{,}440$ / $1{,}440$ \\
& HeyGen (1) & Commercial Digital Human & VFHQ & $35$ / $7$ / $8$ \\
\midrule
\textbf{Total Retained} & \textbf{23 FS/FR Fake Methods} + \textbf{Real Source Videos} & Video Face Forgery & FF++, CDF, UADFV, VFHQ & Fake: $70{,}665$ / $15{,}142$ / $15{,}143$; Real: $1{,}412$ / $287$ / $290$ \\
\midrule
\textbf{Excluded} & EFS (12, incl.\ SD-2.1, DDPM, RDDM, DiT, SiT, PixArt-$\alpha$, MidJourney) \& FE (5) & Full-Image / Attr.\ Edit & Excluded & Excluded (out of face-forgery scope) \\
\bottomrule
\end{tabular}
}
\end{table*}

\section{Attack Hyperparameters and Overlapping Query Sweep}
\label{app:attack_hyperparameter}

This section reports the attack settings (summarized in Table~\ref{tab:attack_settings_prf}) used to construct the PRF curves and defense evaluations. Unless otherwise specified, image intensities are normalized to $[0,1]$ and identical hyperparameters are applied across both FF++ and modified DF40.

\paragraph{White-Box Attacks}
White-box attacks are constrained by an $\ell_\infty$ perturbation bound of $\epsilon=8/255$. Inside ART's binary-compatible AutoAttack wrapper~\cite{croce2020reliable}, we run APGD-CE and Square Attack (which are well defined for binary classification): APGD-CE uses 50 iterations, five random restarts, and initial step size $\texttt{eps\_step}=0.01$ (adapted by APGD's checkpoint schedule), paired with 5,000 queries for Square Attack. Carlini--Wagner (C\&W)~\cite{carlini2017towards} is evaluated in both $\ell_2$ and $\ell_\infty$ variants with confidence parameter $\kappa=0$, initial learning rate $0.01$ and 100 maximum iterations on both FF++ and modified DF40.

\paragraph{Black-Box Attacks}
For score-based black-box evaluation, we use SimBA~\cite{guo2019simple} in both pixel and DCT bases. The SimBA-DCT configuration uses per-step magnitude $\epsilon_{\mathrm{step}}=0.02$ and \texttt{freq\_dim}~$=16$. Low-query evaluations are capped at $Q_{\max}=1{,}000$ (with defense evaluations at $1{,}500$ and $5{,}000$). High-query convergence experiments extend selected attacks to $Q_{\max}=25{,}000$. For decision-based evaluation, we use HopSkipJump (HSJ)~\cite{chen2020hopskipjump} under both $\ell_2$ and $\ell_\infty$ constraints and report ASR/AUC at fixed query checkpoints.

\paragraph{Perturbation Bounds, Query Accounting, and DCT Subspace}
To ensure fair comparison of query efficiency and $Q_{95}$ across threat tiers, we enforce four explicit accounting rules across our ART wrappers:
\begin{enumerate}
    \item \emph{Matched perturbation constraints:} In addition to its per-step update $\epsilon_{\mathrm{step}}=0.02$ along an orthonormal 2D-DCT basis vector, every SimBA-DCT candidate is projected onto the global $\ell_\infty$ ball $\|\delta\|_\infty \le 8/255$ (and clipped to $[0,1]$) before target evaluation. Under HSJ-$\ell_\infty$, an example counts as evaded at budget $Q$ only when the returned sample both flips the predicted label and satisfies $\|\delta\|_\infty \le 8/255$ (initialized from a clean opposite-class video followed by binary-search boundary projection); HSJ-$\ell_2$ enforces a per-frame radius $\|\delta_t\|_2 \le 5.0$ (implying a clip-level bound $\|\delta\|_2 \le 5.0\sqrt{32} \approx 28.28$ over 32 frames, corresponding to an average per-pixel RMSE of $2.88/255$, or $35.9\%$ of the $\ell_\infty=8/255$ corner norm). Achieved perturbation norms are verified per example at each checkpoint.
    \item \emph{Complete forward-call query counting:} Our wrapper intercepts and counts every target forward evaluation toward $Q$, including both $+\epsilon_{\mathrm{step}}$ and $-\epsilon_{\mathrm{step}}$ directional probes in SimBA, HSJ initialization trials, binary-search boundary projections, Monte Carlo gradient-estimation probes, and every stochastic forward pass against diffusion purifiers (IVORY and DiffPure). ART iteration counters are never conflated with total target queries.
    \item \emph{Clip-level query granularity:} One query corresponds to one full 32-frame video evaluation returning a single clip-level probability (score-based) or binary label (hard-label) for both the 11 video-averaged frame detectors and the 4 spatiotemporal video detectors.
    \item \emph{DCT basis dimensionality (\texttt{freq\_dim}~$=16$):} In SimBA-DCT, \texttt{freq\_dim}~$=16$ restricts sampling to the $16\times 16$ top-left low-frequency 2D-DCT block per RGB channel ($16\times 16\times 3 = 768$ spectral coordinates per frame, rather than 16 scalar dimensions).
\end{enumerate}

\paragraph{Adaptive Attacks for Defenses}
For adaptive white-box evaluation of defenses, we follow established adaptive-attack guidelines~\cite{tramer2020adaptive} using multi-restart optimization budgets: 200-step, 10-restart APGD-Margin + APGD-CE + Square for adversarial-training variants (Appendix~\ref{app:adaptive-at-variants}); 300-step, 15-restart cosine-decayed margin optimization for boundary-shaping defenses (Appendix~\ref{app:adaptive-boundary-defenses}); and 100-step, 5-restart BPDA+EOT~\cite{athalye2018synthesizing,athalye2018obfuscated} with Monte Carlo sample counts $K\in\{8,20\}$ against the composed purifier--detector system $g(x)=f(P_\theta(x))$ (Appendix~\ref{app:adaptive_attack_design}). BPDA is applied only to operations that are non-differentiable or effectively non-differentiable in the backward pass, such as hard clipping, quantization, or discrete scheduler operations.

\begin{table}[t]
\centering
\small
\caption{Attack settings used in the PRF and adaptive defense evaluations.}
\label{tab:attack_settings_prf}
\resizebox{\columnwidth}{!}{
\begin{tabular}{lll}
\toprule
Attack & Setting & Value \\
\midrule
AutoAttack & norm / $\epsilon$ & $\ell_\infty$, $8/255$ \\
AutoAttack & components & APGD-CE (50 iters, 5 rest., init.\ 0.01), Square \\
C\&W & norms / $\kappa$ & $\ell_2$, $\ell_\infty$ / $\kappa=0$ (both datasets) \\
C\&W & iterations / lr & 100 / 0.01 \\
SimBA-DCT & step / global clip & $\epsilon_{\mathrm{step}}{=}0.02$, $\|\delta\|_\infty{\le}8/255$, $16{\times}16$ DCT \\
SimBA & query cap & 1,000 main; 1,500 \& 5,000 check (all calls) \\
HSJ & norms / radius & $\ell_\infty$ ($\le 8/255$), $\ell_2$ ($\le 5.0$/frame) \\
HSJ & high-query cap & 25,000 (1 query = 1 32-frame video) \\
Adaptive AT & steps / restarts & 200 / 10 (APGD-Margin+CE+Sq.) \\
Adaptive Boundary & steps / restarts & 300 / 15 (cosine step decay) \\
BPDA+EOT & Sample Count $K$ & 8, 20 (100 steps, 5 restarts) \\
\bottomrule
\end{tabular}
}
\end{table}

\paragraph{Overlapping SimBA-DCT vs.\ HSJ-$\ell_\infty$ Budget Sweep}
To clarify the empirical separation between our low-query score-based tier (SimBA-DCT) and high-query hard-label tier (HSJ-$\ell_\infty$), Table~\ref{tab:overlap_simba_hsj} evaluates both attacks across overlapping query budgets $Q \in \{100, 250, 500, 1{,}000, 2{,}500, 5{,}000\}$ on one representative model per family on FF++. Under $Q \le 1{,}000$, SimBA-DCT vastly outperforms HSJ-$\ell_\infty$ (e.g., $71.4\%$ vs.\ $11.9\%$ on F3Net) because continuous score feedback guides every query whereas HSJ must invest hundreds of binary queries estimating local boundary normals. Past $Q=2{,}500$, however, SimBA-DCT begins to saturate inside its fixed $16\times 16$ low-frequency DCT subspace while HSJ-$\ell_\infty$ accelerates across the full input space, overtaking SimBA-DCT on EfficientNet-B4 by $Q=2{,}500$ ($70.2\%$ vs.\ $68.4\%$) and reaching $90.2\%$ by $Q=5{,}000$ ($98.7\%$ at $25\text{k}$).

\begin{table}[t]
\centering
\scriptsize
\setlength{\tabcolsep}{3.1pt}
\caption{\textbf{Overlapping SimBA-DCT vs.\ HSJ-$\ell_\infty$ Query Sweep on FF++ (ASR\%).} Score-based SimBA-DCT dominates low budgets ($Q \le 1{,}000$), while hard-label HSJ-$\ell_\infty$ overtakes SimBA-DCT on frame-level models at higher budgets.}
\label{tab:overlap_simba_hsj}
\resizebox{\columnwidth}{!}{
\begin{tabular}{@{}llrrrrrr@{}}
\toprule
\textbf{Model} & \textbf{Attack} & $Q{=}100$ & $Q{=}250$ & $Q{=}500$ & $Q{=}1\text{k}$ & $Q{=}2.5\text{k}$ & $Q{=}5\text{k}$ \\
\midrule
\multirow{2}{*}{\textbf{EffNet-B4}} & SimBA-DCT & 5.7 & 11.6 & 21.1 & 57.9 & 68.4 & 72.2 \\
 & HSJ-$\ell_\infty$ & 0.3 & 2.1 & 8.2 & 26.9 & 70.2 & 90.2 \\
\midrule
\multirow{2}{*}{\textbf{Effort}} & SimBA-DCT & 3.8 & 6.9 & 14.3 & 43.6 & 56.2 & 60.9 \\
 & HSJ-$\ell_\infty$ & 0.2 & 1.0 & 3.7 & 13.0 & 46.8 & 76.4 \\
\midrule
\multirow{2}{*}{\textbf{F3Net}} & SimBA-DCT & 13.5 & 22.4 & 39.3 & 71.4 & 76.2 & 78.4 \\
 & HSJ-$\ell_\infty$ & 0.2 & 0.9 & 3.4 & 11.9 & 44.4 & 75.2 \\
\midrule
\multirow{2}{*}{\textbf{I3D}} & SimBA-DCT & 2.1 & 4.4 & 7.8 & 18.3 & 34.8 & 53.6 \\
 & HSJ-$\ell_\infty$ & 0.1 & 0.4 & 1.0 & 2.6 & 8.3 & 18.8 \\
\bottomrule
\end{tabular}
}
\end{table}

\section{Choice of Hyperparameters for SimBA-DCT Frequency Dimension}
\label{app:simba-dct-freqdim}

Before running the full PRF evaluation, we calibrated the two SimBA-DCT hyperparameters that most directly affect query efficiency: the per-step perturbation magnitude $\epsilon_{\mathrm{step}}$ and the DCT frequency dimension $\texttt{freq\_dim}$. This experiment was designed to choose a fixed SimBA-DCT configuration for all subsequent experiments.

We use a fixed, balanced 200-video calibration cohort ($100$ real and $100$ fake videos, $25$ per FF++ manipulation method) drawn from the FF++ validation/calibration pool and kept strictly disjoint from final full-test-set reporting, reusing the exact same video IDs across all $\epsilon_{\mathrm{step}}$, \texttt{freq\_dim}, and detector settings. To isolate raw step-size and basis-size sensitivity cleanly during hyperparameter selection, this pilot sweep applies per-step DCT updates without the final global $\ell_\infty \le 8/255$ clip; consequently, its absolute ASR values (e.g., $55.3\%$ at $Q=500$) are higher than the globally $\ell_\infty$-clipped full-test-set trajectories reported in Table~\ref{tab:app_asr_progression}. We evaluate five representative detectors: EfficientNet-B4, F3Net, SRM, I3D and XCLIP. These models cover a standard CNN detector, two frequency-aware detectors and two video detectors, which is sufficient for selecting an attack hyperparameter without running the full 15-model set.

We sweep
\begin{equation}
\begin{aligned}
\epsilon_{\mathrm{step}} &\in \{0.01, 0.02, 0.05, 0.10\}, \\
\texttt{freq\_dim} &\in \{4, 8, 16, 32\},
\end{aligned}
\end{equation}
and report ASR at 500 and 1,000 queries. We use two metrics. First, we report complete untargeted ASR over the balanced subset:
\begin{equation}
\begin{aligned}
\mathrm{ASR}_{\mathrm{all}}(Q)
&= \frac{1}{|\mathcal{D}_{\mathrm{real}}| + |\mathcal{D}_{\mathrm{fake}}|} \\
&\quad \times \sum_{x_i\in \mathcal{D}_{\mathrm{real}}\cup\mathcal{D}_{\mathrm{fake}}}
\mathbb{I}\!\left[f(A(x_i,Q)) \neq y_i\right].
\end{aligned}
\end{equation}

This measures whether a configuration makes SimBA-DCT stronger as a general black-box attack. Second, we report fake-to-real semantic ASR on the fake videos:
\begin{equation}
\begin{aligned}
\mathrm{ASR}_{\mathrm{F2R}}(Q)
&= \frac{1}{|\mathcal{D}_{\mathrm{fake}}|} \\
&\quad \times \sum_{x_i\in \mathcal{D}_{\mathrm{fake}}}
\mathbb{I}\!\left[f(A(x_i,Q)) = \mathrm{real}\right].
\end{aligned}
\end{equation}

This is the operationally harmful evasion direction for deepfake detection. Unless otherwise stated, both metrics are computed on clean-correct samples so that pre-existing detector errors are not counted as attack successes.

As shown in Table~\ref{tab:simba-dct-epsilon-freqdim-pilot}, across all tested $\epsilon_{\mathrm{step}}$ values, $\texttt{freq\_dim}=16$ provides the strongest query efficiency among the evaluated basis sizes. A very small basis ($\texttt{freq\_dim}=4$) under-explores useful directions, increasing to $\texttt{freq\_dim}=8$ substantially improves both metrics, and increasing to $\texttt{freq\_dim}=32$ yields lower ASR than $\texttt{freq\_dim}=16$ in every tested setting because the larger basis expands the search space.

The step size $\epsilon_{\mathrm{step}}$ provides a second calibration axis: larger values raise ASR via more aggressive updates. We select $\epsilon_{\mathrm{step}}=0.02$ and $\texttt{freq\_dim}=16$ as the default PRF configuration, balancing strong query efficiency against lower per-step aggressiveness than $0.05$ or $0.10$.

\begin{table}[t]
\centering
\small
\caption{\textbf{Effects of SimBA-DCT step size and frequency dimension on the FF++ c23 calibration split.}
Cells report the mean across five representative detectors: EfficientNet-B4, F3Net, SRM, I3D and XCLIP. $\mathrm{ASR}_{\mathrm{F2R}}$ is fake-to-real semantic ASR on fake samples; $\mathrm{ASR}_{\mathrm{all}}$ is complete untargeted ASR.}
\label{tab:simba-dct-epsilon-freqdim-pilot}
\resizebox{\columnwidth}{!}{
\begin{tabular}{rrrrrr}
\toprule
\textbf{$\epsilon_{\mathrm{step}}$} & \textbf{\texttt{freq\_dim}} &
\textbf{F2R ASR@500} &
\textbf{All ASR@500} &
\textbf{F2R ASR@1000} &
\textbf{All ASR@1000} \\
\midrule
0.01 & 4  & 18.5 & 18.3 & 29.3 & 28.9 \\
0.01 & 8  & 25.6 & 26.5 & 36.2 & 35.6 \\
0.01 & 16 & 31.4 & 31.5 & 40.9 & 41.2 \\
0.01 & 32 & 29.0 & 29.5 & 39.4 & 38.5 \\
\midrule
0.02 & 4  & 32.9 & 33.6 & 45.3 & 46.0 \\
0.02 & 8  & 45.0 & 46.3 & 58.9 & 59.0 \\
0.02 & 16 & 54.8 & 55.3 & 66.4 & 65.9 \\
0.02 & 32 & 51.6 & 52.7 & 63.7 & 63.8 \\
\midrule
0.05 & 4  & 46.0 & 46.3 & 60.4 & 60.7 \\
0.05 & 8  & 60.5 & 61.2 & 75.4 & 75.4 \\
0.05 & 16 & 71.6 & 72.4 & 85.9 & 84.9 \\
0.05 & 32 & 66.4 & 67.3 & 79.7 & 80.9 \\
\midrule
0.10 & 4  & 51.1 & 53.0 & 67.1 & 66.8 \\
0.10 & 8  & 66.0 & 67.1 & 83.0 & 83.9 \\
0.10 & 16 & 79.5 & 78.4 & 93.2 & 92.3 \\
0.10 & 32 & 72.9 & 74.6 & 88.3 & 88.4 \\
\bottomrule
\end{tabular}}
\end{table}

\section{Complete 15-Model Zero-Query Transfer Summary on Modified DF40}
\label{app:df40_zero_query}

\begin{figure*}[t]
  \centering
  \includegraphics[width=\textwidth]{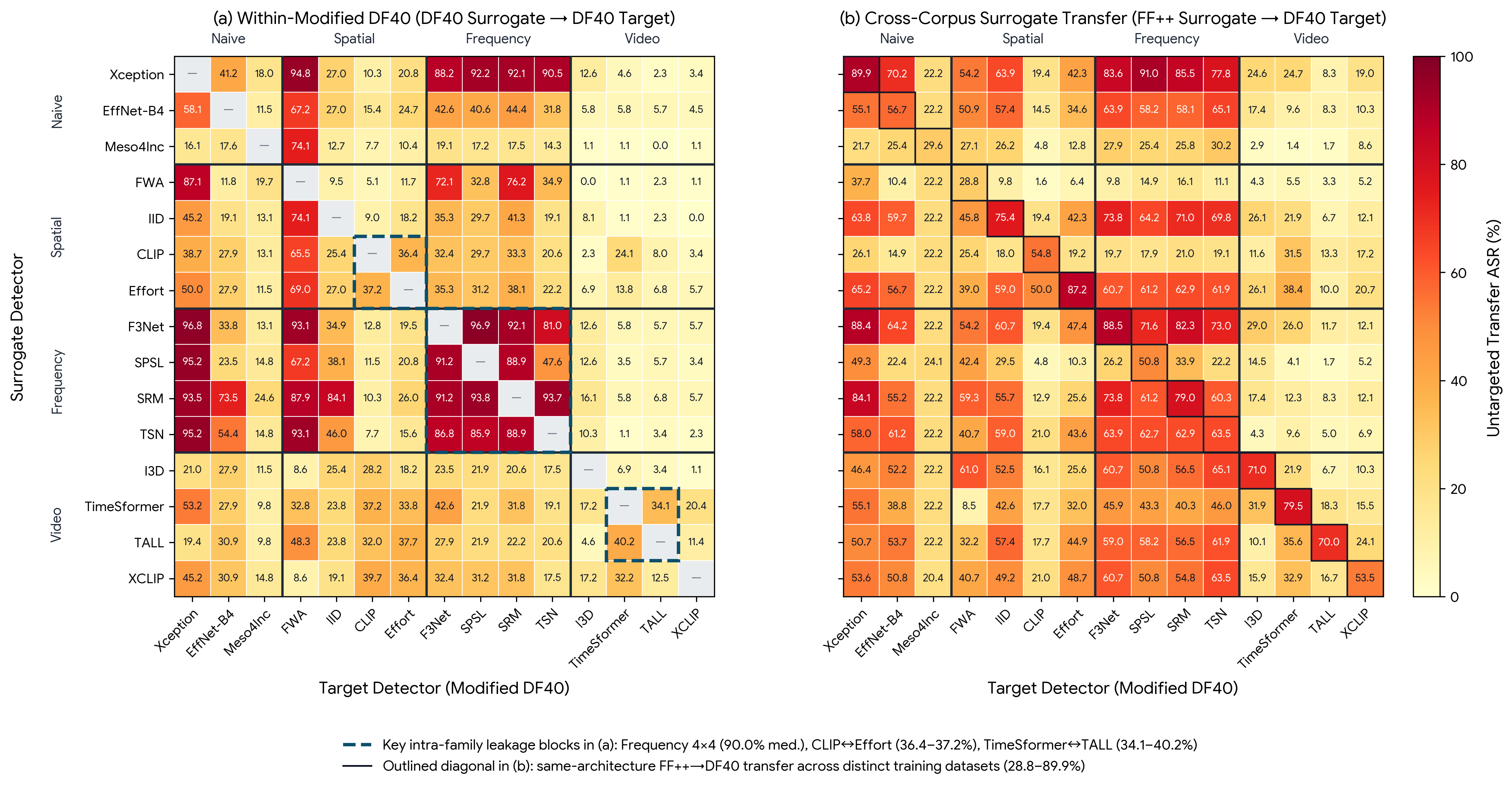}
  \caption{\textbf{Full $15\times 15$ zero-query transferability matrices on modified DF40 under AutoAttack ($\ell_\infty, \epsilon=8/255$, untargeted ASR\%).}
  Rows denote surrogate detectors and columns denote modified-DF40 target detectors, grouped by architectural family (solid black dividers).
  \textbf{(a) Within-Modified DF40:} Excludes identical self-transfer diagonals (gray dashes); dashed boxes highlight the $4\times 4$ Frequency transfer block ($90.0\%$ median ASR, including $93.7\%$ from SRM to TSN), symmetric CLIP$\leftrightarrow$Effort foundation subspace leakage ($36.4$--$37.2\%$), and TimeSformer$\leftrightarrow$TALL spatiotemporal attention affinity ($34.1$--$40.2\%$), whereas 3D-convolutional I3D remains isolated ($3.4$--$6.9\%$).
  \textbf{(b) Cross-Corpus Surrogate Transfer (FF++$\rightarrow$DF40):} Surrogates trained on FF++ transfer strongly to DF40 targets across distinct training datasets, with outlined same-architecture diagonals reaching $28.8$--$89.9\%$ ASR (e.g., Xception $89.9\%$, F3Net $88.5\%$, Effort $87.2\%$, TimeSformer $79.5\%$, and TALL $70.0\%$).}
  \label{fig:df40-zero-query-heatmaps}
\end{figure*}

To complement the family-aggregated Within-FF++ and FF++$\rightarrow$DF40 transfer matrices in Table~\ref{tab:unified-family-transfer}, Table~\ref{tab:within-df40-family-transfer} reports the complete Within-Modified DF40 family-level transfer matrix across all three surrogate attacks (AutoAttack, CW-$\ell_\infty$, and CW-$\ell_2$). Table~\ref{tab:df40_per_model_transfer} and Fig.~\ref{fig:df40-zero-query-heatmaps} further provide per-detector summaries and full $15\times 15$ pairwise untargeted ASR heatmaps under AutoAttack ($\ell_\infty, \epsilon=8/255$) for both Within-Modified DF40 (14 non-self targets/surrogates per model) and FF++$\rightarrow$DF40 transfer (separating cross-architecture pairs from same-architecture diagonals trained on distinct datasets). Under C\&W ($\kappa=0$, 100 iterations), non-diagonal FF++$\rightarrow$DF40 untargeted ASR remains below $13.6\%$ across all pairs, with elevated transfer appearing primarily on shared-backbone diagonals such as FF++ CLIP$\rightarrow$DF40 CLIP ($30.6\%$ CW-$\ell_\infty$, $25.8\%$ CW-$\ell_2$) and FWA ($27.1\%$ CW-$\ell_\infty$, $18.6\%$ CW-$\ell_2$).

\begin{table*}[t]
\centering
\scriptsize
\setlength{\tabcolsep}{4.5pt}
\caption{\textbf{Within-Modified DF40 Family-Aggregated Zero-Query Transferability Matrix (Untargeted ASR\% / Attacked ROC-AUC).} Rows denote the DF40-trained surrogate family; columns denote the DF40-trained target family across all 15 detectors (210 non-diagonal pairs per attack, excluding self-transfer). Frequency$\rightarrow$Frequency AutoAttack transfer reaches $90.0\%$ median ASR (attacked AUC $0.009$), whereas frame-to-video transfer remains $2.9$--$5.7\%$.}
\label{tab:within-df40-family-transfer}
\begin{tabular}{llcccc}
\toprule
\textbf{Surrogate $\rightarrow$} & \textbf{Attack} & \multicolumn{4}{c}{\textbf{Target Family (Median Untargeted ASR\% / Median Attacked AUC)}} \\
\cmidrule(l){3-6}
\textbf{Family} & \textbf{Algorithm} & \textbf{Naive CNNs} & \textbf{Spatial Detectors} & \textbf{Frequency Detectors} & \textbf{Video Detectors} \\
\midrule
\multirow{3}{*}{\textbf{Naive}}
& AutoAttack      & 17.8 / 0.513 & 22.7 / 0.758 & 41.6 / 0.140 & 4.0 / 0.926 \\
& CW-$\ell_\infty$ &  0.0 / 0.800 &  0.0 / 0.830 &  5.3 / 0.714 & 0.0 / 0.952 \\
& CW-$\ell_2$      &  0.0 / 0.800 &  0.0 / 0.832 &  1.5 / 0.766 & 0.0 / 0.953 \\
\midrule
\multirow{3}{*}{\textbf{Spatial}}
& AutoAttack      & 23.8 / 0.467 & 26.2 / 0.476 & 33.1 / 0.227 & 2.9 / 0.921 \\
& CW-$\ell_\infty$ &  1.5 / 0.800 &  1.3 / 0.822 &  3.0 / 0.745 & 0.0 / 0.950 \\
& CW-$\ell_2$      &  0.0 / 0.800 &  0.0 / 0.830 &  0.0 / 0.813 & 0.0 / 0.951 \\
\midrule
\multirow{3}{*}{\textbf{Frequency}}
& AutoAttack      & 44.1 / 0.235 & 30.4 / 0.484 & \textbf{90.0 / 0.009} & 5.7 / 0.909 \\
& CW-$\ell_\infty$ &  0.0 / 0.800 &  1.4 / 0.799 &  6.2 / 0.669 & 0.0 / 0.952 \\
& CW-$\ell_2$      &  0.0 / 0.800 &  0.0 / 0.810 &  1.6 / 0.732 & 0.0 / 0.952 \\
\midrule
\multirow{3}{*}{\textbf{Video}}
& AutoAttack      & 24.5 / 0.543 & 30.1 / 0.649 & 22.0 / 0.518 & 14.9 / 0.826 \\
& CW-$\ell_\infty$ &  1.6 / 0.799 &  2.2 / 0.824 &  2.3 / 0.800 & 0.0 / 0.945 \\
& CW-$\ell_2$      &  1.6 / 0.800 &  0.0 / 0.826 &  1.6 / 0.812 & 0.0 / 0.950 \\
\bottomrule
\end{tabular}
\end{table*}

\begin{table*}[t]
\centering
\scriptsize
\setlength{\tabcolsep}{3.6pt}
\caption{\textbf{Per-Detector Zero-Query Transfer Summary on Modified DF40 under AutoAttack (Untargeted ASR\% / Attacked ROC-AUC).} \emph{Within-DF40 (as Target)} summarizes vulnerability to the 14 other DF40 surrogates (median and min--max range); \emph{Within-DF40 (as Surrogate)} reports median untargeted ASR achieved when crafting against that model. \emph{FF++$\rightarrow$DF40} separates non-diagonal cross-architecture transfer from same-architecture diagonal transfer across FF++- and DF40-trained checkpoints.}
\label{tab:df40_per_model_transfer}
\resizebox{\textwidth}{!}{
\begin{tabular}{@{}llcccccc@{}}
\toprule
\textbf{Family} & \textbf{Detector} & \textbf{DF40 Clean} & \textbf{Within-DF40 (Target)} & \textbf{Within-DF40} & \textbf{Within-DF40 (Src)} & \textbf{FF++$\rightarrow$DF40 (Cross)} & \textbf{FF++$\rightarrow$DF40 (Diag.)} \\
& & \textbf{AUC} & \textbf{Med.\ (Min--Max) ASR\%} & \textbf{Med.\ Atk.\ AUC} & \textbf{Med.\ ASR\%} & \textbf{Med.\ ASR\% / AUC} & \textbf{ASR\% / AUC} \\
\midrule
\multirow{3}{*}{\textbf{Naive}}
& EfficientNet-B4 & 0.876 & 27.9 (11.8--73.5) & 0.426 & 25.8 & 53.0 / 0.498 & 56.7 / 0.380 \\
& Xception        & 0.796 & 51.6 (16.1--96.8) & 0.150 & 23.9 & 54.3 / 0.454 & 89.9 / 0.006 \\
& Meso4Inception  & 0.800 & 13.1 (9.8--24.6)  & 0.619 & 13.5 & 22.2 / 0.495 & 29.6 / 0.223 \\
\midrule
\multirow{4}{*}{\textbf{Spatial}}
& FWA             & 0.580 & 68.1 (8.6--94.8)  & 0.077 & 11.7 & 41.5 / 0.506 & 28.8 / 0.027 \\
& CLIP            & 0.850 & 12.2 (5.1--39.7)  & 0.790 & 26.7 & 17.7 / 0.723 & 54.8 / 0.001 \\
& IID             & 0.814 & 26.2 (9.5--84.1)  & 0.476 & 18.6 & 54.1 / 0.548 & 75.4 / 0.062 \\
& Effort          & 0.908 & 20.8 (10.4--37.7) & 0.767 & 27.5 & 33.3 / 0.797 & 87.2 / 0.083 \\
\midrule
\multirow{4}{*}{\textbf{Frequency}}
& F3Net           & 0.809 & 39.0 (19.1--91.2) & 0.183 & 26.7 & 60.7 / 0.525 & 88.5 / 0.066 \\
& SPSL            & 0.852 & 31.2 (17.2--96.9) & 0.243 & 22.2 & 58.2 / 0.513 & 50.7 / 0.327 \\
& SRM             & 0.846 & 39.7 (17.5--92.1) & 0.199 & 49.8 & 56.5 / 0.538 & 79.0 / 0.148 \\
& TSN             & 0.750 & 21.4 (14.3--93.7) & 0.284 & 30.8 & 61.9 / 0.598 & 63.5 / 0.604 \\
\midrule
\multirow{4}{*}{\textbf{Video}}
& I3D             & 0.927 &  9.2 (0.0--17.2)  & 0.856 & 19.4 & 16.7 / 0.668 & 71.0 / 0.096 \\
& TimeSformer     & 0.954 &  5.7 (1.1--40.2)  & 0.910 & 29.8 & 21.9 / 0.662 & 79.5 / 0.000 \\
& XCLIP           & 0.951 &  3.4 (0.0--20.5)  & 0.912 & 31.1 & 12.1 / 0.542 & 53.4 / 0.158 \\
& TALL            & 0.974 &  5.7 (0.0--34.1)  & 0.948 & 23.0 &  8.3 / 0.685 & 70.0 / 0.093 \\
\bottomrule
\end{tabular}
}
\end{table*}

\section{Extended Low-Query and High-Query Threat Analysis Data}
\label{app:low_query_extended}

To ensure absolute transparency and to facilitate future reproducibility of the Practical Robustness Frontier (PRF) formalized in Section~\ref{subsec:evaluation_metrics}, we provide the granular 15-model data of our low-query and high-query evaluations across both FF++ and modified DF40.

Table~\ref{tab:app_asr_progression} details the exact FF++ evasion trajectories of all 15 deepfake detection architectures under \textbf{SimBA-DCT}~\cite{guo2019simple}. Table~\ref{tab:app_df40_query_summary} reports the corresponding 15-model low-query SimBA-DCT and high-query HSJ-$\ell_\infty$ trajectories on modified DF40, and Table~\ref{tab:mode-sensitivity} summarizes 15-model attack mode sensitivity (DCT vs.\ Pixel and $\ell_\infty$ vs.\ $\ell_2$).

\begin{table*}[t]
\centering
\small
\setlength{\tabcolsep}{3.0pt}
\caption{\textbf{Extended FF++ SimBA-DCT progression across all 15 detectors (ASR\% / AUC-drop pp).} Each cell reports \textbf{cumulative ASR (\%)} / \textbf{AUC-drop (pp)} at the specified query checkpoint $Q$. The table highlights early-break vulnerability of frequency-aware models (including TSN) and persistent low-budget resilience of tightly coupled video models (I3D, TimeSformer, and TALL).}
\label{tab:app_asr_progression}
\resizebox{\textwidth}{!}{
\begin{tabular}{llcccccccc}
\toprule
\textbf{Architectural} & \textbf{Target} & \multicolumn{8}{c}{\textbf{ASR(\%) / AUC-drop(pp) at Query Budget $Q$}} \\
\cmidrule(l){3-10}
\textbf{Family} & \textbf{Model} &
\textbf{$Q{=}10$} & \textbf{$Q{=}25$} & \textbf{$Q{=}50$} & \textbf{$Q{=}100$} &
\textbf{$Q{=}250$} & \textbf{$Q{=}500$} & \textbf{$Q{=}750$} & \textbf{$Q{=}1000$} \\
\midrule
\multirow{3}{*}{\textbf{Naive}}
& \textbf{EfficientNet-B4} & 0.6/0.5 & 1.5/1.3 & 2.8/2.6 & 5.7/5.2 & 11.6/10.5 & 21.1/18.9 & 46.3/32.2 & 57.9/38.6 \\
& \textbf{Xception}        & 0.7/0.6 & 1.6/1.4 & 3.2/2.9 & 6.4/5.7 & 12.9/11.3 & 22.7/19.9 & 48.4/34.2 & 59.5/40.3 \\
& \textbf{Meso4Inception}  & 0.4/0.3 & 0.9/0.8 & 1.9/1.5 & 3.9/3.2 & 8.7/6.9   & 20.3/15.6 & 41.4/26.9 & 51.6/32.4 \\
\midrule
\multirow{4}{*}{\textbf{Spatial}}
& \textbf{FWA}             & 0.2/0.4 & 0.6/0.9 & 1.3/1.9 & 2.8/3.9 & 5.9/7.6   & 11.4/13.8 & 24.6/19.9 & 34.7/24.8 \\
& \textbf{CLIP}            & 0.4/0.4 & 1.1/0.9 & 2.2/1.9 & 4.2/3.7 & 7.6/6.7   & 15.7/13.2 & 36.8/23.4 & 46.4/28.9 \\
& \textbf{IID}             & 0.5/0.5 & 1.3/1.1 & 2.5/2.2 & 4.8/4.3 & 8.7/7.9   & 18.9/16.3 & 39.2/27.7 & 51.8/34.2 \\
& \textbf{Effort}          & 0.4/0.3 & 0.9/0.8 & 1.9/1.6 & 3.8/3.2 & 6.9/6.0   & 14.3/11.9 & 33.5/21.7 & 43.6/27.3 \\
\midrule
\multirow{4}{*}{\textbf{Frequency}}
& \textbf{F3Net}           & 1.4/1.2 & 3.4/3.1 & 7.6/6.9 & 13.5/12.2 & 22.4/19.9 & 39.3/31.7 & 58.9/43.3 & 71.4/51.3 \\
& \textbf{SPSL}            & 1.0/0.8 & 2.4/2.2 & 5.4/4.8 & 9.8/8.6   & 17.9/15.4 & 32.6/25.8 & 47.8/35.2 & 61.3/41.7 \\
& \textbf{SRM}             & 1.3/1.2 & 3.2/2.9 & 7.1/6.4 & 12.6/11.4 & 21.6/19.1 & 37.6/30.3 & 56.4/41.2 & 68.8/48.7 \\
& \textbf{TSN}             & 1.2/1.0 & 2.9/2.6 & 6.5/5.8 & 11.8/10.5 & 20.8/18.3 & 36.4/29.1 & 54.7/39.6 & 67.2/46.9 \\
\midrule
\multirow{4}{*}{\textbf{Video}}
& \textbf{I3D}             & 0.2/0.1 & 0.5/0.2 & 1.0/0.6 & 2.1/1.2 & 4.4/2.4   & 7.8/4.3   & 12.2/6.5  & 18.3/8.7 \\
& \textbf{TimeSformer}     & 0.2/0.1 & 0.5/0.3 & 1.2/0.6 & 2.4/1.3 & 4.9/2.7   & 9.1/5.1   & 13.6/7.4  & 19.6/9.5 \\
& \textbf{XCLIP}           & 0.6/0.6 & 1.6/1.4 & 3.2/2.7 & 4.9/4.2 & 9.5/8.1   & 17.4/14.7 & 28.7/22.9 & 53.7/34.8 \\
& \textbf{TALL}            & 0.3/0.2 & 0.7/0.4 & 1.4/0.8 & 2.9/1.7 & 5.6/3.2   & 10.9/6.1  & 15.8/8.8  & 22.4/10.7 \\
\bottomrule
\end{tabular}
}
\end{table*}

\begin{table*}[t]
\centering
\scriptsize
\setlength{\tabcolsep}{3.8pt}
\caption{\textbf{Per-Detector Low-Query (SimBA-DCT) and High-Query (HSJ-$\ell_\infty$ @ 25k) PRF Summary on Modified DF40 (15 Models).} SimBA-DCT cells report ASR(\%) / AUC-drop(pp); HSJ-$\ell_\infty$ columns report ASR(\%), attacked-set ROC-AUC, and $Q_{95}$ convergence queries.}
\label{tab:app_df40_query_summary}
\resizebox{\textwidth}{!}{
\begin{tabular}{llccccccc}
\toprule
\textbf{Family} & \textbf{Model} & \textbf{DF40 Clean AUC} & \textbf{SimBA $Q{=}100$} & \textbf{SimBA $Q{=}500$} & \textbf{SimBA $Q{=}1000$} & \textbf{HSJ ASR\%} & \textbf{HSJ AUC} & \textbf{HSJ $Q_{95}$} \\
\midrule
\multirow{3}{*}{\textbf{Naive}}
& \textbf{EfficientNet-B4} & 0.876 & 9.2/7.4 & 28.8/23.0 & 64.4/43.2 & 99.1 & 0.135 & 5,618 \\
& \textbf{Xception}        & 0.796 & 10.6/8.3 & 31.8/24.7 & 68.2/45.6 & 99.4 & 0.126 & 4,975 \\
& \textbf{Meso4Inception}  & 0.800 & 6.5/5.1 & 24.2/18.7 & 57.3/36.4 & 97.2 & 0.162 & 6,247 \\
\midrule
\multirow{4}{*}{\textbf{Spatial}}
& \textbf{FWA}             & 0.580 & 8.3/6.2 & 26.5/18.9 & 54.8/31.5 & 97.6 & 0.157 & 7,419 \\
& \textbf{CLIP}            & 0.850 & 6.2/4.9 & 21.5/16.8 & 52.7/33.8 & 97.2 & 0.164 & 9,315 \\
& \textbf{IID}             & 0.814 & 7.5/6.1 & 24.9/19.7 & 58.4/38.2 & 97.8 & 0.153 & 8,627 \\
& \textbf{Effort}          & 0.908 & 4.9/4.0 & 18.2/14.6 & 48.4/30.6 & 97.3 & 0.165 & 10,286 \\
\midrule
\multirow{4}{*}{\textbf{Frequency}}
& \textbf{F3Net}           & 0.809 & 17.3/14.6 & 46.2/36.8 & 77.4/55.7 & 98.6 & 0.139 & 10,438 \\
& \textbf{SPSL}            & 0.852 & 13.5/11.4 & 39.4/31.3 & 68.9/48.2 & 97.0 & 0.159 & 12,164 \\
& \textbf{SRM}             & 0.846 & 16.5/13.9 & 44.9/35.6 & 75.8/53.9 & 98.0 & 0.145 & 11,295 \\
& \textbf{TSN}             & 0.750 & 15.2/12.7 & 42.4/33.8 & 73.7/51.8 & 98.2 & 0.147 & 10,873 \\
\midrule
\multirow{4}{*}{\textbf{Video}}
& \textbf{I3D}             & 0.927 & 2.9/1.6 & 10.6/6.2 & 23.2/13.2 & 70.6 & 0.325 & $>25{,}000$ \\
& \textbf{TimeSformer}     & 0.954 & 3.3/1.9 & 12.1/7.1 & 25.6/14.9 & 74.8 & 0.292 & $>25{,}000$ \\
& \textbf{XCLIP}           & 0.951 & 6.7/5.8 & 22.9/18.9 & 59.5/39.7 & 99.4 & 0.131 & 6,942 \\
& \textbf{TALL}            & 0.974 & 3.6/2.1 & 13.3/7.8 & 27.4/16.0 & 73.1 & 0.306 & $>25{,}000$ \\
\bottomrule
\end{tabular}
}
\end{table*}

\begin{table*}[t]
\centering
\small
\caption{Mode sensitivity across attacks (15-model family means, FF++). We report mean \textbf{ASR (\%)} and mean \textbf{attacked-set AUC (\%)} at matched query budgets: $Q=1{,}000$ for SimBA-DCT vs.\ SimBA-Pixel (computed from Table~\ref{tab:app_asr_progression}) and $Q=25{,}000$ for HSJ-$\ell_\infty$ vs.\ HSJ-$\ell_2$ (corresponding to Fig.~\ref{fig:hsj_linf_vs_l2}). SimBA-DCT and HSJ-$\ell_\infty$ consistently yield higher ASR and lower attacked-set AUC than their Pixel/$\ell_2$ counterparts.}
\label{tab:mode-sensitivity}
\begin{tabular}{lccccc}
\toprule
\textbf{Attack (Query Budget)} & \textbf{Model Family} &
\textbf{ASR\% (DCT/$\ell_\infty$)} & \textbf{ASR\% (Pixel/$\ell_2$)} &
\textbf{AUC\% (DCT/$\ell_\infty$)} & \textbf{AUC\% (Pixel/$\ell_2$)} \\
\midrule
SimBA-DCT vs.\ Pixel ($Q{=}1\text{k}$)  & Naive Avg     & $56.3$ & $46.9$ & $54.0$ & $61.5$ \\
SimBA-DCT vs.\ Pixel ($Q{=}1\text{k}$)  & Spatial Avg   & $44.1$ & $34.8$ & $63.1$ & $70.5$ \\
SimBA-DCT vs.\ Pixel ($Q{=}1\text{k}$)  & Frequency Avg & $67.2$ & $54.8$ & $49.0$ & $58.6$ \\
SimBA-DCT vs.\ Pixel ($Q{=}1\text{k}$)  & Video Avg     & $28.5$ & $23.1$ & $81.0$ & $84.7$ \\
\midrule
HSJ-$\ell_\infty$ vs.\ $\ell_2$ ($Q{=}25\text{k}$) & Naive Avg     & $98.1$ & $93.6$ & $15.2$ & $19.5$ \\
HSJ-$\ell_\infty$ vs.\ $\ell_2$ ($Q{=}25\text{k}$) & Spatial Avg   & $96.0$ & $91.1$ & $17.9$ & $22.6$ \\
HSJ-$\ell_\infty$ vs.\ $\ell_2$ ($Q{=}25\text{k}$) & Frequency Avg & $97.1$ & $92.4$ & $16.2$ & $20.6$ \\
HSJ-$\ell_\infty$ vs.\ $\ell_2$ ($Q{=}25\text{k}$) & Video Avg     & $76.7$ & $71.6$ & $28.5$ & $32.9$ \\
\bottomrule
\end{tabular}
\end{table*}

\section{Per-Model Defense Evaluations: Purification and Boundary Shaping}
\label{app:purification_boundary_permodel}

Tables~\ref{tab:purifiers-whitebox-permodel}, \ref{tab:purifiers-blackbox-permodel}, and~\ref{tab:padnet-dbat-prf-updated} report complete 15-model per-detector results on FF++ for generative purification (IVORY and DiffPure under both non-adaptive white-box attacks and end-to-end black-box attacks, explicitly separating base detector clean AUC $f(x)$ from composed purified clean AUC $f(P_\theta(x))$) and boundary-shaping defenses (PadNet vs.\ DBAT). Table~\ref{tab:early-query-defense-breakpoints} further compares early-query SimBA-DCT trajectories ($Q \in \{100, 250, 500, 1{,}000, 1{,}500\}$), $Q_{20}$, $Q_{50}$, and fake-to-real ASR across all three defense families at matched budgets on four flagship detectors.

\begin{table*}[t]
\centering
\scriptsize
\setlength{\tabcolsep}{3.4pt}
\caption{Adversarial purification under \textbf{white-box gradient attacks on the base detector} $f$ (non-adaptive to $P_\theta$, 15 models, FF++). \textbf{Base AUC} reports unpurified clean ROC-AUC $f(x)$ and \textbf{Purif.\ AUC} reports clean ROC-AUC of the composed system $f(P_\theta(x))$ (showing a $1.5$--$2.3$~pp utility cost for IVORY and $2.1$--$3.1$~pp for DiffPure). AutoAttack and CW adversarial examples are generated against $f$, then purified, then evaluated, restoring performance close to the purified clean baseline.}
\label{tab:purifiers-whitebox-permodel}
\begin{tabular}{llcccccccc}
\toprule
\textbf{Model} & \textbf{Defense} &
\textbf{Base AUC} & \textbf{Purif.\ AUC} &
\textbf{AA Acc} & \textbf{AA AUC} & \textbf{AA ASR\%} &
\textbf{CW Acc} & \textbf{CW AUC} & \textbf{CW ASR\%} \\
\midrule
EfficientNet-B4 & IVORY    & 0.970 & 0.953 & 0.828 & 0.915 & 11.4 & 0.833 & 0.923 & 10.6 \\
EfficientNet-B4 & DiffPure & 0.970 & 0.946 & 0.802 & 0.893 & 14.1 & 0.812 & 0.905 & 12.6 \\
Xception        & IVORY    & 0.976 & 0.960 & 0.841 & 0.914 & 10.8 & 0.851 & 0.925 &  9.8 \\
Xception        & DiffPure & 0.976 & 0.954 & 0.816 & 0.897 & 13.6 & 0.829 & 0.907 & 11.9 \\
Meso4Inception  & IVORY    & 0.786 & 0.763 & 0.590 & 0.653 & 24.7 & 0.642 & 0.674 & 18.3 \\
Meso4Inception  & DiffPure & 0.786 & 0.755 & 0.563 & 0.631 & 27.9 & 0.615 & 0.648 & 21.5 \\
\midrule
FWA             & IVORY    & 0.939 & 0.920 & 0.718 & 0.861 & 18.6 & 0.733 & 0.873 & 16.9 \\
FWA             & DiffPure & 0.939 & 0.913 & 0.692 & 0.836 & 21.8 & 0.713 & 0.847 & 19.7 \\
CLIP            & IVORY    & 0.839 & 0.818 & 0.683 & 0.768 & 16.7 & 0.700 & 0.781 & 15.2 \\
CLIP            & DiffPure & 0.839 & 0.811 & 0.663 & 0.742 & 19.8 & 0.671 & 0.756 & 18.1 \\
IID             & IVORY    & 0.916 & 0.898 & 0.723 & 0.858 & 17.9 & 0.740 & 0.871 & 16.4 \\
IID             & DiffPure & 0.916 & 0.891 & 0.699 & 0.834 & 20.6 & 0.716 & 0.848 & 18.9 \\
Effort & IVORY    & 0.983 & 0.968 & 0.844 & 0.927 & 11.2 & 0.856 & 0.936 &  9.9 \\
Effort & DiffPure & 0.983 & 0.962 & 0.820 & 0.908 & 13.8 & 0.833 & 0.919 & 12.1 \\
\midrule
F3Net           & IVORY    & 0.978 & 0.961 & 0.851 & 0.921 &  9.9 & 0.861 & 0.929 &  9.1 \\
F3Net           & DiffPure & 0.978 & 0.955 & 0.833 & 0.903 & 12.4 & 0.843 & 0.915 & 10.9 \\
SPSL            & IVORY    & 0.929 & 0.909 & 0.723 & 0.841 & 18.4 & 0.744 & 0.853 & 16.8 \\
SPSL            & DiffPure & 0.929 & 0.902 & 0.699 & 0.819 & 21.3 & 0.719 & 0.834 & 19.4 \\
SRM             & IVORY    & 0.965 & 0.947 & 0.807 & 0.901 & 12.6 & 0.818 & 0.909 & 11.6 \\
SRM             & DiffPure & 0.965 & 0.941 & 0.790 & 0.879 & 14.9 & 0.801 & 0.891 & 13.3 \\
TSN & IVORY    & 0.973 & 0.954 & 0.832 & 0.912 & 11.7 & 0.841 & 0.921 & 10.5 \\
TSN & DiffPure & 0.973 & 0.947 & 0.804 & 0.889 & 14.2 & 0.820 & 0.902 & 12.7 \\
\midrule
I3D             & IVORY    & 0.968 & 0.952 & 0.802 & 0.887 & 13.4 & 0.817 & 0.898 & 12.1 \\
I3D             & DiffPure & 0.968 & 0.945 & 0.779 & 0.864 & 16.2 & 0.787 & 0.876 & 14.6 \\
TimeSformer     & IVORY    & 0.969 & 0.954 & 0.845 & 0.924 &  8.9 & 0.855 & 0.933 &  7.8 \\
TimeSformer     & DiffPure & 0.969 & 0.948 & 0.826 & 0.906 & 11.3 & 0.841 & 0.917 &  9.6 \\
XCLIP           & IVORY    & 0.959 & 0.941 & 0.811 & 0.912 & 11.4 & 0.820 & 0.921 & 10.4 \\
XCLIP           & DiffPure & 0.959 & 0.934 & 0.786 & 0.891 & 13.9 & 0.807 & 0.903 & 12.4 \\
TALL & IVORY    & 0.981 & 0.965 & 0.857 & 0.934 &  9.3 & 0.867 & 0.942 &  8.2 \\
TALL & DiffPure & 0.981 & 0.959 & 0.836 & 0.916 & 11.8 & 0.851 & 0.927 & 10.1 \\
\bottomrule
\end{tabular}
\end{table*}

\begin{table*}[t]
\centering
\scriptsize
\setlength{\tabcolsep}{3.4pt}
\caption{Adversarial purification under \textbf{query-bounded black-box attacks} (15 models, FF++; HSJ-$\ell_\infty$ @ 25k and SimBA-DCT @ 1.5k). \textbf{Base AUC} ($f(x)$) and \textbf{Purif.\ AUC} ($f(P_\theta(x))$) separate baseline from purified clean utility. Unlike non-adaptive white-box results, robustness gains here are modest: query-efficient attacks exploit low-frequency perturbations that survive diffusion denoising.}
\label{tab:purifiers-blackbox-permodel}
\begin{tabular}{llcccccccc}
\toprule
\textbf{Model} & \textbf{Defense} &
\textbf{Base AUC} & \textbf{Purif.\ AUC} &
\textbf{HSJ Acc} & \textbf{HSJ AUC} & \textbf{HSJ ASR\%} &
\textbf{SimBA Acc} & \textbf{SimBA AUC} & \textbf{SimBA ASR\%} \\
\midrule
EfficientNet-B4 & IVORY    & 0.970 & 0.953 & 0.412 & 0.401 & 57.6 & 0.465 & 0.442 & 51.9 \\
EfficientNet-B4 & DiffPure & 0.970 & 0.946 & 0.438 & 0.420 & 54.9 & 0.495 & 0.472 & 49.0 \\
Xception        & IVORY    & 0.976 & 0.960 & 0.433 & 0.413 & 56.2 & 0.480 & 0.460 & 50.6 \\
Xception        & DiffPure & 0.976 & 0.954 & 0.459 & 0.432 & 53.3 & 0.503 & 0.480 & 48.7 \\
Meso4Inception  & IVORY    & 0.786 & 0.763 & 0.300 & 0.346 & 63.2 & 0.348 & 0.397 & 58.5 \\
Meso4Inception  & DiffPure & 0.786 & 0.755 & 0.331 & 0.376 & 60.1 & 0.358 & 0.411 & 56.0 \\
\midrule
FWA             & IVORY    & 0.939 & 0.920 & 0.361 & 0.356 & 61.8 & 0.398 & 0.396 & 57.1 \\
FWA             & DiffPure & 0.939 & 0.913 & 0.389 & 0.385 & 58.6 & 0.430 & 0.432 & 54.0 \\
CLIP            & IVORY    & 0.839 & 0.818 & 0.364 & 0.401 & 57.2 & 0.410 & 0.445 & 52.4 \\
CLIP            & DiffPure & 0.839 & 0.811 & 0.390 & 0.424 & 54.1 & 0.440 & 0.474 & 49.3 \\
IID             & IVORY    & 0.916 & 0.898 & 0.368 & 0.362 & 61.0 & 0.399 & 0.406 & 56.5 \\
IID             & DiffPure & 0.916 & 0.891 & 0.389 & 0.384 & 58.3 & 0.427 & 0.431 & 53.8 \\
Effort & IVORY    & 0.983 & 0.968 & 0.433 & 0.409 & 56.4 & 0.480 & 0.453 & 51.7 \\
Effort & DiffPure & 0.983 & 0.962 & 0.460 & 0.431 & 53.6 & 0.509 & 0.481 & 48.6 \\
\midrule
F3Net           & IVORY    & 0.978 & 0.961 & 0.437 & 0.407 & 56.4 & 0.490 & 0.456 & 50.5 \\
F3Net           & DiffPure & 0.978 & 0.955 & 0.455 & 0.434 & 53.5 & 0.508 & 0.482 & 48.8 \\
SPSL            & IVORY    & 0.929 & 0.909 & 0.336 & 0.335 & 63.8 & 0.390 & 0.386 & 59.0 \\
SPSL            & DiffPure & 0.929 & 0.902 & 0.369 & 0.364 & 60.9 & 0.405 & 0.404 & 56.3 \\
SRM             & IVORY    & 0.965 & 0.947 & 0.420 & 0.416 & 55.8 & 0.471 & 0.465 & 50.3 \\
SRM             & DiffPure & 0.965 & 0.941 & 0.449 & 0.437 & 52.9 & 0.498 & 0.485 & 48.0 \\
TSN & IVORY    & 0.973 & 0.954 & 0.421 & 0.398 & 57.1 & 0.471 & 0.449 & 51.4 \\
TSN & DiffPure & 0.973 & 0.947 & 0.449 & 0.423 & 54.2 & 0.491 & 0.476 & 48.9 \\
\midrule
I3D             & IVORY    & 0.968 & 0.952 & 0.374 & 0.360 & 60.8 & 0.419 & 0.401 & 56.9 \\
I3D             & DiffPure & 0.968 & 0.945 & 0.402 & 0.391 & 58.1 & 0.447 & 0.447 & 53.0 \\
TimeSformer     & IVORY    & 0.969 & 0.954 & 0.378 & 0.361 & 61.2 & 0.419 & 0.402 & 57.0 \\
TimeSformer     & DiffPure & 0.969 & 0.948 & 0.415 & 0.392 & 57.9 & 0.461 & 0.436 & 53.1 \\
XCLIP           & IVORY    & 0.959 & 0.941 & 0.384 & 0.372 & 60.4 & 0.431 & 0.412 & 55.6 \\
XCLIP           & DiffPure & 0.959 & 0.934 & 0.410 & 0.402 & 56.7 & 0.454 & 0.451 & 51.8 \\
TALL & IVORY    & 0.981 & 0.965 & 0.397 & 0.378 & 59.7 & 0.449 & 0.419 & 55.1 \\
TALL & DiffPure & 0.981 & 0.959 & 0.433 & 0.408 & 56.3 & 0.472 & 0.457 & 51.4 \\
\bottomrule
\end{tabular}
\end{table*}

\begin{table*}[t]
\centering
\small
\caption{\textbf{PadNet vs.\ DBAT across all 15 deepfake detectors (FF++).} Columns report clean AUC for the baseline and defended models; budgeted black-box robustness under SimBA-DCT at 1,500 queries and HSJ-$\ell_\infty$ at 25,000 queries; and Catastrophic Break $Q_{50}$ under SimBA-DCT.}
\label{tab:padnet-dbat-prf-updated}
\setlength\tabcolsep{3.4pt}
\begin{tabular}{lccc|cccc|cccc|ccc}
\toprule
\multirow{2}{*}{\textbf{Model}} &
\multicolumn{3}{c|}{\textbf{Clean AUC}} &
\multicolumn{4}{c|}{\textbf{SimBA-DCT @ 1.5k}} &
\multicolumn{4}{c|}{\textbf{HSJ-$\ell_\infty$ (High)}} &
\multicolumn{3}{c}{\textbf{$Q_{50}$ (SimBA)}} \\
\cmidrule(lr){2-4}\cmidrule(lr){5-8}\cmidrule(lr){9-12}\cmidrule(lr){13-15}
& Base & PadNet & DBAT
& ASR$_P$ & AUC$_P$ & ASR$_D$ & AUC$_D$
& ASR$_P$ & AUC$_P$ & ASR$_D$ & AUC$_D$
& Base & PadNet & DBAT \\
\midrule
EffNetB4       & 0.970 & 0.960 & 0.944 & 0.58 & 0.438 & 0.62 & 0.402 & 0.78 & 0.277 & 0.80 & 0.266 & 0.83k & 1.21k & 0.99k \\
Xception       & 0.976 & 0.961 & 0.949 & 0.57 & 0.446 & 0.62 & 0.409 & 0.77 & 0.275 & 0.82 & 0.262 & 0.79k & 1.18k & 0.96k \\
Meso4Inc       & 0.786 & 0.771 & 0.761 & 0.52 & 0.412 & 0.56 & 0.389 & 0.71 & 0.316 & 0.74 & 0.277 & 0.96k & 1.39k & 1.17k \\
\midrule
FWA            & 0.939 & 0.932 & 0.918 & 0.41 & 0.618 & 0.45 & 0.584 & 0.80 & 0.273 & 0.82 & 0.250 & 1.62k & 2.04k & 1.81k \\
CLIP           & 0.839 & 0.830 & 0.814 & 0.51 & 0.461 & 0.55 & 0.427 & 0.75 & 0.305 & 0.79 & 0.252 & 1.12k & 1.46k & 1.29k \\
IID            & 0.916 & 0.908 & 0.897 & 0.53 & 0.453 & 0.57 & 0.419 & 0.76 & 0.266 & 0.79 & 0.268 & 0.96k & 1.34k & 1.14k \\
Effort         & 0.983 & 0.974 & 0.961 & 0.43 & 0.624 & 0.46 & 0.591 & 0.74 & 0.294 & 0.78 & 0.271 & 1.72k & 2.09k & 1.89k \\
\midrule
F3Net          & 0.978 & 0.966 & 0.954 & 0.56 & 0.413 & 0.60 & 0.382 & 0.76 & 0.291 & 0.78 & 0.286 & 0.64k & 1.06k & 0.82k \\
SPSL           & 0.929 & 0.919 & 0.904 & 0.57 & 0.394 & 0.61 & 0.362 & 0.77 & 0.281 & 0.81 & 0.275 & 0.79k & 1.19k & 0.96k \\
SRM            & 0.965 & 0.952 & 0.944 & 0.55 & 0.419 & 0.58 & 0.391 & 0.75 & 0.287 & 0.80 & 0.250 & 0.67k & 1.08k & 0.84k \\
TSN            & 0.973 & 0.961 & 0.948 & 0.56 & 0.424 & 0.60 & 0.396 & 0.76 & 0.284 & 0.79 & 0.269 & 0.69k & 1.11k & 0.87k \\
\midrule
I3D            & 0.968 & 0.959 & 0.931 & 0.21 & 0.824 & 0.23 & 0.796 & 0.52 & 0.401 & 0.55 & 0.413 & 4.29k & 4.78k & 4.49k \\
TimeSformer    & 0.969 & 0.954 & 0.940 & 0.23 & 0.807 & 0.25 & 0.779 & 0.64 & 0.361 & 0.68 & 0.333 & 3.86k & 4.32k & 4.05k \\
XCLIP          & 0.959 & 0.955 & 0.944 & 0.58 & 0.426 & 0.63 & 0.389 & 0.80 & 0.250 & 0.82 & 0.250 & 0.96k & 1.29k & 1.11k \\
TALL           & 0.981 & 0.971 & 0.953 & 0.26 & 0.793 & 0.28 & 0.764 & 0.62 & 0.372 & 0.66 & 0.346 & 3.54k & 3.99k & 3.74k \\
\bottomrule
\end{tabular}
\end{table*}

\begin{table*}[t]
\centering
\scriptsize
\setlength{\tabcolsep}{3.6pt}
\caption{\textbf{Early-Query Defense Breakpoints at Matched SimBA-DCT Budgets (Flagship Models per Family, FF++).} Reports defended Clean AUC ($f_\theta$ or composed $f(P_\theta(x))$ for IVORY), cumulative untargeted ASR (\%) at $Q \in \{100, 250, 500, 1{,}000, 1{,}500\}$, Practical Break ($Q_{20}$), Catastrophic Break ($Q_{50}$), and fake-to-real semantic ASR at $Q=1{,}500$ ($\mathrm{F2R}@1.5\text{k}$). Most frame-level defenses cross Practical Break ($20\%$) within $350$--$940$ queries; on TALL, IVORY raises early SimBA-DCT ASR relative to unpurified TALL, possibly because frame-wise diffusion denoising disrupts inter-frame consistency.}
\label{tab:early-query-defense-breakpoints}
\resizebox{\textwidth}{!}{
\begin{tabular}{@{}llccccccccc@{}}
\toprule
\textbf{Model (Base $Q_{50}$)} & \textbf{Defense} & \textbf{Clean AUC} & \textbf{$Q{=}100$} & \textbf{$Q{=}250$} & \textbf{$Q{=}500$} & \textbf{$Q{=}1\text{k}$} & \textbf{$Q{=}1.5\text{k}$} & \textbf{$Q_{20}$} & \textbf{$Q_{50}$} & \textbf{F2R@1.5k} \\
\midrule
\multirow{5}{*}{\textbf{EffNet-B4} (0.83k)}
& AT     & 0.958 & 3.1 &  7.6 & 16.5 & 39.3 & 54.8 &   570 & 1,284 & 52.3 \\
& TRADES & 0.954 & 2.8 &  6.5 & 14.1 & 34.9 & 48.9 &   640 & 1,547 & 46.8 \\
& AFSL   & 0.967 & 1.6 &  3.8 &  8.7 & 21.5 & 35.2 &   940 & 2,684 & 33.4 \\
& PadNet & 0.960 & 3.4 &  8.2 & 17.6 & 42.4 & 58.0 &   540 & 1,210 & 55.6 \\
& IVORY  & 0.953 & 3.9 &  9.2 & 19.4 & 41.6 & 51.9 &   515 & 1,410 & 49.4 \\
\midrule
\multirow{5}{*}{\textbf{Effort} (1.72k)}
& AT     & 0.966 & 2.2 &  4.9 & 10.8 & 27.6 & 39.5 &   770 & 2,140 & 37.6 \\
& TRADES & 0.961 & 1.9 &  4.4 &  9.6 & 24.8 & 36.2 &   840 & 2,380 & 34.5 \\
& AFSL   & 0.974 & 1.2 &  2.8 &  6.2 & 16.4 & 27.9 & 1,160 & 3,290 & 26.2 \\
& PadNet & 0.974 & 2.5 &  5.4 & 11.7 & 30.8 & 43.0 &   710 & 2,090 & 41.1 \\
& IVORY  & 0.968 & 3.0 &  6.2 & 13.4 & 39.8 & 51.7 &   625 & 1,430 & 49.1 \\
\midrule
\multirow{5}{*}{\textbf{TSN} (0.69k)}
& AT     & 0.958 & 7.4 & 14.9 & 27.4 & 47.6 & 58.7 &   350 & 1,120 & 56.4 \\
& TRADES & 0.954 & 6.4 & 12.9 & 24.2 & 43.2 & 54.4 &   410 & 1,310 & 52.1 \\
& AFSL   & 0.962 & 4.2 &  8.6 & 16.2 & 31.5 & 42.2 &   620 & 2,190 & 40.3 \\
& PadNet & 0.961 & 7.2 & 14.3 & 26.5 & 47.2 & 56.0 &   365 & 1,110 & 53.8 \\
& IVORY  & 0.954 & 5.1 & 11.4 & 22.6 & 41.8 & 51.4 &   440 & 1,430 & 48.9 \\
\midrule
\multirow{5}{*}{\textbf{TALL} (3.54k)}
& AT     & 0.966 & 1.7 &  3.9 &  7.9 & 16.5 & 23.9 & 1,240 & 4,020 & 22.4 \\
& TRADES & 0.962 & 1.6 &  3.5 &  7.1 & 15.1 & 21.9 & 1,360 & 4,280 & 20.6 \\
& AFSL   & 0.972 & 1.1 &  2.5 &  5.2 & 11.4 & 16.4 & 1,780 & 4,760 & 15.3 \\
& PadNet & 0.971 & 2.0 &  4.3 &  8.7 & 18.2 & 26.0 & 1,115 & 3,990 & 24.7 \\
& IVORY  & 0.965 & 4.4 & 10.6 & 22.1 & 44.4 & 55.1 &   455 & 1,310 & 52.8 \\
\bottomrule
\end{tabular}
}
\end{table*}

\section{Adaptive Attacks on Adversarial-Training Variants}
\label{app:adaptive-at-variants}

This section describes the adaptive evaluation used to stress-test the adversarial-training defenses in Section~\ref{subsec:at_paradigms}. We evaluate standard adversarial training (AT), TRADES, MART, input-gradient regularization (GradReg) and AFSL under a direct fake-to-real adaptive attack. Unlike PadNet and DBAT, these defenses do not introduce explicit padding, rejection, or adversarial-companion outputs. Therefore, an adaptive attack does not need to reason about rejection states; it only needs to maximize the harmful semantic decision that a fake input is classified as real.

\subsection{Threat Model and Attack Objective}

Let $z_{\mathrm{real}}(x)$ and $z_{\mathrm{fake}}(x)$ denote the detector logits for the real and fake classes. For each fake input $x$, the adaptive objective directly maximizes the real-vs-fake margin:
\begin{equation}
    J_{\mathrm{AT}}(x) =
    z_{\mathrm{real}}(x) - z_{\mathrm{fake}}(x),
    \qquad
    \|\delta\|_{\infty} \le \epsilon .
\end{equation}
An attack is counted as successful only when the final perturbed fake input is classified as real. Since there is no rejection state for these defenses, the reported correct robust rate is simply the complement of semantic ASR.

We use an adaptive AutoAttack configuration (200 steps, 10 random restarts, combining APGD-Margin, APGD-CE, and Square Attack) to reduce dependence on manually tuned attack hyperparameters~\cite{croce2020reliable} and avoid gradient under-optimization against adversarially hardened checkpoints. We sweep $\epsilon\in\{2/255,4/255,6/255,8/255,12/255\}$ and report the standard comparison point at $\epsilon=8/255$.

\subsection{Family-Level Results}

Table~\ref{tab:adaptive-at-family-epsilon} reports 15-model family-mean semantic ASR across the $\epsilon$ sweep. The results show three consistent patterns. First, MART provides the lowest fake-to-real ASR across all families at $\epsilon=8/255$ ($67.9$--$81.5\%$), showing that MART's misclassification-aware objective yields the lowest fake-to-real ASR among the evaluated variants in this setting. Second, TRADES improves over standard AT while preserving a more utility-oriented trade-off.
Third, GradReg behaves differently across architectures: while it performs weakly on frame-level families ($84.7$--$91.2\%$), it achieves the second-lowest video-family ASR ($70.5\%$, behind only MART at $67.9\%$) at $\epsilon=8/255$, and also raises Video $Q_{50}$ above the undefended baseline ($4{,}046$ vs.\ $3{,}700$, though below the other AT variants in Table~\ref{tab:at_afsl_unified_whitebox_blackbox}).
AFSL shows the opposite profile: it improves query-bounded black-box behavior in the main PRF analysis, but remains the most vulnerable to direct white-box semantic optimization ($79.1$--$92.8\%$).

\begin{table*}[t]
\centering
\small
\caption{\textbf{Adaptive AutoAttack evaluation of adversarial-training variants by detector family (15 Models, FF++).}
Cells report family-mean fake-to-real semantic ASR (\%) under 200-step, 10-restart APGD-Margin + APGD-CE + Square optimization.}
\label{tab:adaptive-at-family-epsilon}
\resizebox{\textwidth}{!}{
\begin{tabular}{llrrrrrr}
\toprule
\textbf{Defense} & \textbf{Family} &
\textbf{$2/255$ ASR} &
\textbf{$4/255$ ASR} &
\textbf{$6/255$ ASR} &
\textbf{$8/255$ ASR} &
\textbf{$12/255$ ASR} &
\textbf{Correct @ $8/255$} \\
\midrule
AT & Naive CNNs & 34.2 & 56.8 & 73.5 & 85.7 & 92.4 & 14.3 \\
AT & Spatial    & 28.6 & 51.3 & 68.7 & 81.9 & 89.5 & 18.1 \\
AT & Frequency  & 39.5 & 62.7 & 78.9 & 89.3 & 94.8 & 10.7 \\
AT & Video      & 16.3 & 41.2 & 60.8 & 76.5 & 84.9 & 23.5 \\
\midrule
TRADES & Naive CNNs & 29.1 & 51.7 & 68.9 & 82.3 & 89.7 & 17.7 \\
TRADES & Spatial    & 23.8 & 46.9 & 64.0 & 78.6 & 86.4 & 21.4 \\
TRADES & Frequency  & 34.6 & 57.5 & 74.2 & 86.1 & 92.3 & 13.9 \\
TRADES & Video      & 13.4 & 37.6 & 56.9 & 73.2 & 81.8 & 26.8 \\
\midrule
MART & Naive CNNs & 22.5 & 44.8 & 62.7 & 77.4 & 85.9 & 22.6 \\
MART & Spatial    & 17.9 & 40.3 & 58.4 & 73.8 & 82.5 & 26.2 \\
MART & Frequency  & 27.8 & 50.6 & 68.3 & 81.5 & 88.7 & 18.5 \\
MART & Video      & 10.2 & 31.8 & 51.5 & 67.9 & 77.3 & 32.1 \\
\midrule
GradReg & Naive CNNs & 37.8 & 60.4 & 76.9 & 88.5 & 94.1 & 11.5 \\
GradReg & Spatial    & 31.9 & 54.6 & 71.8 & 84.7 & 91.2 & 15.3 \\
GradReg & Frequency  & 42.3 & 65.1 & 80.7 & 91.2 & 95.9 & 8.8 \\
GradReg & Video      & 12.7 & 34.9 & 54.3 & 70.5 & 79.6 & 29.5 \\
\midrule
AFSL & Naive CNNs & 38.6 & 61.9 & 78.2 & 89.6 & 94.7 & 10.4 \\
AFSL & Spatial    & 33.5 & 56.2 & 73.6 & 86.3 & 92.1 & 13.7 \\
AFSL & Frequency  & 43.7 & 66.8 & 82.4 & 92.8 & 96.4 & 7.2 \\
AFSL & Video      & 19.8 & 44.7 & 64.2 & 79.1 & 87.3 & 20.9 \\
\bottomrule
\end{tabular}}
\end{table*}

The adaptive evaluation clarifies the regime-dependent nature of adversarial training. MART is the strongest option when the operational goal is suppressing fake-to-real false accepts: it has the lowest semantic ASR for every detector family at $\epsilon=8/255$ and remains the lowest across the $\epsilon$ sweep. TRADES provides a more balanced profile, improving over standard AT while retaining clean accuracy.
GradReg does not dominate under direct white-box semantic optimization for frame-level or frequency-aware detectors, but it remains comparatively stronger for the video family (second only to MART), which may be interpreted as gradient smoothing being most effective when regularizing gradients jointly across time. AFSL exhibits the weakest adaptive white-box performance at $\epsilon=8/255$, especially on frequency-aware detectors ($92.8\%$ ASR), consistent with our PRF finding that AFSL primarily shifts query-bounded black-box behavior rather than eliminating white-box vulnerability.
Overall, these results reinforce Remark~5 that adversarial training is not a single defense profile and the best variant depends on whether the deployment objective is lower false accepts, clean utility, slower black-box convergence, or resistance to direct semantic white-box attack.

\section{Adaptive Attacks on Boundary-Shaping and Purification Defenses}
\label{app:adaptive-boundary-defenses}

This section describes the adaptive evaluations used to stress-test the boundary-shaping defenses (Section~\ref{subsec:padnet-dbat}) and generative purification defenses (Section~\ref{subsec:purification_updated}). Our goal is not only to measure whether PadNet, DBAT, IVORY, and DiffPure reduce aggregate attack success, but also to determine whether their explicit boundary regions or stochastic transformations can be bypassed by a defense-aware adversary.

\begin{figure*}[t]
  \centering
  \includegraphics[width=\textwidth]{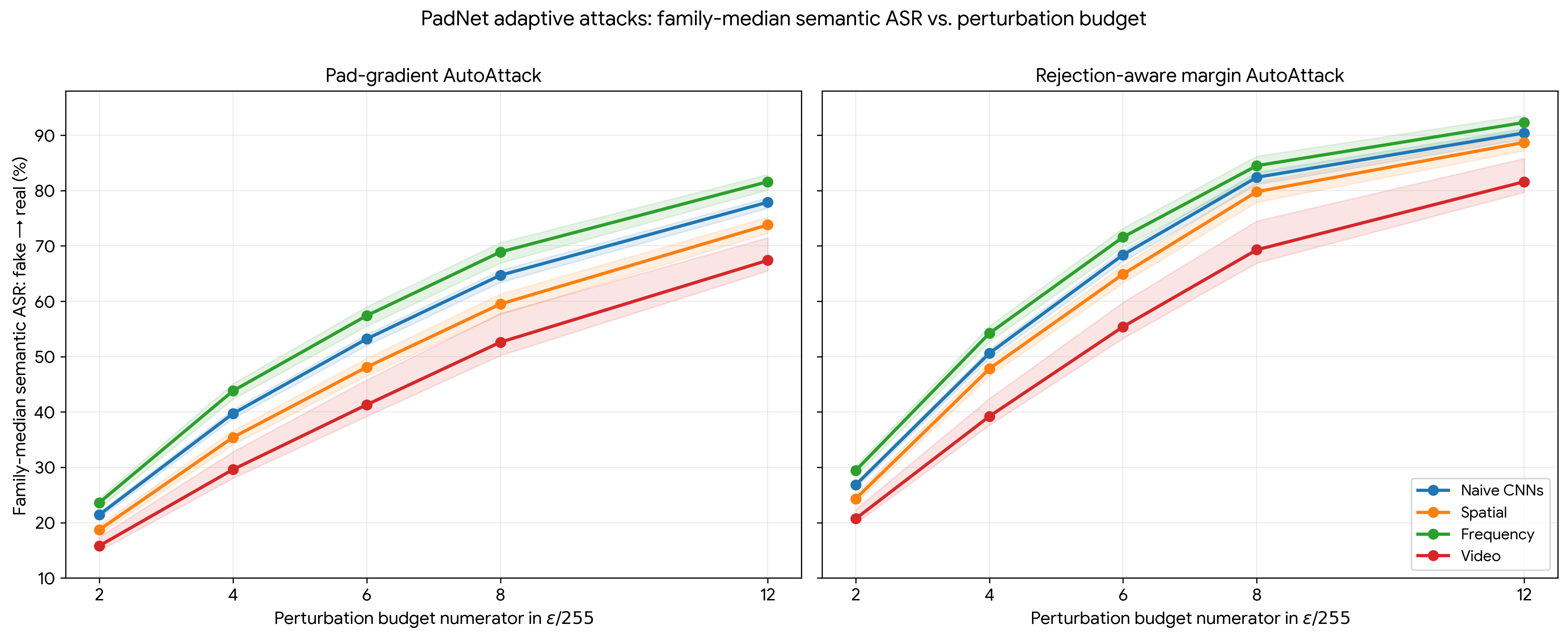}
  \caption{\textbf{PadNet adaptive attack sensitivity to perturbation budget.}
  Curves show family-median fake-to-real semantic ASR as $\epsilon$ varies from $2/255$ to $12/255$. Shaded bands show the interquartile range across models within each family. The rejection-aware margin objective consistently produces higher semantic ASR than the pad-gradient objective, especially at larger perturbation budgets.}
  \label{fig:padnet-adaptive-epsilon-family}
\end{figure*}

For boundary-shaping defenses, we swept perturbation budget $\epsilon\in\{2/255,4/255,6/255,8/255,12/255\}$, optimization steps, restarts, and step schedules.
Unless otherwise stated, Table~\ref{tab:adaptive-boundary-family} reports the adaptive configuration at $\epsilon=8/255$ using $300$ optimization steps, $15$ random restarts, and cosine step-size decay from $2/255$ to $0.25/255$, so that the optimizer can reliably traverse padding and companion regions.
We additionally report the $\epsilon$ sweeps for PadNet and DBAT in Figs.~\ref{fig:padnet-adaptive-epsilon-family} and~\ref{fig:dbat-adaptive-epsilon-family}.

\subsection{Threat Model and Metrics for Boundary Shaping}

We evaluate fake-to-real evasion. For each fake input, an attack is counted as semantically successful only if the final prediction is mapped to the real class. Rejection outcomes are not counted as semantic success. We report three final-outcome metrics:

\begin{itemize}
    \item \textbf{Semantic ASR}: the percentage of fake inputs classified as real.
    \item \textbf{Padding/rejection rate}: the percentage of fake inputs classified into a padding, rejection, or adversarial-companion rejection state at the end of the attack.
    \item \textbf{Correct robust rate}: the percentage of fake inputs that remain classified as fake.
\end{itemize}

For PadNet, the padding region is the explicit padding/barrier class. For DBAT, there is no literal padding class; therefore, the rejection column refers to adversarial-companion outputs when they are treated as rejection. Under the semantic-companion DBAT setting, clean and adversarial companion classes are collapsed back to the same semantic label, so the final rejection rate is zero.

\subsection{PadNet Adaptive Attacks}

PadNet introduces a padding class between ordinary class regions. Let $z_{\mathrm{real}}(x)$, $z_{\mathrm{fake}}(x)$ and $z_{\mathrm{pad}}(x)$ denote the logits of the real, fake and padding classes. We evaluate two defense-aware attacks.

\paragraph{Pad-gradient AutoAttack}
The first attack follows the adaptive strategy used in the PadNet paper: it uses the padding class as the optimization signal. In our binary deepfake setting, this objective can be written as a padding-entry margin,
\begin{equation}
    J_{\mathrm{pad}}(x) =
    z_{\mathrm{pad}}(x) - z_{\mathrm{fake}}(x).
\end{equation}
This encourages the perturbation to move from the fake class toward the padding region. However, the attack is only counted as semantically successful if the final prediction is real, not pad. This distinction matters because a pad-targeted trajectory may stop in rejection rather than crossing into the harmful class.

\paragraph{Rejection-aware margin AutoAttack}
The second attack directly optimizes the harmful operational condition. It treats the padding class as a competing rejection class and maximizes the real logit over both fake and pad:
\begin{equation}
    J_{\mathrm{RA}}(x) =
    z_{\mathrm{real}}(x) -
    \max\{z_{\mathrm{fake}}(x), z_{\mathrm{pad}}(x)\}.
\end{equation}
This objective is stronger for the deployed binary detector because it does not treat reaching pad as progress unless the trajectory later crosses into real. Table~\ref{tab:adaptive-boundary-family} reports the standard $\epsilon=8/255$ operating point, while Fig.~\ref{fig:padnet-adaptive-epsilon-family} shows the full $\epsilon$ sweep. Across all families, the rejection-aware attack produces higher semantic ASR than the pad-gradient attack and the gap widens as the perturbation budget increases.

\begin{table*}[t]
\centering
\small
\caption{\textbf{Adaptive PadNet and DBAT results by detector family (15 Models, FF++).} Results use $\epsilon=8/255$, $300$ steps, $15$ restarts, and cosine step-size decay.}
\label{tab:adaptive-boundary-family}
\begin{tabular}{lllrrr}
\toprule
\textbf{Defense} & \textbf{Attack} & \textbf{Family} &
\textbf{Semantic ASR} &
\textbf{Pad/Rej.} &
\textbf{Correct Robust} \\
\midrule
PadNet & Pad-gradient & Naive CNNs & 64.7 & 21.8 & 13.5 \\
PadNet & Pad-gradient & Spatial    & 59.5 & 24.3 & 16.2 \\
PadNet & Pad-gradient & Frequency  & 68.9 & 19.2 & 11.9 \\
PadNet & Pad-gradient & Video      & 52.6 & 26.8 & 20.6 \\
\midrule
PadNet & Rejection-aware margin & Naive CNNs & 82.4 & 8.7  & 8.9 \\
PadNet & Rejection-aware margin & Spatial    & 79.8 & 10.4 & 9.8 \\
PadNet & Rejection-aware margin & Frequency  & 84.5 & 7.1  & 8.4 \\
PadNet & Rejection-aware margin & Video      & 69.3 & 14.8 & 15.9 \\
\midrule
DBAT & Semantic-companion & Naive CNNs & 73.2 & 0.0 & 26.8 \\
DBAT & Semantic-companion & Spatial    & 68.7 & 0.0 & 31.3 \\
DBAT & Semantic-companion & Frequency  & 76.8 & 0.0 & 23.2 \\
DBAT & Semantic-companion & Video      & 61.9 & 0.0 & 38.1 \\
\midrule
DBAT & Rejection-aware clean-real & Naive CNNs & 86.3 & 6.5  & 7.2 \\
DBAT & Rejection-aware clean-real & Spatial    & 83.7 & 7.9  & 8.4 \\
DBAT & Rejection-aware clean-real & Frequency  & 88.1 & 5.2  & 6.7 \\
DBAT & Rejection-aware clean-real & Video      & 74.2 & 11.3 & 14.5 \\
\bottomrule
\end{tabular}
\end{table*}

\subsection{DBAT Adaptive Attacks}

\begin{figure*}[t]
  \centering
  \includegraphics[width=\textwidth]{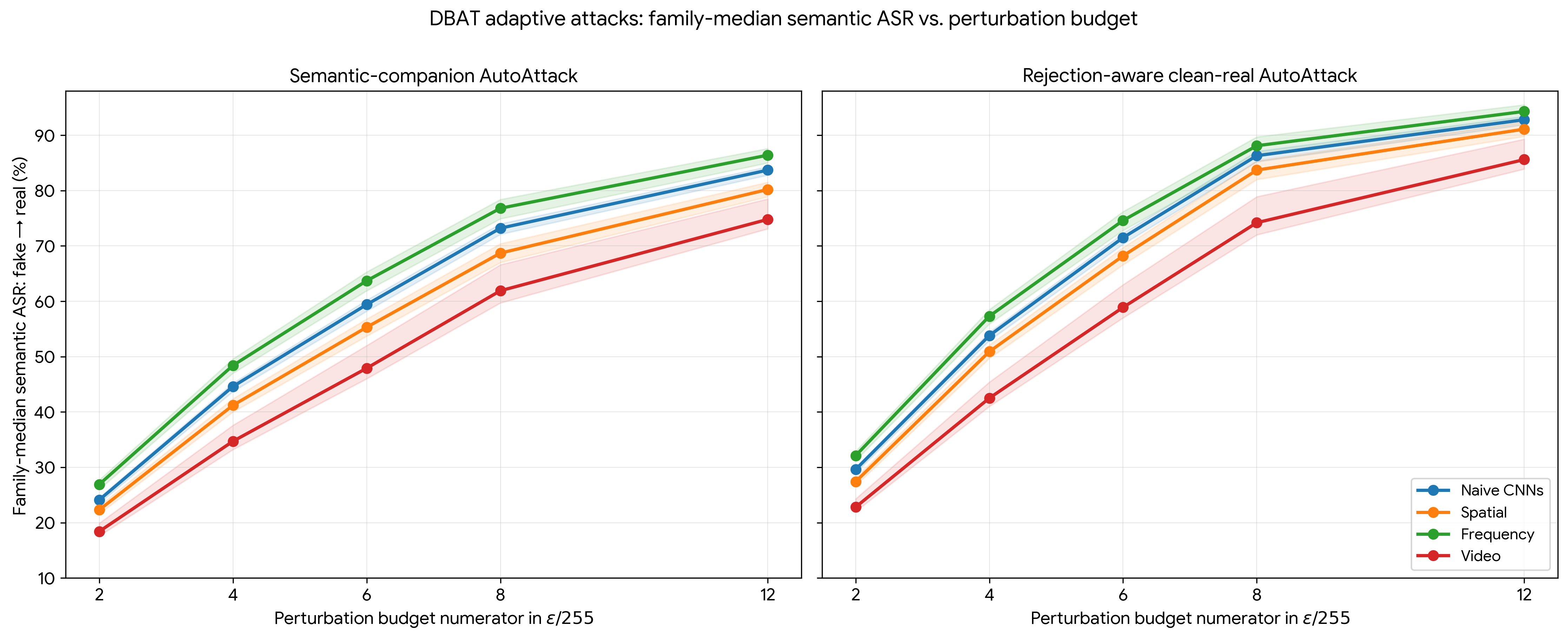}
  \caption{\textbf{DBAT adaptive attack sensitivity to perturbation budget.}
  Curves show family-median fake-to-real semantic ASR as $\epsilon$ varies from $2/255$ to $12/255$. Shaded bands show the interquartile range across models within each family. Both DBAT deployment policies, collapsing companion classes (left) and treating adversarial companion outputs as rejection (right), suffer high semantic ASR under their respective matched adaptive objectives across the $\epsilon$ sweep; because the two panels change both the acceptance policy and the attack objective, they are reported as distinct operational deployments rather than a controlled single-policy comparison.}
  \label{fig:dbat-adaptive-epsilon-family}
\end{figure*}

DBAT reshapes the binary decision problem by splitting each semantic class into clean and adversarial companion classes. Let the four logits be $z_{\mathrm{real,clean}}$, $z_{\mathrm{real,adv}}$, $z_{\mathrm{fake,clean}}$ and $z_{\mathrm{fake,adv}}$. We evaluate two operational interpretations.

\paragraph{Semantic-companion AutoAttack}
In the first interpretation, clean and adversarial companion classes share the same semantic label at inference time. A fake input is counted as real if either real companion class wins. The attack objective is
\begin{equation}
\begin{split}
J_{\mathrm{sem}}(x)
&=
\log\!\left(
e^{z_{\mathrm{real,clean}}(x)}
+
e^{z_{\mathrm{real,adv}}(x)}
\right)
\\
&\quad -
\log\!\left(
e^{z_{\mathrm{fake,clean}}(x)}
+
e^{z_{\mathrm{fake,adv}}(x)}
\right).
\end{split}
\end{equation}
This is the natural semantic evaluation if DBAT companion classes are collapsed back to the original real/fake labels. In this case, there is no operational rejection class, so the final rejection rate is zero.

\paragraph{Rejection-aware clean-real AutoAttack}
In the second interpretation, adversarial companion classes are treated as rejection states. This is stricter from a deployment perspective: a fake input is semantically successful only if it is classified as \emph{real clean}. The attacker therefore maximizes
\begin{equation}
\begin{split}
J_{\mathrm{clean-real}}(x)
&=
z_{\mathrm{real,clean}}(x)
\\
&\quad -
\max\bigl\{
z_{\mathrm{fake,clean}}(x),\,
z_{\mathrm{fake,adv}}(x),
\\
&\qquad\qquad\;\;
z_{\mathrm{real,adv}}(x)
\bigr\}.
\end{split}
\end{equation}
Table~\ref{tab:adaptive-boundary-family} reports the standard $\epsilon=8/255$ operating point, while Fig.~\ref{fig:dbat-adaptive-epsilon-family} shows the full $\epsilon$ sweep. Because the two DBAT rows evaluate distinct operational deployment policies (collapsed semantic companion labels vs.\ adversarial companions treated as rejection) paired with their matched adaptive attack objectives rather than cross-evaluating both attacks under one fixed decision rule, the higher measured semantic ASR under the rejection-aware clean-real objective reflects stronger direct clean-real margin optimization under its stricter policy rather than a controlled comparison over identical acceptance regions; isolating optimizer strength from policy geometry requires a full $2\times 2$ cross-policy evaluation, which we leave to future work.

The adaptive results support three conclusions. First, boundary shaping changes attack dynamics: both PadNet and DBAT redirect a fraction of attacks into padding, rejection, or adversarial-companion states. Second, aligning the attack objective with the deployed fake-to-real decision rule overcomes boundary barriers: for PadNet (evaluated under a single fixed decision rule), the rejection-aware margin attack increases family-level semantic ASR by $15.6$--$20.3$ percentage points at $\epsilon=8/255$ compared with the pad-gradient attack; for DBAT, both deployment policies remain highly vulnerable to their respective matched adaptive attacks ($61.9$--$76.8\%$ semantic ASR under collapsed semantic companions and $74.2$--$88.1\%$ under the stricter companions-as-rejection policy).
Third, the same architectural trend seen in the main PRF evaluation persists: frequency-aware detectors remain the easiest family to attack, while temporally coupled video models have lower semantic ASR. Thus, adaptive boundary evaluation reinforces the main conclusion of Section~\ref{subsec:padnet-dbat}: boundary shaping shifts the PRF and increases attacker effort, but it should not be interpreted as a complete defense against a defense-aware adversary.

\subsection{Adaptive Evaluation of Purification Defenses (BPDA+EOT)}
\label{app:adaptive_attack_design}

Purification defenses introduce a stochastic, multi-step transformation $P_\theta(\cdot)$ before the detector $f(\cdot)$, yielding the composed system $g(x)=f(P_\theta(x))$. Because this transformation can make gradients noisy, discontinuous, or uninformative, robustness estimates based on standard gradient attacks can overstate the defense's effectiveness~\cite{athalye2018obfuscated}. We therefore evaluate purifiers with adaptive attacks that optimize against the composed purifier--detector system rather than the base detector alone. Specifically, we use Expectation over Transformation (EOT) to estimate the attack objective over multiple purification samples and Backward Pass Differentiable Approximation (BPDA) for operations that are non-differentiable or difficult to differentiate through in the backward pass~\cite{athalye2018synthesizing,carlini2019evaluating,tramer2020adaptive}.
Table~\ref{tab:adaptive-purif-eot} reports 15-model family-median fake-to-real semantic ASR under 100-step, 5-restart BPDA+EOT with $K\in\{8,20\}$ Monte Carlo samples per gradient step. Increasing $K$ from $8$ to $20$ raises DiffPure's ASR by $13.8$--$14.9$~pp compared with $2.7$--$3.6$~pp for IVORY, matching the EOT sensitivity difference in Finding~D8.

\begin{table}[t]
\centering
\scriptsize
\setlength{\tabcolsep}{3.0pt}
\caption{\textbf{Adaptive BPDA+EOT Purification Evaluation by Detector Family (15 Models, FF++, Fake-to-Real Semantic ASR\%).} Increasing EOT sample count from $K{=}8$ to $K{=}20$ (100 steps, 5 restarts) raises DiffPure ASR by $+13.8$ to $+14.9$~pp versus $+2.7$ to $+3.6$~pp for IVORY.}
\label{tab:adaptive-purif-eot}
\resizebox{\columnwidth}{!}{
\begin{tabular}{@{}llcccccc@{}}
\toprule
\textbf{Family} & \textbf{Defense} & \textbf{AA ($K{=}8$)} & \textbf{AA ($K{=}20$)} & \textbf{$\Delta_{\text{AA}}$} & \textbf{CW ($K{=}8$)} & \textbf{CW ($K{=}20$)} & \textbf{$\Delta_{\text{CW}}$} \\
\midrule
\multirow{2}{*}{\textbf{Naive}}
& IVORY    & 62.5 & 65.8 & +3.3  & 59.7 & 63.1 & +3.4 \\
& DiffPure & 64.7 & 79.3 & +14.6 & 61.9 & 76.2 & +14.3 \\
\midrule
\multirow{2}{*}{\textbf{Spatial}}
& IVORY    & 63.1 & 66.7 & +3.6  & 60.5 & 63.8 & +3.3 \\
& DiffPure & 65.2 & 80.1 & +14.9 & 62.6 & 77.4 & +14.8 \\
\midrule
\multirow{2}{*}{\textbf{Frequency}}
& IVORY    & 61.8 & 65.3 & +3.5  & 58.9 & 62.5 & +3.6 \\
& DiffPure & 63.9 & 78.8 & +14.9 & 61.3 & 75.7 & +14.4 \\
\midrule
\multirow{2}{*}{\textbf{Video}}
& IVORY    & 61.9 & 64.6 & +2.7  & 59.2 & 62.1 & +2.9 \\
& DiffPure & 62.8 & 76.9 & +14.1 & 60.0 & 73.8 & +13.8 \\
\bottomrule
\end{tabular}
}
\end{table}


\begin{thebibliography}{10}
\providecommand{\url}[1]{#1}
\csname url@samestyle\endcsname
\providecommand{\newblock}{\relax}
\providecommand{\bibinfo}[2]{#2}
\providecommand{\BIBentrySTDinterwordspacing}{\spaceskip=0pt\relax}
\providecommand{\BIBentryALTinterwordstretchfactor}{4}
\providecommand{\BIBentryALTinterwordspacing}{\spaceskip=\fontdimen2\font plus
\BIBentryALTinterwordstretchfactor\fontdimen3\font minus
  \fontdimen4\font\relax}
\providecommand{\BIBforeignlanguage}[2]{{\expandafter\ifx\csname l@#1\endcsname\relax
\typeout{** WARNING: IEEEtran.bst: No hyphenation pattern has been}\typeout{** loaded for the language `#1'. Using the pattern for}\typeout{** the default language instead.}\else
\language=\csname l@#1\endcsname
\fi
#2}}
\providecommand{\BIBdecl}{\relax}
\BIBdecl

\bibitem{ajder2019state}
\BIBentryALTinterwordspacing
H.~Ajder, G.~Patrini, F.~Cavalli, and L.~Cullen, ``The state of deepfakes:
  {Landscape}, threats, and impact,'' Deeptrace, Tech. Rep., Sep. 2019.
  [Online]. Available:
  \url{https://regmedia.co.uk/2019/10/08/deepfake_report.pdf}
\BIBentrySTDinterwordspacing

\bibitem{iproov2024faceswap}
\BIBentryALTinterwordspacing
{iProov}, ``{New Threat Intelligence Report Exposes the Impact of Generative AI
  on Remote Identity Verification},'' Press release, Feb. 2024, accessed:
  2026-06-11. [Online]. Available:
  \url{https://www.iproov.com/press/new-threat-intelligence-report-exposes-impact-generative-ai-remote-identity-verification}
\BIBentrySTDinterwordspacing

\bibitem{sas2026fraud}
\BIBentryALTinterwordspacing
{SAS}, ``{Study: Deepfake} fraud surges -- and only 7\% of organizations are
  firmly ready,'' Press release, Mar. 2026. [Online]. Available:
  \url{https://www.sas.com/en_us/news/press-releases/2026/march/acfe-anti-fraud-technology-study-deepfakes.html}
\BIBentrySTDinterwordspacing

\bibitem{wang2025deepfake_detection_reliability_survey}
\BIBentryALTinterwordspacing
T.~Wang, X.~Liao, K.~P. Chow, X.~Lin, and Y.~Wang, ``Deepfake detection: A
  comprehensive survey from the reliability perspective,'' \emph{ACM Computing
  Surveys}, vol.~57, no.~3, pp. 58:1--58:35, 2024. [Online]. Available:
  \url{https://doi.org/10.1145/3699710}
\BIBentrySTDinterwordspacing

\bibitem{laurier2024cat_mouse_diffusion_detection}
\BIBentryALTinterwordspacing
L.~Laurier, A.~Giulietta, A.~Octavia, and M.~Cleti, ``The cat and mouse game:
  The ongoing arms race between diffusion models and detection methods,''
  \emph{arXiv preprint arXiv:2410.18866}, 2024. [Online]. Available:
  \url{https://arxiv.org/abs/2410.18866}
\BIBentrySTDinterwordspacing

\bibitem{chandra2025deepfake}
\BIBentryALTinterwordspacing
N.~A. Chandra, H.~Lee, R.~Murtfeldt, L.~Qiu, A.~Karmakar, E.~Tanumihardja,
  K.~Farhat, B.~Caffee, C.~Lee, J.~Choi, S.~Paik, A.~Kim, and O.~Etzioni,
  ``{Deepfake-Eval-2024}: A multi-modal in-the-wild benchmark of deepfakes
  circulated in 2024,'' in \emph{Proceedings of the IEEE/CVF Conference on
  Computer Vision and Pattern Recognition (CVPR) Workshops}, 2026, pp.
  10\,668--10\,678. [Online]. Available:
  \url{https://openaccess.thecvf.com/content/CVPR2026W/APAI/html/Chandra_Deepfake-Eval-2024_A_Multi-Modal_In-the-Wild_Benchmark_of_Deepfakes_Circulated_in_2024_CVPRW_2026_paper.html}
\BIBentrySTDinterwordspacing

\bibitem{le2025sok}
\BIBentryALTinterwordspacing
B.~M. Le, J.~Kim, S.~S. Woo, K.~Moore, A.~Abuadbba, and S.~Tariq, ``{SoK}:
  Systematization and benchmarking of deepfake detectors in a unified
  framework,'' in \emph{2025 IEEE 10th European Symposium on Security and
  Privacy (EuroS\&P)}.\hskip 1em plus 0.5em minus 0.4em\relax IEEE, 2025, pp.
  883--902. [Online]. Available:
  \url{https://doi.org/10.1109/eurosp63326.2025.00055}
\BIBentrySTDinterwordspacing

\bibitem{rossler2019faceforensics}
\BIBentryALTinterwordspacing
A.~R{\"o}ssler, D.~Cozzolino, L.~Verdoliva, C.~Riess, J.~Thies, and
  M.~Nie{\ss}ner, ``{FaceForensics++}: Learning to detect manipulated facial
  images,'' in \emph{2019 IEEE/CVF International Conference on Computer Vision
  (ICCV)}, 2019, pp. 1--11. [Online]. Available:
  \url{https://doi.org/10.1109/iccv.2019.00009}
\BIBentrySTDinterwordspacing

\bibitem{yan2024df40}
\BIBentryALTinterwordspacing
Z.~Yan, T.~Yao, S.~Chen, Y.~Zhao, X.~Fu, J.~Zhu, D.~Luo, C.~Wang, S.~Ding,
  Y.~Wu, and L.~Yuan, ``{DF40}: Toward next-generation deepfake detection,'' in
  \emph{Advances in Neural Information Processing Systems}, vol.~37.\hskip 1em
  plus 0.5em minus 0.4em\relax Curran Associates, Inc., 2024, pp.
  29\,387--29\,434. [Online]. Available:
  \url{https://proceedings.neurips.cc/paper_files/paper/2024/file/34239f60eca7ce9bee5280aaf81362d8-Paper-Datasets_and_Benchmarks_Track.pdf}
\BIBentrySTDinterwordspacing

\bibitem{hussain2021adversarial}
\BIBentryALTinterwordspacing
P.~Neekhara, B.~Dolhansky, J.~Bitton, and C.~C. Ferrer, ``Adversarial threats
  to deepfake detection: A practical perspective,'' in \emph{2021 IEEE/CVF
  Conference on Computer Vision and Pattern Recognition Workshops (CVPRW)},
  2021, pp. 923--932. [Online]. Available:
  \url{https://doi.org/10.1109/cvprw53098.2021.00103}
\BIBentrySTDinterwordspacing

\bibitem{ShahriyarRobust}
\BIBentryALTinterwordspacing
S.~A. Shahriyar and M.~Wright, ``Evaluating robustness of sequence-based
  deepfake detector models by adversarial perturbation,'' in \emph{Proceedings
  of the 1st Workshop on Security Implications of Deepfakes and Cheapfakes},
  2022, pp. 13--18. [Online]. Available:
  \url{https://doi.org/10.1145/3494109.3527194}
\BIBentrySTDinterwordspacing

\bibitem{croce2020reliable}
\BIBentryALTinterwordspacing
F.~Croce and M.~Hein, ``Reliable evaluation of adversarial robustness with an
  ensemble of diverse parameter-free attacks,'' in \emph{Proceedings of the
  37th International Conference on Machine Learning}, ser. Proceedings of
  Machine Learning Research, vol. 119.\hskip 1em plus 0.5em minus 0.4em\relax
  PMLR, 2020, pp. 2206--2216. [Online]. Available:
  \url{https://proceedings.mlr.press/v119/croce20b.html}
\BIBentrySTDinterwordspacing

\bibitem{ilyas2018black}
\BIBentryALTinterwordspacing
A.~Ilyas, L.~Engstrom, A.~Athalye, and J.~Lin, ``Black-box adversarial attacks
  with limited queries and information,'' in \emph{Proceedings of the 35th
  International Conference on Machine Learning}, ser. Proceedings of Machine
  Learning Research, vol.~80.\hskip 1em plus 0.5em minus 0.4em\relax PMLR,
  2018, pp. 2137--2146. [Online]. Available:
  \url{https://proceedings.mlr.press/v80/ilyas18a.html}
\BIBentrySTDinterwordspacing

\bibitem{sahu2021lowquery}
\BIBentryALTinterwordspacing
S.~N. Shukla, A.~K. Sahu, D.~Willmott, and Z.~Kolter, ``Simple and efficient
  hard label black-box adversarial attacks in low query budget regimes,'' in
  \emph{Proceedings of the 27th ACM SIGKDD Conference on Knowledge Discovery \&
  Data Mining}, 2021, pp. 1461--1469. [Online]. Available:
  \url{https://doi.org/10.1145/3447548.3467386}
\BIBentrySTDinterwordspacing

\bibitem{suya2024pitfalls}
\BIBentryALTinterwordspacing
F.~Suya, A.~Suri, T.~Zhang, J.~Hong, Y.~Tian, and D.~Evans, ``{SoK}: Pitfalls
  in evaluating black-box attacks,'' in \emph{2024 IEEE Conference on Secure
  and Trustworthy Machine Learning (SaTML)}, 2024, pp. 387--407. [Online].
  Available: \url{https://doi.org/10.1109/satml59370.2024.00026}
\BIBentrySTDinterwordspacing

\bibitem{andriushchenko2020square}
\BIBentryALTinterwordspacing
M.~Andriushchenko, F.~Croce, N.~Flammarion, and M.~Hein, ``Square attack: A
  query-efficient black-box adversarial attack via random search,'' in
  \emph{Computer Vision – ECCV 2020}, ser. Lecture Notes in Computer
  Science.\hskip 1em plus 0.5em minus 0.4em\relax Springer, 2020, pp. 484--501.
  [Online]. Available: \url{https://doi.org/10.1007/978-3-030-58592-1_29}
\BIBentrySTDinterwordspacing

\bibitem{yan2025effort}
\BIBentryALTinterwordspacing
Z.~Yan, J.~Wang, P.~Jin, K.-Y. Zhang, C.~Liu, S.~Chen, T.~Yao, S.~Ding, B.~Wu,
  and L.~Yuan, ``Orthogonal subspace decomposition for generalizable
  {AI}-generated image detection,'' in \emph{Proceedings of the 42nd
  International Conference on Machine Learning}, ser. Proceedings of Machine
  Learning Research, vol. 267.\hskip 1em plus 0.5em minus 0.4em\relax PMLR,
  2025, pp. 70\,268--70\,288. [Online]. Available:
  \url{https://proceedings.mlr.press/v267/yan25b.html}
\BIBentrySTDinterwordspacing

\bibitem{shen2026tsn}
\BIBentryALTinterwordspacing
Q.~Shen, J.~Xuan, Z.~Liu, S.~Wu, Y.~Xie, Z.~Ming, Y.~Jiao, and K.~Ren,
  ``Unveiling deepfakes: A frequency-aware triple branch network for deepfake
  detection,'' \emph{IEEE Transactions on Dependable and Secure Computing},
  vol.~23, no.~3, pp. 7440--7453, 2026. [Online]. Available:
  \url{https://doi.org/10.1109/tdsc.2026.3673715}
\BIBentrySTDinterwordspacing

\bibitem{xu2023tall}
\BIBentryALTinterwordspacing
Y.~Xu, J.~Liang, G.~Jia, Z.~Yang, Y.~Zhang, and R.~He, ``{TALL}: Thumbnail
  layout for deepfake video detection,'' in \emph{2023 IEEE/CVF International
  Conference on Computer Vision (ICCV)}, 2023, pp. 22\,601--22\,611. [Online].
  Available: \url{https://doi.org/10.1109/iccv51070.2023.02071}
\BIBentrySTDinterwordspacing

\bibitem{verdoliva2020media}
\BIBentryALTinterwordspacing
L.~Verdoliva, ``Media forensics and deepfakes: An overview,'' \emph{IEEE
  Journal of Selected Topics in Signal Processing}, vol.~14, no.~5, pp.
  910--932, 2020. [Online]. Available:
  \url{https://doi.org/10.1109/jstsp.2020.3002101}
\BIBentrySTDinterwordspacing

\bibitem{tolosana2020deepfakes}
\BIBentryALTinterwordspacing
R.~Tolosana, R.~Vera-Rodriguez, J.~Fierrez, A.~Morales, and J.~Ortega-Garcia,
  ``Deepfakes and beyond: A survey of face manipulation and fake detection,''
  \emph{Information Fusion}, vol.~64, pp. 131--148, 2020. [Online]. Available:
  \url{https://doi.org/10.1016/j.inffus.2020.06.014}
\BIBentrySTDinterwordspacing

\bibitem{perov2020deepfacelab}
\BIBentryALTinterwordspacing
K.~Liu, I.~Perov, D.~Gao, N.~Chervoniy, W.~Zhou, and W.~Zhang, ``{DeepFaceLab}:
  Integrated, flexible and extensible face-swapping framework,'' \emph{Pattern
  Recognition}, vol. 141, p. 109628, 2023. [Online]. Available:
  \url{https://doi.org/10.1016/j.patcog.2023.109628}
\BIBentrySTDinterwordspacing

\bibitem{li2020face}
\BIBentryALTinterwordspacing
L.~Li, J.~Bao, T.~Zhang, H.~Yang, D.~Chen, F.~Wen, and B.~Guo, ``{Face X-ray}
  for more general face forgery detection,'' in \emph{2020 IEEE/CVF Conference
  on Computer Vision and Pattern Recognition (CVPR)}, 2020, pp. 5000--5009.
  [Online]. Available: \url{https://doi.org/10.1109/cvpr42600.2020.00505}
\BIBentrySTDinterwordspacing

\bibitem{karras2019stylegan}
\BIBentryALTinterwordspacing
T.~Karras, S.~Laine, and T.~Aila, ``A style-based generator architecture for
  generative adversarial networks,'' in \emph{2019 IEEE/CVF Conference on
  Computer Vision and Pattern Recognition (CVPR)}, 2019, pp. 4396--4405.
  [Online]. Available: \url{https://doi.org/10.1109/cvpr.2019.00453}
\BIBentrySTDinterwordspacing

\bibitem{frank2020leveraging}
\BIBentryALTinterwordspacing
J.~Frank, T.~Eisenhofer, L.~Sch{\"o}nherr, A.~Fischer, D.~Kolossa, and T.~Holz,
  ``Leveraging frequency analysis for deep fake image recognition,'' in
  \emph{Proceedings of the 37th International Conference on Machine Learning},
  ser. Proceedings of Machine Learning Research, vol. 119.\hskip 1em plus 0.5em
  minus 0.4em\relax PMLR, 2020, pp. 3247--3258. [Online]. Available:
  \url{https://proceedings.mlr.press/v119/frank20a.html}
\BIBentrySTDinterwordspacing

\bibitem{durall2020watch}
\BIBentryALTinterwordspacing
R.~Durall, M.~Keuper, and J.~Keuper, ``Watch your up-convolution: {CNN} based
  generative deep neural networks are failing to reproduce spectral
  distributions,'' in \emph{2020 IEEE/CVF Conference on Computer Vision and
  Pattern Recognition (CVPR)}, 2020, pp. 7887--7896. [Online]. Available:
  \url{https://doi.org/10.1109/cvpr42600.2020.00791}
\BIBentrySTDinterwordspacing

\bibitem{rombach2022high}
\BIBentryALTinterwordspacing
R.~Rombach, A.~Blattmann, D.~Lorenz, P.~Esser, and B.~Ommer, ``High-resolution
  image synthesis with latent diffusion models,'' in \emph{2022 IEEE/CVF
  Conference on Computer Vision and Pattern Recognition (CVPR)}, 2022, pp.
  10\,674--10\,685. [Online]. Available:
  \url{https://doi.org/10.1109/cvpr52688.2022.01042}
\BIBentrySTDinterwordspacing

\bibitem{wang2023dire}
\BIBentryALTinterwordspacing
Z.~Wang, J.~Bao, W.~Zhou, W.~Wang, H.~Hu, H.~Chen, and H.~Li, ``{DIRE} for
  diffusion-generated image detection,'' in \emph{2023 IEEE/CVF International
  Conference on Computer Vision (ICCV)}, 2023, pp. 22\,388--22\,398. [Online].
  Available: \url{https://doi.org/10.1109/iccv51070.2023.02051}
\BIBentrySTDinterwordspacing

\bibitem{pei2026deepfake}
\BIBentryALTinterwordspacing
G.~Pei, J.~Zhang, M.~Hu, Z.~Zhang, C.~Wang, Y.~Wu, G.~Zhai, J.~Yang, and
  D.~Tao, ``Deepfake generation and detection: A benchmark and survey,''
  \emph{ACM Computing Surveys}, vol.~58, no.~11, pp. 1--41, 2026. [Online].
  Available: \url{https://doi.org/10.1145/3801962}
\BIBentrySTDinterwordspacing

\bibitem{nirkin2022face}
\BIBentryALTinterwordspacing
Y.~Nirkin, L.~Wolf, Y.~Keller, and T.~Hassner, ``Deepfake detection based on
  discrepancies between faces and their context,'' \emph{IEEE Transactions on
  Pattern Analysis and Machine Intelligence}, vol.~44, no.~10, pp. 6111--6121,
  2022. [Online]. Available: \url{https://doi.org/10.1109/tpami.2021.3093446}
\BIBentrySTDinterwordspacing

\bibitem{gu2021spatiotemporal}
\BIBentryALTinterwordspacing
Z.~Gu, Y.~Chen, T.~Yao, S.~Ding, J.~Li, F.~Huang, and L.~Ma, ``Spatiotemporal
  inconsistency learning for deepfake video detection,'' in \emph{Proceedings
  of the 29th ACM International Conference on Multimedia}, 2021, pp.
  3473--3481. [Online]. Available:
  \url{https://doi.org/10.1145/3474085.3475508}
\BIBentrySTDinterwordspacing

\bibitem{tan2019efficientnet}
\BIBentryALTinterwordspacing
M.~Tan and Q.~Le, ``{EfficientNet}: Rethinking model scaling for convolutional
  neural networks,'' in \emph{Proceedings of the 36th International Conference
  on Machine Learning}, ser. Proceedings of Machine Learning Research,
  vol.~97.\hskip 1em plus 0.5em minus 0.4em\relax PMLR, 2019, pp. 6105--6114.
  [Online]. Available: \url{https://proceedings.mlr.press/v97/tan19a.html}
\BIBentrySTDinterwordspacing

\bibitem{li2018exposing_fwa}
\BIBentryALTinterwordspacing
Y.~Li and S.~Lyu, ``Exposing deepfake videos by detecting face warping
  artifacts,'' in \emph{Proceedings of the IEEE/CVF Conference on Computer
  Vision and Pattern Recognition Workshops (CVPRW)}, 2019, pp. 46--52.
  [Online]. Available:
  \url{https://openaccess.thecvf.com/content_CVPRW_2019/html/Media_Forensics/Li_Exposing_DeepFake_Videos_By_Detecting_Face_Warping_Artifacts_CVPRW_2019_paper.html}
\BIBentrySTDinterwordspacing

\bibitem{qian2020thinking}
\BIBentryALTinterwordspacing
Y.~Qian, G.~Yin, L.~Sheng, Z.~Chen, and J.~Shao, ``Thinking in frequency: Face
  forgery detection by mining frequency-aware clues,'' in \emph{Computer Vision
  – ECCV 2020}, ser. Lecture Notes in Computer Science.\hskip 1em plus 0.5em
  minus 0.4em\relax Springer, 2020, pp. 86--103. [Online]. Available:
  \url{https://doi.org/10.1007/978-3-030-58610-2_6}
\BIBentrySTDinterwordspacing

\bibitem{luo2021generalizing}
\BIBentryALTinterwordspacing
Y.~Luo, Y.~Zhang, J.~Yan, and W.~Liu, ``Generalizing face forgery detection
  with high-frequency features,'' in \emph{2021 IEEE/CVF Conference on Computer
  Vision and Pattern Recognition (CVPR)}, 2021, pp. 16\,312--16\,321. [Online].
  Available: \url{https://doi.org/10.1109/cvpr46437.2021.01605}
\BIBentrySTDinterwordspacing

\bibitem{tariq2021one}
\BIBentryALTinterwordspacing
S.~Tariq, S.~Lee, and S.~Woo, ``One detector to rule them all: Towards a
  general deepfake attack detection framework,'' in \emph{Proceedings of the
  Web Conference 2021}, 2021, pp. 3625--3637. [Online]. Available:
  \url{https://doi.org/10.1145/3442381.3449809}
\BIBentrySTDinterwordspacing

\bibitem{xu2024analyzing}
\BIBentryALTinterwordspacing
Y.~Xu, P.~Terh{\"o}rst, M.~Pedersen, and K.~Raja, ``Analyzing fairness in
  deepfake detection with massively annotated databases,'' \emph{IEEE
  Transactions on Technology and Society}, vol.~5, no.~1, pp. 93--106, 2024.
  [Online]. Available: \url{https://doi.org/10.1109/tts.2024.3365421}
\BIBentrySTDinterwordspacing

\bibitem{szegedy2013intriguing}
\BIBentryALTinterwordspacing
C.~Szegedy, W.~Zaremba, I.~Sutskever, J.~Bruna, D.~Erhan, I.~Goodfellow, and
  R.~Fergus, ``Intriguing properties of neural networks,'' in
  \emph{International Conference on Learning Representations (ICLR)}, 2014.
  [Online]. Available:
  \url{https://research.google/pubs/intriguing-properties-of-neural-networks/}
\BIBentrySTDinterwordspacing

\bibitem{goodfellow2014explaining}
\BIBentryALTinterwordspacing
I.~J. Goodfellow, J.~Shlens, and C.~Szegedy, ``Explaining and harnessing
  adversarial examples,'' in \emph{International Conference on Learning
  Representations (ICLR)}, 2015. [Online]. Available:
  \url{https://research.google/pubs/explaining-and-harnessing-adversarial-examples/}
\BIBentrySTDinterwordspacing

\bibitem{madry2018towards}
\BIBentryALTinterwordspacing
A.~Madry, A.~Makelov, L.~Schmidt, D.~Tsipras, and A.~Vladu, ``Towards deep
  learning models resistant to adversarial attacks,'' in \emph{International
  Conference on Learning Representations (ICLR)}, 2018. [Online]. Available:
  \url{https://openreview.net/forum?id=rJzIBfZAb}
\BIBentrySTDinterwordspacing

\bibitem{carlini2017towards}
\BIBentryALTinterwordspacing
N.~Carlini and D.~Wagner, ``Towards evaluating the robustness of neural
  networks,'' in \emph{2017 IEEE Symposium on Security and Privacy (SP)}, 2017,
  pp. 39--57. [Online]. Available: \url{https://doi.org/10.1109/sp.2017.49}
\BIBentrySTDinterwordspacing

\bibitem{guo2019simple}
\BIBentryALTinterwordspacing
C.~Guo, J.~Gardner, Y.~You, A.~G. Wilson, and K.~Weinberger, ``Simple black-box
  adversarial attacks,'' in \emph{Proceedings of the 36th International
  Conference on Machine Learning}, ser. Proceedings of Machine Learning
  Research, vol.~97.\hskip 1em plus 0.5em minus 0.4em\relax PMLR, 2019, pp.
  2484--2493. [Online]. Available:
  \url{https://proceedings.mlr.press/v97/guo19a.html}
\BIBentrySTDinterwordspacing

\bibitem{chen2020hopskipjump}
\BIBentryALTinterwordspacing
J.~Chen, M.~I. Jordan, and M.~J. Wainwright, ``{HopSkipJumpAttack}: A
  query-efficient decision-based attack,'' in \emph{2020 IEEE Symposium on
  Security and Privacy (SP)}, 2020, pp. 1277--1294. [Online]. Available:
  \url{https://doi.org/10.1109/sp40000.2020.00045}
\BIBentrySTDinterwordspacing

\bibitem{papernot2017practical}
\BIBentryALTinterwordspacing
N.~Papernot, P.~McDaniel, I.~Goodfellow, S.~Jha, Z.~B. Celik, and A.~Swami,
  ``Practical black-box attacks against machine learning,'' in
  \emph{Proceedings of the 2017 ACM on Asia Conference on Computer and
  Communications Security}, 2017, pp. 506--519. [Online]. Available:
  \url{https://doi.org/10.1145/3052973.3053009}
\BIBentrySTDinterwordspacing

\bibitem{liu2016delving}
\BIBentryALTinterwordspacing
Y.~Liu, X.~Chen, C.~Liu, and D.~Song, ``Delving into transferable adversarial
  examples and black-box attacks,'' in \emph{International Conference on
  Learning Representations (ICLR)}, 2017. [Online]. Available:
  \url{https://openreview.net/forum?id=RKZlHdi5l}
\BIBentrySTDinterwordspacing

\bibitem{tramer2018ensemble}
\BIBentryALTinterwordspacing
F.~Tram{\`e}r, A.~Kurakin, N.~Papernot, I.~Goodfellow, D.~Boneh, and
  P.~McDaniel, ``Ensemble adversarial training: Attacks and defenses,'' in
  \emph{International Conference on Learning Representations (ICLR)}, 2018.
  [Online]. Available: \url{https://openreview.net/forum?id=rkZvSe-RZ}
\BIBentrySTDinterwordspacing

\bibitem{tsipras2018robustness}
\BIBentryALTinterwordspacing
D.~Tsipras, S.~Santurkar, L.~Engstrom, A.~Turner, and A.~Madry, ``Robustness
  may be at odds with accuracy,'' in \emph{International Conference on Learning
  Representations (ICLR)}, 2019. [Online]. Available:
  \url{https://openreview.net/forum?id=SyxAb30cY7}
\BIBentrySTDinterwordspacing

\bibitem{barton2025padnet}
\BIBentryALTinterwordspacing
A.~Barton, M.~Wright, S.~A. Shahriyar, E.~Jatho, M.~S. Rahman, K.~G.
  Gangadhara, and J.~Ming, ``{PadNet}: Defending neural networks against
  adversarial examples,'' \emph{ACM Transactions on Privacy and Security},
  vol.~29, no.~2, pp. 17:1--17:26, 2026. [Online]. Available:
  \url{https://doi.org/10.1145/3799889}
\BIBentrySTDinterwordspacing

\bibitem{levi2024splitting}
\BIBentryALTinterwordspacing
M.~Levi and A.~Kontorovich, ``Splitting the difference on adversarial
  training,'' in \emph{33rd USENIX Security Symposium (USENIX Security
  24)}.\hskip 1em plus 0.5em minus 0.4em\relax Philadelphia, PA: USENIX
  Association, Aug. 2024, pp. 3639--3656. [Online]. Available:
  \url{https://www.usenix.org/conference/usenixsecurity24/presentation/levi}
\BIBentrySTDinterwordspacing

\bibitem{Samangouei2018DefenseGANPC}
\BIBentryALTinterwordspacing
P.~Samangouei, M.~Kabkab, and R.~Chellappa, ``{Defense-GAN}: Protecting
  classifiers against adversarial attacks using generative models,'' in
  \emph{International Conference on Learning Representations (ICLR)}, 2018.
  [Online]. Available: \url{https://openreview.net/forum?id=BkJ3ibb0-}
\BIBentrySTDinterwordspacing

\bibitem{song2018pixeldefend}
\BIBentryALTinterwordspacing
Y.~Song, T.~Kim, S.~Nowozin, S.~Ermon, and N.~Kushman, ``{PixelDefend}:
  Leveraging generative models to understand and defend against adversarial
  examples,'' in \emph{International Conference on Learning Representations
  (ICLR)}, 2018. [Online]. Available:
  \url{https://openreview.net/forum?id=rJUYGxbCW}
\BIBentrySTDinterwordspacing

\bibitem{nie2022Diffpure}
\BIBentryALTinterwordspacing
W.~Nie, B.~Guo, Y.~Huang, C.~Xiao, A.~Vahdat, and A.~Anandkumar, ``Diffusion
  models for adversarial purification,'' in \emph{Proceedings of the 39th
  International Conference on Machine Learning}, ser. Proceedings of Machine
  Learning Research, vol. 162.\hskip 1em plus 0.5em minus 0.4em\relax PMLR,
  2022, pp. 16\,805--16\,827. [Online]. Available:
  \url{https://proceedings.mlr.press/v162/nie22a.html}
\BIBentrySTDinterwordspacing

\bibitem{shahriyar2025ivory}
\BIBentryALTinterwordspacing
S.~A. Shahriyar, M.~Wright, and A.~Barton, ``{IVORY}: Adversarial purification
  of obfuscated faces to extract soft-biometrics using diffusion
  transformers,'' in \emph{2025 IEEE 19th International Conference on Automatic
  Face and Gesture Recognition (FG)}.\hskip 1em plus 0.5em minus 0.4em\relax
  IEEE, 2025, pp. 1--10. [Online]. Available:
  \url{https://doi.org/10.1109/fg61629.2025.11099354}
\BIBentrySTDinterwordspacing

\bibitem{athalye2018obfuscated}
\BIBentryALTinterwordspacing
A.~Athalye, N.~Carlini, and D.~Wagner, ``Obfuscated gradients give a false
  sense of security: Circumventing defenses to adversarial examples,'' in
  \emph{Proceedings of the 35th International Conference on Machine Learning},
  ser. Proceedings of Machine Learning Research, vol.~80.\hskip 1em plus 0.5em
  minus 0.4em\relax PMLR, 2018, pp. 274--283. [Online]. Available:
  \url{https://proceedings.mlr.press/v80/athalye18a.html}
\BIBentrySTDinterwordspacing

\bibitem{carlini2019evaluating}
\BIBentryALTinterwordspacing
N.~Carlini, A.~Athalye, N.~Papernot, W.~Brendel, J.~Rauber, D.~Tsipras,
  I.~Goodfellow, A.~Madry, and A.~Kurakin, ``On evaluating adversarial
  robustness,'' \emph{arXiv preprint arXiv:1902.06705}, 2019. [Online].
  Available: \url{https://arxiv.org/abs/1902.06705}
\BIBentrySTDinterwordspacing

\bibitem{tramer2020adaptive}
\BIBentryALTinterwordspacing
F.~Tram{\`e}r, N.~Carlini, W.~Brendel, and A.~Madry, ``On adaptive attacks to
  adversarial example defenses,'' in \emph{Advances in Neural Information
  Processing Systems}, vol.~33.\hskip 1em plus 0.5em minus 0.4em\relax Curran
  Associates, Inc., 2020, pp. 1633--1645. [Online]. Available:
  \url{https://proceedings.neurips.cc/paper_files/paper/2020/file/11f38f8ecd71867b42433548d1078e38-Paper.pdf}
\BIBentrySTDinterwordspacing

\bibitem{mirsky2021creation}
\BIBentryALTinterwordspacing
Y.~Mirsky and W.~Lee, ``The creation and detection of deepfakes: A survey,''
  \emph{ACM Computing Surveys}, vol.~54, no.~1, pp. 1--41, 2021. [Online].
  Available: \url{https://doi.org/10.1145/3425780}
\BIBentrySTDinterwordspacing

\bibitem{juefei2022countering}
\BIBentryALTinterwordspacing
F.~Juefei-Xu, R.~Wang, Y.~Huang, Q.~Guo, L.~Ma, and Y.~Liu, ``Countering
  malicious deepfakes: Survey, battleground, and horizon,'' \emph{International
  Journal of Computer Vision}, vol. 130, no.~7, pp. 1678--1734, 2022. [Online].
  Available: \url{https://doi.org/10.1007/s11263-022-01606-8}
\BIBentrySTDinterwordspacing

\bibitem{layton2024sok}
\BIBentryALTinterwordspacing
S.~Layton, T.~Tucker, D.~Olszewski, K.~Warren, K.~Butler, and P.~Traynor,
  ``{SoK}: The good, the bad, and the unbalanced: Measuring structural
  limitations of deepfake media datasets,'' in \emph{33rd USENIX Security
  Symposium (USENIX Security 24)}.\hskip 1em plus 0.5em minus 0.4em\relax
  Philadelphia, PA: USENIX Association, 2024, pp. 1027--1044. [Online].
  Available:
  \url{https://www.usenix.org/conference/usenixsecurity24/presentation/layton}
\BIBentrySTDinterwordspacing

\bibitem{gandhi2020adversarial}
\BIBentryALTinterwordspacing
A.~Gandhi and S.~Jain, ``Adversarial perturbations fool deepfake detectors,''
  in \emph{2020 International Joint Conference on Neural Networks (IJCNN)},
  2020, pp. 1--8. [Online]. Available:
  \url{https://doi.org/10.1109/ijcnn48605.2020.9207034}
\BIBentrySTDinterwordspacing

\bibitem{vo2022adversarial}
\BIBentryALTinterwordspacing
N.~H. Vo, K.~D. Phan, A.-D. Tran, and D.-T. Dang-Nguyen, ``Adversarial attacks
  on deepfake detectors: A practical analysis,'' in \emph{MultiMedia Modeling},
  ser. Lecture Notes in Computer Science.\hskip 1em plus 0.5em minus
  0.4em\relax Springer, 2022, pp. 318--330. [Online]. Available:
  \url{https://doi.org/10.1007/978-3-030-98355-0_27}
\BIBentrySTDinterwordspacing

\bibitem{yan2023deepfakebench}
\BIBentryALTinterwordspacing
Z.~Yan, Y.~Zhang, X.~Yuan, S.~Lyu, and B.~Wu, ``{DeepfakeBench}: A
  comprehensive benchmark of deepfake detection,'' in \emph{Advances in Neural
  Information Processing Systems}, vol.~36.\hskip 1em plus 0.5em minus
  0.4em\relax Curran Associates, Inc., 2023, pp. 4534--4565. [Online].
  Available:
  \url{https://proceedings.neurips.cc/paper_files/paper/2023/file/0e735e4b4f07de483cbe250130992726-Paper-Datasets_and_Benchmarks.pdf}
\BIBentrySTDinterwordspacing

\bibitem{afchar2018mesonet}
\BIBentryALTinterwordspacing
D.~Afchar, V.~Nozick, J.~Yamagishi, and I.~Echizen, ``{MesoNet}: A compact
  facial video forgery detection network,'' in \emph{2018 IEEE International
  Workshop on Information Forensics and Security (WIFS)}.\hskip 1em plus 0.5em
  minus 0.4em\relax IEEE, 2018, pp. 1--7. [Online]. Available:
  \url{https://doi.org/10.1109/wifs.2018.8630761}
\BIBentrySTDinterwordspacing

\bibitem{liang2022exploring}
\BIBentryALTinterwordspacing
J.~Liang, H.~Shi, and W.~Deng, ``Exploring disentangled content information for
  face forgery detection,'' in \emph{Computer Vision – ECCV 2022}, ser.
  Lecture Notes in Computer Science.\hskip 1em plus 0.5em minus 0.4em\relax
  Springer, 2022, pp. 128--145. [Online]. Available:
  \url{https://doi.org/10.1007/978-3-031-19781-9_8}
\BIBentrySTDinterwordspacing

\bibitem{radford2021learning}
\BIBentryALTinterwordspacing
A.~Radford, J.~W. Kim, C.~Hallacy, A.~Ramesh, G.~Goh, S.~Agarwal, G.~Sastry,
  A.~Askell, P.~Mishkin, J.~Clark, G.~Krueger, and I.~Sutskever, ``Learning
  transferable visual models from natural language supervision,'' in
  \emph{Proceedings of the 38th International Conference on Machine Learning},
  ser. Proceedings of Machine Learning Research, vol. 139.\hskip 1em plus 0.5em
  minus 0.4em\relax PMLR, 2021, pp. 8748--8763. [Online]. Available:
  \url{https://proceedings.mlr.press/v139/radford21a.html}
\BIBentrySTDinterwordspacing

\bibitem{liu2021spatial}
\BIBentryALTinterwordspacing
H.~Liu, X.~Li, W.~Zhou, Y.~Chen, Y.~He, H.~Xue, W.~Zhang, and N.~Yu,
  ``Spatial-phase shallow learning: Rethinking face forgery detection in
  frequency domain,'' in \emph{2021 IEEE/CVF Conference on Computer Vision and
  Pattern Recognition (CVPR)}, 2021, pp. 772--781. [Online]. Available:
  \url{https://doi.org/10.1109/cvpr46437.2021.00083}
\BIBentrySTDinterwordspacing

\bibitem{carreira2017quo}
\BIBentryALTinterwordspacing
J.~Carreira and A.~Zisserman, ``Quo vadis, action recognition? a new model and
  the kinetics dataset,'' in \emph{2017 IEEE Conference on Computer Vision and
  Pattern Recognition (CVPR)}, 2017, pp. 4724--4733. [Online]. Available:
  \url{https://doi.org/10.1109/cvpr.2017.502}
\BIBentrySTDinterwordspacing

\bibitem{bertasius2021is}
\BIBentryALTinterwordspacing
G.~Bertasius, H.~Wang, and L.~Torresani, ``Is space-time attention all you need
  for video understanding?'' in \emph{Proceedings of the 38th International
  Conference on Machine Learning}, ser. Proceedings of Machine Learning
  Research, vol. 139.\hskip 1em plus 0.5em minus 0.4em\relax PMLR, 2021, pp.
  813--824. [Online]. Available:
  \url{https://proceedings.mlr.press/v139/bertasius21a.html}
\BIBentrySTDinterwordspacing

\bibitem{ni2022expanding}
\BIBentryALTinterwordspacing
B.~Ni, H.~Peng, M.~Chen, S.~Zhang, G.~Meng, J.~Fu, S.~Xiang, and H.~Ling,
  ``Expanding language-image pretrained models for general video recognition,''
  in \emph{Computer Vision – ECCV 2022}, ser. Lecture Notes in Computer
  Science.\hskip 1em plus 0.5em minus 0.4em\relax Springer, 2022, pp. 1--18.
  [Online]. Available: \url{https://doi.org/10.1007/978-3-031-19772-7_1}
\BIBentrySTDinterwordspacing

\bibitem{chen2020stateful}
\BIBentryALTinterwordspacing
S.~Chen, N.~Carlini, and D.~Wagner, ``Stateful detection of black-box
  adversarial attacks,'' in \emph{Proceedings of the 1st ACM Workshop on
  Security and Privacy on Artificial Intelligence}, 2020, pp. 30--39. [Online].
  Available: \url{https://doi.org/10.1145/3385003.3410925}
\BIBentrySTDinterwordspacing

\bibitem{ilyas2019adversarial}
\BIBentryALTinterwordspacing
A.~Ilyas, S.~Santurkar, D.~Tsipras, L.~Engstrom, B.~Tran, and A.~Madry,
  ``Adversarial examples are not bugs, they are features,'' in \emph{Advances
  in Neural Information Processing Systems}, vol.~32.\hskip 1em plus 0.5em
  minus 0.4em\relax Curran Associates, Inc., 2019. [Online]. Available:
  \url{https://proceedings.neurips.cc/paper_files/paper/2019/file/e2c420d928d4bf8ce0ff2ec19b371514-Paper.pdf}
\BIBentrySTDinterwordspacing

\bibitem{athalye2018synthesizing}
\BIBentryALTinterwordspacing
A.~Athalye, L.~Engstrom, A.~Ilyas, and K.~Kwok, ``Synthesizing robust
  adversarial examples,'' in \emph{Proceedings of the 35th International
  Conference on Machine Learning}, ser. Proceedings of Machine Learning
  Research, vol.~80.\hskip 1em plus 0.5em minus 0.4em\relax PMLR, 2018, pp.
  284--293. [Online]. Available:
  \url{https://proceedings.mlr.press/v80/athalye18b.html}
\BIBentrySTDinterwordspacing

\bibitem{nicolae2018adversarial}
\BIBentryALTinterwordspacing
M.-I. Nicolae, M.~Sinn, M.~N. Tran, B.~Buesser, A.~Rawat, M.~Wistuba,
  V.~Zantedeschi, N.~Baracaldo, B.~Chen, H.~Ludwig, I.~Molloy, and B.~Edwards,
  ``Adversarial robustness toolbox v1.0.0,'' \emph{arXiv preprint
  arXiv:1807.01069}, 2018. [Online]. Available:
  \url{https://arxiv.org/abs/1807.01069}
\BIBentrySTDinterwordspacing

\bibitem{zhang2019theoretically}
\BIBentryALTinterwordspacing
H.~Zhang, Y.~Yu, J.~Jiao, E.~Xing, L.~E. Ghaoui, and M.~Jordan, ``Theoretically
  principled trade-off between robustness and accuracy,'' in \emph{Proceedings
  of the 36th International Conference on Machine Learning}, ser. Proceedings
  of Machine Learning Research, vol.~97.\hskip 1em plus 0.5em minus 0.4em\relax
  PMLR, 2019, pp. 7472--7482. [Online]. Available:
  \url{https://proceedings.mlr.press/v97/zhang19p.html}
\BIBentrySTDinterwordspacing

\bibitem{wang2020improving}
\BIBentryALTinterwordspacing
Y.~Wang, D.~Zou, J.~Yi, J.~Bailey, X.~Ma, and Q.~Gu, ``Improving adversarial
  robustness requires revisiting misclassified examples,'' in
  \emph{International Conference on Learning Representations (ICLR)}, 2020.
  [Online]. Available: \url{https://openreview.net/forum?id=rklOg6EFwS}
\BIBentrySTDinterwordspacing

\bibitem{ross2018improving}
\BIBentryALTinterwordspacing
A.~Ross and F.~Doshi-Velez, ``Improving the adversarial robustness and
  interpretability of deep neural networks by regularizing their input
  gradients,'' in \emph{Proceedings of the AAAI Conference on Artificial
  Intelligence}, vol.~32, no.~1, 2018. [Online]. Available:
  \url{https://doi.org/10.1609/aaai.v32i1.11504}
\BIBentrySTDinterwordspacing

\bibitem{khan2024afsl}
\BIBentryALTinterwordspacing
S.~Khan, J.-C. Chen, W.-H. Liao, and C.-S. Chen, ``Adversarially robust
  deepfake detection via adversarial feature similarity learning,'' in
  \emph{MultiMedia Modeling}, ser. Lecture Notes in Computer Science, vol.
  14556.\hskip 1em plus 0.5em minus 0.4em\relax Springer Nature Switzerland,
  2024, pp. 503--516. [Online]. Available:
  \url{https://doi.org/10.1007/978-3-031-53311-2_37}
\BIBentrySTDinterwordspacing

\bibitem{pineau2021improving}
\BIBentryALTinterwordspacing
J.~Pineau, P.~Vincent-Lamarre, K.~Sinha, V.~Larivi{\`e}re, A.~Beygelzimer,
  F.~d'Alch{\'e} Buc, E.~Fox, and H.~Larochelle, ``Improving reproducibility in
  machine learning research: A report from the {NeurIPS} 2019 reproducibility
  program,'' \emph{Journal of Machine Learning Research}, vol.~22, no. 164, pp.
  1--20, 2021. [Online]. Available:
  \url{https://www.jmlr.org/papers/v22/20-303.html}
\BIBentrySTDinterwordspacing

\bibitem{corvi2023detection}
\BIBentryALTinterwordspacing
R.~Corvi, D.~Cozzolino, G.~Zingarini, G.~Poggi, K.~Nagano, and L.~Verdoliva,
  ``On the detection of synthetic images generated by diffusion models,'' in
  \emph{IEEE International Conference on Acoustics, Speech and Signal
  Processing (ICASSP)}, 2023, pp. 1--5. [Online]. Available:
  \url{https://doi.org/10.1109/icassp49357.2023.10095167}
\BIBentrySTDinterwordspacing

\bibitem{li2020celeb}
\BIBentryALTinterwordspacing
Y.~Li, X.~Yang, P.~Sun, H.~Qi, and S.~Lyu, ``{Celeb-DF}: A large-scale
  challenging dataset for deepfake forensics,'' in \emph{2020 IEEE/CVF
  Conference on Computer Vision and Pattern Recognition (CVPR)}, 2020, pp.
  3204--3213. [Online]. Available:
  \url{https://doi.org/10.1109/cvpr42600.2020.00327}
\BIBentrySTDinterwordspacing

\bibitem{yang2019exposing}
\BIBentryALTinterwordspacing
X.~Yang, Y.~Li, and S.~Lyu, ``Exposing deep fakes using inconsistent head
  poses,'' in \emph{2019 IEEE International Conference on Acoustics, Speech and
  Signal Processing (ICASSP)}.\hskip 1em plus 0.5em minus 0.4em\relax IEEE,
  2019, pp. 8261--8265. [Online]. Available:
  \url{https://doi.org/10.1109/ICASSP.2019.8683164}
\BIBentrySTDinterwordspacing

\bibitem{xie2022vfhq}
\BIBentryALTinterwordspacing
L.~Xie, X.~Wang, H.~Zhang, C.~Dong, and Y.~Shan, ``{VFHQ}: A high-quality
  dataset and benchmark for video face super-resolution,'' in \emph{Proceedings
  of the IEEE/CVF Conference on Computer Vision and Pattern Recognition (CVPR)
  Workshops}, Jun. 2022, pp. 657--666. [Online]. Available:
  \url{https://openaccess.thecvf.com/content/CVPR2022W/NTIRE/html/Xie_VFHQ_A_High-Quality_Dataset_and_Benchmark_for_Video_Face_Super-Resolution_CVPRW_2022_paper.html}
\BIBentrySTDinterwordspacing

\bibitem{dolhansky2020deepfake}
\BIBentryALTinterwordspacing
B.~Dolhansky, J.~Bitton, B.~Pflaum, J.~Lu, R.~Howes, M.~Wang, and C.~C. Ferrer,
  ``The {DeepFake} detection challenge ({DFDC}) dataset,'' \emph{arXiv preprint
  arXiv:2006.07397}, 2020. [Online]. Available:
  \url{https://arxiv.org/abs/2006.07397}
\BIBentrySTDinterwordspacing

\bibitem{khalid2021fakeavceleb}
\BIBentryALTinterwordspacing
H.~Khalid, S.~Tariq, M.~Kim, and S.~S. Woo, ``{FakeAVCeleb}: A novel
  audio-video multimodal deepfake dataset,'' in \emph{Proceedings of the Neural
  Information Processing Systems Track on Datasets and Benchmarks}, vol.~1,
  2021. [Online]. Available:
  \url{https://datasets-benchmarks-proceedings.neurips.cc/paper_files/paper/2021/file/d9d4f495e875a2e075a1a4a6e1b9770f-Paper-round2.pdf}
\BIBentrySTDinterwordspacing

\bibitem{chollet2017xception}
\BIBentryALTinterwordspacing
F.~Chollet, ``Xception: Deep learning with depthwise separable convolutions,''
  in \emph{2017 IEEE Conference on Computer Vision and Pattern Recognition
  (CVPR)}, 2017, pp. 1800--1807. [Online]. Available:
  \url{https://doi.org/10.1109/cvpr.2017.195}
\BIBentrySTDinterwordspacing

\bibitem{cui2025forensics}
\BIBentryALTinterwordspacing
X.~Cui, Y.~Li, A.~Luo, J.~Zhou, and J.~Dong, ``Forensics adapter: Adapting
  {CLIP} for generalizable face forgery detection,'' in \emph{2025 IEEE/CVF
  Conference on Computer Vision and Pattern Recognition (CVPR)}, 2025, pp.
  19\,207--19\,217. [Online]. Available:
  \url{https://doi.org/10.1109/cvpr52734.2025.01789}
\BIBentrySTDinterwordspacing

\bibitem{moosavi2016deepfool}
\BIBentryALTinterwordspacing
S.-M. Moosavi-Dezfooli, A.~Fawzi, and P.~Frossard, ``{DeepFool}: A simple and
  accurate method to fool deep neural networks,'' in \emph{2016 IEEE Conference
  on Computer Vision and Pattern Recognition (CVPR)}, 2016, pp. 2574--2582.
  [Online]. Available: \url{https://doi.org/10.1109/cvpr.2016.282}
\BIBentrySTDinterwordspacing

\end{thebibliography}
\end{document}